\documentclass[12pt]{article}
\usepackage[hmargin=0.90in,vmargin=0.90in]{geometry}
\usepackage{url}
\usepackage{amssymb,latexsym,amsmath,amsthm,psfrag,array,cite,comment,bigints,mathrsfs,bbm,setspace}
\allowdisplaybreaks
\usepackage{amsfonts}
\usepackage{array}
\usepackage{csquotes}
\usepackage{graphicx, caption,array}
\usepackage[colorlinks,linkcolor={blue},urlcolor ={blue},citecolor={blue}]{hyperref}
\usepackage{authblk}
\usepackage[longnamesfirst]{natbib}
\usepackage{graphics}
\usepackage{pdfpages}
\usepackage{mathtools}
\usepackage{booktabs,colortbl,tabularx}
\usepackage{algorithm2e}
\usepackage{graphicx,subcaption,float}
\usepackage{adjustbox}
\usepackage{tikz}
\usepackage{longtable}
\usepackage{booktabs} 
\DeclareMathOperator*{\argmin}{arg\,min}

\SetAlgoCaptionSeparator{}
\AtBeginEnvironment{align}{
  \setlength{\abovedisplayskip}{3pt} 
  \setlength{\belowdisplayskip}{3pt} 
}
\AtBeginEnvironment{align*}{
  \setlength{\abovedisplayskip}{3pt} 
  \setlength{\belowdisplayskip}{3pt} 
}

\AtBeginEnvironment{eqnarray}{
  \setlength{\abovedisplayskip}{3pt} 
  \setlength{\belowdisplayskip}{3pt} 
}
\AtBeginEnvironment{eqnarray*}{
  \setlength{\abovedisplayskip}{3pt} 
  \setlength{\belowdisplayskip}{3pt} 
}

\newtheorem{aplemma}{Lemma}[section]

\theoremstyle{definition}

\newtheorem{rem}{Remark}
\numberwithin{equation}{section}
\newcommand{\E}{\mathrm{E}}
\newcommand{\var}{\mathrm{var}}
\newcommand{\vvec}{\mathrm{vec}}

\begin{document}

\title{Optimal Classification with Latent Clusters
\footnotetext{Keywords: Asymptotic semiparametric efficiency, Classification accuracy, Cluster-specific classifier, Semiparametric elliptical model, Optimal classification, Receiver operating characteristic curve, Semiparametric information criterion}}

\author[1]{Jen-Chieh Teng}
\author[2]{Sheng-Hsin Fan}
\author[1]{Chin-Tsang Chiang}
\author[3]{Alvin Lim}

\affil[1]{Institute of Applied Mathematical Sciences, National Taiwan University, Taipei, Taiwan}
\affil[2]{Department of Mathematics, National Taiwan University, Taipei, Taiwan} 
\affil[3]{Goizueta Business School, Emory University, Atlanta, GA, USA} 

\date{\today}%
\maketitle
 
\begin{abstract}
Marker-outcome relationships often vary across latent subpopulations, making a single global measure of classification accuracy misleading. 
This study proposes a flexible semiparametric elliptical model to capture cluster-specific class effects on markers. We maximize classification accuracy within each cluster, yielding cluster-specific receiver operating characteristic curves. Estimation for the proposed elliptical distributions proceeds in two phases: first, a separation-penalty estimation procedure using the alternating direction method of multipliers optimization identifies preliminary subject-level coefficients and their preliminary cluster assignments; second, nonparametric estimation of the underlying density generator is performed using a bandwidth-adaptive kernel transform. The resulting estimators achieve maximal asymptotic probability of correct assignment and asymptotic semiparametric efficiency under mild regularity conditions. A semiparametric information criterion is then used to select a consistent estimator of the number of clusters. The estimated distributions and clustering are subsequently used to estimate the cluster-specific optimal classifiers and their corresponding measures of classification accuracy. Simulations and applications to biomedical data demonstrate that the proposed method recovers latent structures, improves discriminative power over pooled methods, and provides interpretable cluster-specific decision rules for accurate classification and diagnostic modeling.

\end{abstract}
\begin{spacing}{1.9}
\begin{section}{Introduction}

In diagnostic and prognostic studies, a core objective is to discriminate between disease classes using
panels of continuous biomarkers. This motivates the construction of an optimal composite marker by integrating information from individual biomarkers to maximize discriminative performance, as characterized by the receiver operating characteristic (ROC) curve. The area under the ROC curve (AUC) provides an overall summary of discriminative performance \citep{metz1978basic,hanley1982meaning}.

However, a single global AUC based on a pooled-data optimal composite marker may fail to capture distinct subpopulation-specific optimal marker configurations and may obscure heterogeneity in discriminative performance across subpopulations. Specifically, the mixture composite marker proposed by \cite{hastie1996discriminant} is constructed using pooled data, whereas the common optimal composite marker considered by \cite{meisner2019biomarker,meisner2020developing} is evaluated using a cluster-adjusted ROC curve and its corresponding AUC. Although these approaches provide overall assessments of discriminative performance, they do not account for potentially distinct optimal composite marker configurations across clusters. In contrast, we aim to identify optimal composite markers separately within individual clusters and evaluate their discriminative performance using the corresponding cluster-specific ROC curves and AUCs. This distinction motivates the development of a framework that explicitly accounts for cluster-specific optimal marker configurations rather than relying exclusively on pooled-data optimization.

Such heterogeneity is illustrated by analyses of the Pima Indians Diabetes and Cleveland Heart Disease datasets presented in this paper, which reveal substantial differences in marker--disease associations across latent patient subgroups. These unobserved subgroups, referred to as latent clusters in our framework, comprise patients with similar marker--outcome relationships, which may differ across clusters. The presence of such latent heterogeneity raises a fundamental question: how should classification accuracy be defined, estimated, and optimized when the
population consists of latent clusters with distinct marker--outcome relationships?

Existing approaches to heterogeneous classification fall into two categories. The first defines subgroups
by observed covariates such as sex or treatment site \citep[e.g.,][]{meisner2019biomarker}, which
requires prior knowledge of the relevant stratification variables and assumes that the optimal composite marker is common across subgroups. The second includes data-driven clustering approaches that differ in how they incorporate disease information. \citet{cho2019identification} constructed clusters using diabetes risk factors and used diabetes prevalence to guide the selection of the number of clusters, whereas \citet{bocioagua2025neural} used an autoencoder to learn latent representations from clinical and diagnostic features, followed by $k$-means clustering, with the number of clusters selected using the silhouette score. Neither approach explicitly models cluster-specific marker--outcome distributions to derive optimal cluster-specific composite markers and quantify their associated ROC performance. Prior work by \cite{hastie1996discriminant}
used Gaussian mixtures for class-conditional marker relationships but did not formalize cluster-specific
class effects, derive within-cluster optimal classifiers, or quantify cluster-level ROC performance. A
broader review of ROC methodology, including estimation approaches by \citet{metz1978basic}, \citet{zou1997smooth}, \citet{metz1998maximum}, \citet{pepe2003statistical}, and \citet{zhou2014statistical}, is provided to place our contributions in context.

We address these gaps by proposing a semiparametric elliptical model for markers that explicitly accommodates class effects specific to latent clusters. To fit this model, we develop an efficient estimation--clustering procedure under elliptical distributions with cluster-specific class means. The estimators of the distribution parameters achieve asymptotic semiparametric efficiency, while the clustering estimator achieves maximal asymptotic probability of correct assignment. Without accounting for class effects in the model specification, \cite{teng2026unsupervised} established the corresponding inferential procedure. Leveraging a tailored initialization to enhance numerical stability, the first-phase separation-penalty estimation is efficiently implemented via the alternating direction method of multipliers (ADMM) \citep{boyd2011distributed}. The semiparametric information criterion is used to select a consistent estimator of the number of clusters. Extending the argument of \cite{mcintosh2002combining}, we show that, within each cluster, the optimal composite marker for binary classification is the ratio of the conditional density of the markers given a positive outcome and cluster membership to that given a negative outcome and cluster membership. Using the distribution and clustering estimators, we estimate the cluster-specific optimal composite markers. The resulting classifier estimators, together with the clustering estimator, are subsequently used to estimate the cluster-specific ROC curves and AUCs. To our knowledge, classification accuracy has not been evaluated under parametric counterparts of the proposed model, and the developed methodology mitigates potential parametric misspecification while enabling systematic assessment of classification performance.

The remainder of this article is structured as follows. Section \ref{sec:sec2} formalizes the cluster-oriented model framework and optimal classification. Section \ref{sec:sec3} develops a novel method for estimating cluster-specific optimal classifiers. Section \ref{sec:sec4} reports simulation evidence on the finite-sample performance of the proposed estimators. Section \ref{sec:sec5} presents applications in healthcare. Section \ref{sec:sec6} concludes with main achievements and future directions. Appendix \ref{subsec:notation} summarizes the notation used in Sections \ref{sec:sec2} and \ref{sec:sec3}.

\end{section}

\vspace{-0.1in}
\begin{section}{Model Framework and Optimal Classification}

\label{sec:sec2}

Let $M\in \mathcal{M}$ denote a $p\times 1$ vector of continuous markers, $D\in \{0,1\}$ the true class with $D=1$ indicating a positive outcome and $D=0$ a negative outcome, $k$ the number of clusters, and $C\in \mathcal{C} = \{1, \dots, k \}$ a latent cluster indicator. 
Define the class--cluster weights $\omega_{d\ell}=P(D=d,C=\ell)>0$, $d\in\{0,1\}$, $\ell\in\mathcal{C}$, with $\sum^{1}_{d=0}\sum^{k}_{\ell=1}\omega_{d\ell}=1$.
We introduce a semiparametric framework for optimal classification in the presence of latent clusters, allowing marker performance to vary across clusters. Based on observed data, we consider a subject-specific formulation of the proposed semi-parametric elliptical distribution model for estimating latent cluster memberships. By exploiting a semiparametric elliptical distributional specification, we reduce the $p$-dimensional estimation problem to a one-dimensional problem. Furthermore, we characterize cluster-specific optimal classification accuracy while accounting for cluster-specific class effects.

\vspace{-0.1in}
\begin{subsection}{Semiparametric Elliptical Model with Cluster-Specific Class Effects}
\label{sec:sec2.1}

Building on the semiparametric clusterwise elliptical framework of \cite{teng2026unsupervised}, we extend the model to accommodate cluster-specific marker--outcome associations. Specifically, we consider\vspace{-0.05in}
\begin{align}
M=\sum^{k}_{\ell=1}I(C=\ell)(\gamma_{0\ell}+\gamma_{1\ell}D)+\Sigma^{\frac{1}{2}}U, \label{2.1}
\end{align}
where $I(\cdot)$ denotes the indicator function, $\gamma_{0\ell }$ and $\gamma_{1\ell}$ are the intercept and the positive-outcome effect for Cluster $\ell$, respectively, $\Sigma$ is the cluster-invariant covariance matrix, and $U$ is a $p\times 1$ spherically distributed random vector with an unknown density generator $f_{p}$. Under this model, observations within the same latent cluster share the same cluster-specific intercept and positive-outcome effect, whereas these parameters may differ across clusters. 
The cluster-specific term $\gamma_{1\ell}D$ allows the relationship between disease status and the markers to vary across groups. Because this term enters the residual criterion in (\ref{3.1.1}), observed disease status contributes to fitting the groups. The subsequent kernel step estimates the common transformed radial density while retaining the elliptical location and scatter structure. Different cluster-specific effects do not necessarily imply different ROC curves.
This framework encompasses a broad class of elliptical distributions, including the multivariate normal and multivariate $t$ distributions.

The cluster-specific parameters are further assumed to satisfy the separation condition: for any $\ell_{1}\neq \ell_{2}$,
\vspace{-0.05in}
\begin{align}
\gamma_{0\ell_{1}}\neq \gamma_{0\ell_{2}} \text{ and } \big\|\Sigma^{-\frac{1}{2}}\gamma_{1\ell_{1}}\big\|<
\big\|\Sigma^{-\frac{1}{2}}(\gamma_{0\ell_{1}}+\gamma_{1\ell_{1}}-\gamma_{0\ell_{2}})\big\|,\label{2.1.1}
\end{align}
where $\|\cdot\|$ denotes the Frobenius norm. Under this condition, the semiparametric elliptical model (\ref{2.1}) is identifiable up to a permutation of cluster labels for a given number of clusters $k$. This conditional identifiability does not preclude alternative representations with fewer clusters and a different density generator. We therefore adopt a selection convention that favors the representation with the largest admissible number of clusters, which yields the smallest within-cluster mean squared error among the admissible representations.
Because $f_{p}$ is unknown and $\{C_{i}\}^{n}_{i=1}$ are unobserved in the observed sample $\{(M_{i},D_{i})\}^{n}_{i=1}$, the first-phase estimation proceeds through the following subject-specific representation:
\begin{align}
M_{i}=\beta_{0i}+\beta_{1i}D_{i}+\Sigma^{\frac{1}{2}}U_{i},~(\beta_{0i},\beta_{1i})\in\{(\gamma_{01},\gamma_{11}),\dots,(\gamma_{0k},\gamma_{1k})\}, i=1,\dots, n. \label{2.2}
\end{align}
This representation accommodates the unknown cluster membership by restricting each subject's coefficient pair to one of the $k$ cluster-specific parameter pairs. Consequently, the estimation procedure accounts for the latent cluster structure when estimating the unknown density generator $f_p$.

The second-phase pseudo-likelihood procedure is developed using the first-phase cluster partition and the following conditional density under the semiparametric elliptical model (\ref{2.1}):
\begin{align}
f(m\mid d, \ell;\theta)=|\Sigma_{0} |^{-\frac{1}{2}}f_{p}\big((m-\mu_{d\ell })^{\top}\Sigma_{0}^{-1}(m-\mu_{d\ell })\big),~ m\in\mathcal{M},~ d=0,1,~ \ell=1,\dots,k,\label{2.3}
\end{align}
where $\theta$ comprises the cluster-specific class means 
$\mu_{d\ell}=\gamma_{0\ell}+\gamma_{1\ell}\,d$, $d=0,1$, $\ell=1,\dots,k$, and the unknown upper-triangular elements of $\Sigma_{0}$, which is proportional to the covariance matrix $\Sigma$. To resolve the scale nonidentifiability, the first diagonal element of $\Sigma_{0}$ is fixed at 1, so that $|\theta|=2pk + p(p+1)/2- 1$. Specifically, we estimate the density generator $f_{p}$ through the density of the transformed variable\vspace{-0.1in}
\begin{eqnarray}
Y=\sum^{1}_{d=0}\sum^{k}_{\ell=1}I(D=d, C=\ell) Y_{d\ell },\label{2.4}
\end{eqnarray}
where 
$Y_{d\ell}=\Psi((M-\mu_{d\ell})^{\top}\Sigma_{0}^{-1}(M-\mu_{d\ell}))$, with $\Psi(v)=-1+(1+v^{p/2})^{2/p}$.
Let $\psi=\Psi^{-1}$ with derivative $\psi^{(1)}$. The induced density of $Y$ is
\vspace{-0.1in}
\begin{align}
g(y)=\frac{\pi^{\frac{p}{2}}}{\Gamma\big(\frac{p}{2}\big)}(\psi(y))^{\frac{p}{2}-1}\psi^{(1)}(y)
f_{p}\big(\psi(y)\big). \label{2.5}
\end{align}
This density provides an alternative representation of the elliptical distributions with cluster-specific class means in (\ref{2.3}) and reduces the original $p$-dimensional estimation problem to a one-dimensional problem, thereby substantially improving computational efficiency:
\begin{eqnarray}
f(m\mid d, \ell;\theta)=w(y_{d\ell }) g(y_{d \ell}),\text{ with } w(y_{d\ell})=\frac{\Gamma\big(\frac{p}{2}\big)(\psi(y_{d\ell }))^{1-\frac{p}{2}}}{|\pi\Sigma|^{\frac{1}{2}}\psi^{(1)}(y_{d\ell})}, m\in\mathcal{M},d=0,1, \ell=1,\dots,k.~\label{2.6}
\end{eqnarray}
The transformation $\Psi$ improves the numerical stability of estimating $f_p$, particularly when its argument is near zero or extremely large \citep[see][]{L2005}.

\end{subsection}

\begin{subsection}{Cluster-Specific Optimal Classification Accuracy}
\label{sec:sec2.2}

In a binary classification framework with latent clusters, we introduce cluster-specific classifiers $\varphi_{\ell}\in\{0,1\}$ for $\ell=1,\dots,k$.
The performance for the classifier $\varphi_{\ell}$ of each cluster $\ell$ is measured by its true- and false-positive rates (TPR and FPR), $P(\varphi_{\ell}=1\mid D=1,C=\ell)$ and $P(\varphi_{\ell}=1\mid D=0,C=\ell)$, respectively.
The optimal ROC curve is the upper boundary of the attainable performance set: it gives the maximum achievable TPR at each FPR level. A fixed marker score has its own ROC curve and need not be optimal for that curve to be defined. The attainable performance set is
\begin{align}
\big\{(P(\varphi_{\ell}=1\mid D=1,C=\ell),P(\varphi_{\ell}=1\mid D=0,C=\ell)):\varphi_{\ell}\in\Phi_{\ell}\big\},
\end{align}
where $\Phi_{\ell}$ denotes the class of all deterministic and randomized classifiers.The upper boundary of this set consists of the optimal operating points obtained by maximizing the TPR subject to a prescribed FPR.

Let $\varphi_{\ell}(u)\in\{0,1\}$ denote any classifier with $P(\varphi_{\ell}(u)=1\mid D=0,C=\ell)=u$ for each cluster $\ell$ and all $u\in[0,1]$.
Following the argument presented by \cite{mcintosh2002combining} for testing the hypotheses $H_{0}: (D,C)=(0,\ell)$ against $H_{A}: (D,C)=(1,\ell)$ at significance level $u$, 
the optimal classifier takes the form $I(S_{\ell}(M)>s_{\ell})$ such that threshold $s_{\ell}$ is chosen to satisfy $\mathcal{F}_{\ell}(s_{\ell}):=P(S_{\ell}(M)>s_{\ell} \mid D=0,C=\ell)=u$ and achieves
$\mathcal{T}_{\ell}(s_{\ell}):=P(S_{\ell}(M)>s_{\ell}\mid D=1,C=\ell)\geq P(\varphi_{\ell}(u)=1\mid D=1,C=\ell)$. Under the semiparametric elliptical model (\ref{2.1}), this classifier is based on the likelihood ratio, which defines the optimal composite marker\vspace{-0.1in}
\begin{align}
S_{\ell}(M)=\frac{f(M\mid 1,\ell;\theta)}{f(M\mid 0,\ell;\theta)},\label{2.7}
\end{align}
where $f(m\mid d, \ell;\theta)$ denotes the conditional density in (\ref{2.3}) or (\ref{2.6}).
The corresponding ROC curve is the collection of pairs $(\mathcal{F}_{\ell}(s_{\ell}),\mathcal{T}_{\ell}(s_{\ell}))$ as $s_{\ell}$ ranges over $(0,\infty)$, or equivalently,
\begin{align}
\mathcal{R}_{\ell}(u)=\mathcal{T}_{\ell}(\mathcal{F}^{-1}_{\ell}(u)),~ u\in[0,1].\label{2.8}
\end{align}
In ROC analysis, the AUC is the most commonly used measure of classification accuracy. For each cluster $\ell=1,\dots,k$, the AUC is defined as 
$\mathcal{A}_{\ell}=\int^{1}_{0}\mathcal{R}_{\ell}(u)du=-\int^{\infty}_{0}\mathcal{T}_{\ell}(s)d\mathcal{F}_{\ell}(s)$
and has the probabilistic representation
\begin{align}
\mathcal{A}_{\ell}=P(S_{\ell}(M_{i})>S_{\ell}(M_{j})\mid D_{i}=1,D_{j}=0, C_{i}=\ell,C_{j}=\ell).\label{2.9}
\end{align}
\begin{rem}
\label{rem1}
The optimal composite marker for discriminating $D=0$ from $D=1$ is
\begin{align}
S(M)=\frac{f(M\mid 1;\theta)}{f(M\mid 0;\theta)}=\frac{\sum^{k}_{\ell=1}\omega_{1\ell} f(M\mid 1,\ell;\theta)}{\sum^{k}_{\ell=1}\omega_{0\ell}f(M\mid 0,\ell;\theta)}\,\frac{\sum^{k}_{\ell=1}\omega_{0\ell}}{\sum^{k}_{\ell=1}\omega_{1\ell}},\label{2.10}
\end{align}
where $f(m\mid d;\theta)$ denotes the conditional density of $M$ given $D=d$. Although $S(M)$ is derived from an elliptical mixture model, its AUC,
$\mathcal{A}=P(S(M_{i})>S(M_{j})\mid D_{i}=1,D_{j}=0)$, provides a marginal summary and may obscure heterogeneity in discriminative performance across clusters. \qed
\end{rem}
Under the semiparametric elliptical model (\ref{2.1}), the cluster-specific optimal composite markers in (\ref{2.7}) may exhibit distinct ROC curves and corresponding AUC values across clusters.
Consider two clusters, $\ell$ and $c$, with identical positive-outcome effects, i.e., $\gamma_{1\ell}=\gamma_{1c}\stackrel{\triangle}{=}\gamma_{10}$.
The conditional distributions of $S_{\ell}(M)$ given $(C,D)=(\ell,d)$ and $S_{c}(M)$ given $(C,D)=(c,d)$ coincide with the distribution of 
\begin{align*}
\frac{f_{p}\big(\big(\gamma_{10}(d-1)+\Sigma^{\frac{1}{2}}U\big)^{\top}\Sigma^{-1}\big(\gamma_{10}(d-1)+\Sigma^{\frac{1}{2}}U\big)\big)}{f_{p}\big(\big(\gamma_{10}\,d+\Sigma^{\frac{1}{2}}U\big)^{\top}\Sigma^{-1}\big(\gamma_{10}\,d+\Sigma^{\frac{1}{2}}U\big)\big)}.
\end{align*}
Consequently, the two clusters have identical ROC curves. Nevertheless, the optimal composite marker for one cluster need not be optimal for the other.
Under the multivariate normal specification, both clusters share the same optimal composite marker $\gamma_{10}^{\top}\Sigma^{-1}M$. The mixture composite marker in (\ref{2.10}) may induce a different ranking from the common linear marker. When the two scores are related by a strictly increasing transformation, their ROC curves coincide.
Although the cluster-adjusted ROC curve and AUC \citep[cf.][]{janes2009adjusting,meisner2019biomarker,meisner2020developing} based on the common optimal composite marker provide an overall assessment of its discriminatory performance, this interpretation does not extend to the corresponding measures based on distinct cluster-specific optimal composite markers.

\end{subsection}

\end{section}

\vspace{-0.15in}
\begin{section}{Estimation of Model Parameters and Classification Accuracy}
\label{sec:sec3}

The estimation procedure consists of two phases. In the first phase (Section \ref{sec:sec3.1.1}), we estimate the cluster-specific class means and the subject-level coefficients via a separation-penalty (SP) criterion solved by the ADMM, producing initial cluster assignments and preliminary parameter estimates. In the second phase (Section \ref{sec:sec3.1.2}), we estimate the density generator nonparametrically via a kernel method applied to the transformed variable, refine the clustering using a Bayes assignment rule, and compute the pseudo--maximum likelihood (PML) estimator, which achieves asymptotic semiparametric efficiency. Section \ref{sec:sec3.1.3} addresses the selection of a number of clusters via the semiparametric information criterion. Section \ref{sec:sec3.3} uses the resulting estimators to construct cluster-specific ROC curve and AUC estimators.
The assumptions underlying the main results are presented in Appendix \ref{subsec:Assumptions}. A flowchart summarizing the estimation procedure is provided in Figure \ref{fig:flowchart} at the end of this section.

\vspace{-0.15in}
\begin{subsection}{Two-Phase Estimation and Clustering under Elliptical Distributions}
\label{sec:sec3.1}
Let $\mathcal{G} = \{ \mathcal{G}_1, \dots, \mathcal{G}_k \}$ denote a partition of the individual index set $\{1, \dots, n\}$. 
Corresponding to the semiparametric elliptical model (\ref{2.1}) and its subject-specific form (\ref{2.2}), let $\gamma=(\gamma^{\top}_{1},\dots,\gamma^{\top}_{k})^{\top}$ and $\beta=(\beta^{\top}_{1},\dots,\beta^{\top}_{n})^{\top}$, where
 $\gamma_{\ell}= (\gamma^{\top}_{0\ell},\gamma^{\top}_{1\ell})^{\top}$ and $\beta_{i}=(\beta^{\top}_{0i},\beta^{\top}_{1i})^{\top}$, with $\beta_i=\gamma_{\ell}$ for all $i\in \mathcal{G}_{\ell}$, $\ell=1,\dots,k$. 
 
\vspace{-0.15in}
\begin{subsubsection}{First-Phase: Separation-Penalty Estimation}
\label{sec:sec3.1.1}

In the first-phase estimation--clustering, we estimate $\beta$ and $\gamma$ using a weighted least-squares criterion augmented with an $\ell_{1}$ separation penalty:
\begin{align}
\vspace{-0.05in}
\textsc{SS}(\beta,\gamma) 
= & ~\frac{1}{2} \sum_{i=1}^n (M_{i}-\beta_{0i}-\beta_{1i}D_{i})^{\top}W(M_{i}-\beta_{0i}-\beta_{1i}D_{i}) \nonumber\\
& ~+ \lambda\sum^{n}_{i=1}\min_{\{1\leq \ell\leq k\}} \sum^{1}_{d=0}\Big\|W^{\frac{1}{2}}(\beta_{di} -\gamma_{d\ell})\Big\|_{1},\label{3.1.1}
\end{align}
where $W$ is a $p\times p$ positive-definite matrix, $\lambda> 0$ is a regularization parameter, and $\|\cdot\|_{1}$ denotes the $\ell_{1}$-norm.The parameter $\lambda$ controls the strength of the separation penalty and, consequently, the degree of within-cluster heterogeneity: larger values encourage subject-specific parameters to be more tightly grouped around their corresponding cluster centers, whereas smaller values permit greater within-cluster variability. Although the number $k$ of candidate cluster centers is specified in the optimization problem, the estimated cluster partition and the number of effectively occupied clusters may vary with $\lambda$. The $\ell_1$-norm penalty is chosen for computational tractability: it admits a coordinate-wise soft-thresholding solution in the ADMM updates (Appendix \ref{subsec:Algorithm}, Eq. (\ref{A.9})), whereas a Frobenius-norm penalty would require a multivariate shrinkage operator. The Frobenius norm in the separation condition (\ref{2.1.1}) is the natural metric for the identifiability and clustering theory.
The weight matrix $W$ is initially set to $I_p$ and is subsequently updated to a consistent estimator of $\Sigma^{-1}$. 
For a fixed $\lambda$, the SP estimator of $(\beta,\gamma)$ is defined by
\vspace{-0.05in}
\begin{align}
\big(\hat{\beta}^{\textsc{sp}},\hat{\gamma}^{\textsc{sp}}\big) \in \argmin_{\{\beta,\gamma\}} \textsc{SS}\big(\beta,\gamma\big).\label{3.1.2}
\end{align}
The clustering estimator $\widehat{\mathcal{G}}^{\,\textsc{sp}} = (\widehat{\mathcal{G}}^{\,\textsc{sp}}_1, \dots, \widehat{\mathcal{G}}^{\,\textsc{sp}}_{k})$ of the underlying clusters $\mathcal{G}^{\text{o}}$ assigns each observation $i$ to the cluster corresponding to a minimizer of
\begin{align*}
\argmin_{\{1\leq \ell\leq k\}} \sum^{1}_{d=0}\Big\|W^{\frac{1}{2}}(\hat{\beta}^{\textsc{sp}}_{di} -\hat{\gamma}^{\textsc{sp}}_{d\ell})\Big\|_{1},~ i=1,\dots, n.
\end{align*}
The local theoretical analysis is conducted within the truth-centered parameter region specified in assumption A2. This localization is imposed solely for the theoretical analysis and does not constrain the unrestricted SP estimator or require the initial values generated by the initialization system to lie within this region. The performance of the unrestricted SP estimator is further investigated through numerical studies in Section \ref{sec:sec4}.

The regularization parameter is selected from the shrinkage sequence $\lambda_1 < \cdots < \lambda_J$ described in Appendix  \ref{subsec:Algorithm}, 
where
\vspace{-0.1in}
\begin{eqnarray*}
&\lambda_1 = n^{\alpha} \min_{\{i,j,\ell: (W^{1/2}(\hat{\beta}^{\textsc{imr}}_{0i} - \hat{\gamma}^{\textsc{imr}}_{0\ell}))_{j}\neq 0\text{ or }(W^{1/2}(\hat{\beta}^{\textsc{imr}}_{1i} - \hat{\gamma}^{\textsc{imr}}_{1\ell}))_{j}\neq 0\}} \sum^{1}_{d=0}\big |\big(W^{1/2}(\hat{\beta}^{\textsc{imr}}_{di} - \hat{\gamma}^{\textsc{imr}}_{d\ell})\big)_{j}\big |\text{ and }\\
&\lambda_J = n^{\alpha} \max_{\{i,j,\ell\}} \sum^{1}_{d=0}\big |\big(W^{1/2}(\hat{\beta}^{\textsc{imr}}_{di} - \hat{\gamma}^{\textsc{imr}}_{d\ell})\big)_{j}|,
\end{eqnarray*}
with $\alpha>0$ chosen sufficiently close to zero and $\big(\hat{\beta}^{\textsc{imr}},\hat{\gamma}^{\textsc{imr}}\big)$ denoting the iterative Mahalanobis reassignment (IMR) estimator from Appendix \ref{subsec:IS} for the SP estimation procedure.
Within this admissible range, $\lambda$ is chosen to minimize the within-cluster residual sum of squares
\vspace{-0.1in}
\begin{align*}
\sum_{i=1}^n \sum^{k}_{\ell=1}I\big(i\in\widehat{\mathcal{G}}^{\,\textsc{sp}}_{\ell}\big)(M_{i}-\hat{\gamma}^{\textsc{sp}}_{0\ell}-\hat{\gamma}^{\textsc{sp}}_{1\ell}D_{i})^{\top}(M_{i}-\hat{\gamma}^{\textsc{sp}}_{0\ell}-\hat{\gamma}^{\textsc{sp}}_{1\ell}D_{i}).
\end{align*}
Appendix \ref{subsec:Algorithm} provides a computationally efficient algorithm for the SP estimation procedure, while Appendix \ref{subsec:IS} describes the initialization strategy. In contrast to the existing computational algorithm for SP estimation \citep[cf.][]{tang2021individualized}, which employs an inner iterative loop within each ADMM step to update the auxiliary parameters, we derive an explicit closed-form update, substantially improving computational efficiency. Notably, identifiability of cluster labels in the semiparametric elliptical model (\ref{2.1}) is ensured by anchoring the labeling to the initial clustering and by assigning clusters corresponding to positive and negative outcomes according to the separation condition (\ref{2.1.1}).

Under assumptions {A1}--{A3}, we establish the local oracle property (see Appendix \ref{sub:Oracle}):\vspace{-0.1in}
\begin{align}
    P\big(\big(\hat{\beta}^{\textsc{sp}},\hat{\gamma}^{\textsc{sp}}\big)= \big(\hat{\beta}^{\text{or}}, \hat{\gamma}^{\text{or}}\big)\big) {\longrightarrow} 1\text{ as } n {\longrightarrow} \infty,\label{3.1.2.p} 
\end{align}
where  
$\hat{\beta}^{\text{or}}=\sum_{\ell= 1}^{k} \big(I\big(1 \in \mathcal{G}^{\text{o}}_{\ell}\big), \dots, I\big(n \in \mathcal{G}^{\text{o}}_{\ell}\big) \big)^{\top} \otimes \hat{\gamma}^{\text{or}}_{\ell}$
and
$\hat{\gamma}^{\text{or}}=\arg\min_{\gamma}\sum_{i=1}^n \sum^{k}_{\ell=1}I(C_{i}=\ell)(M_{i}-\gamma_{0\ell}-\gamma_{1\ell}D_{i})^{\top}(M_{i}-\gamma_{0\ell}-\gamma_{1\ell}D_{i})$.
Let $\gamma^{\text{o}}$ denote the true parameter vector.
The SP estimator $\hat{\gamma}^{\textsc{sp}}$ has the same asymptotic distribution as the oracle estimator $\hat{\gamma}^{\text{or}}$, and the clustering estimator $\widehat{\mathcal{G}}^{\textsc{\,sp}}$ consistently recovers $\mathcal{G}^{\text{o}}$.
Specifically, 
\begin{align}
\sqrt{n}\big(\hat{\gamma}^{\textsc{sp}}-\gamma^{\text{o}}\big)\stackrel{d}{\longrightarrow}N\big(0,diag(V_{1},\dots,V_{k})\big)\text{ and } P\big(\widehat{\mathcal{G}}^{\,\textsc{sp}}=\mathcal{G}^{\text{o}}\big)\longrightarrow 1 \text{ as }n\longrightarrow \infty, \label{Thm1}
\end{align}
where 
\begin{align*}
V_{\ell}=\begin{pmatrix}
\frac{1}{\omega_{0\ell}} \Sigma & -\frac{1}{\omega_{0\ell}} \Sigma \\
-\frac{1}{\omega_{0\ell}} \Sigma & \big(\frac{1}{\omega_{0\ell}}+\frac{1}{\omega_{1\ell}}\big) \Sigma \\
\end{pmatrix},~\ell\in\mathcal{C}.
\end{align*}
Exact recovery of the latent partition should not be interpreted as a general guarantee of perfect classification for mixture models with fixed, nonvanishing component overlap. In such settings, the positive per-observation Bayes classification error generally precludes recovery of all realized latent labels with probability tending to one \citep[cf.][]{teng2026unsupervised}. In our framework, anchoring the cluster labels to the initial clustering addresses label-switching ambiguity but does not eliminate the intrinsic classification uncertainty arising from overlapping components. The theoretical exact-recovery result is instead established under the localized conditions specified in assumptions A2 and A3. Specifically, A2 restricts each candidate subject-specific parameter to a neighborhood of its corresponding true center, while A3 ensures that the oracle configuration dominates competing local alternatives.
Based on the estimators $\hat{\gamma}^{\textsc{sp}}$ and $\widehat{\mathcal{G}}^{\,\textsc{sp}}$, the true cluster-invariant covariance matrix $\Sigma^{\text{o}}$ and the true class--cluster weights $\omega^{\text{o}}_{d\ell}$ are estimated by 
\begin{align}
\widehat{\Sigma}^{\textsc{sp}}=&~\frac{1}{n}\sum^{n}_{i=1}\sum^{k}_{\ell=1}I\big(i\in\widehat{\mathcal{G}}^{\,\textsc{sp}}_{\ell}\big)  \big(M_{i}-\hat{\gamma}^{\textsc{sp}}_{0\ell}-\hat{\gamma}^{\textsc{sp}}_{1\ell}D_{i}\big) \big(M_{i}-\hat{\gamma}^{\textsc{sp}}_{0\ell}-\hat{\gamma}^{\textsc{sp}}_{1\ell}D_{i}\big)^{\top} \text{ and}\label{3.1.3}\\
\hat{\omega}^{\textsc{sp}}_{d\ell}=&~\frac{1}{n}\sum^{n}_{i=1}I\big( D_{i}=d,i\in\widehat{\mathcal{G}}^{\textsc{sp}}_{\ell}\big),~ d=0, 1,~\ell=1,\dots, k.\label{3.1.3_1}
\end{align}

\begin{rem}
\label{rem2}
When $W = \Sigma^{-1}$, $\hat{\gamma}^{\textsc{sp}}$ coincides with the best linear unbiased estimator of $\gamma^{\text{o}}$. Under the multivariate normal model with cluster-specific class means, the separation-penalty estimator of $(\gamma^{\text{o}},\Sigma^{\text{o}},\omega^{\text{o}}_{01},\omega^{\text{o}}_{11},\dots,\omega^{\text{o}}_{0k},\omega^{\text{o}}_{1k})$ is asymptotically equivalent to the oracle maximum likelihood estimator that conditions on the true cluster configuration $\mathcal{G}^{\text{o}}$. Consequently, it is asymptotically efficient.\qed
\end{rem}
 
 \end{subsubsection}

 \begin{subsubsection}{Second-Phase: Semiparametric Efficient Estimation and Optimal Clustering}
 \label{sec:sec3.1.2}
   
The second-phase estimation employs a kernel method tailored to elliptical distributions with cluster-specific class means in (\ref{2.3}) and is designed to achieve maximal asymptotic probability of correct assignment and asymptotic semiparametric efficiency.
For any given $\theta$, the density $g(y)$ in (\ref{2.5}) of the transformed variable $Y$ in (\ref{2.4}) is estimated by
\begin{align}
\hat{g}_{h}(y;\theta )=\frac{1}{n}\sum^{n}_{i=1}\sum^{1}_{d=0}\sum^{k}_{\ell=1}I\big(D_{i}=d, i\in \widehat{\mathcal{G}}^{\,\textsc{sp}}_{\ell}\big)K_{h}(Y_{id\ell},y), \label{3.1.4}
\end{align}
where 
\vspace{-0.05in}
\begin{align*}
K_{h}(v_{1},v_{2})=\frac{1}{h}K\Big(\frac{v_{1}-v_{2}}{h}\Big)+\frac{1}{h}K\Big(\frac{-v_{1}-v_{2}}{h}\Big),
\end{align*}
with bandwidth $h>0$ and a symmetric, second-order kernel $K$ supported on $[-1,1]$, twice continuously differentiable on $(-1,1)$, and satisfying $\int K^{(2)}(u)du=0$.
Using the alternative representation of $f(m\mid  d,\ell;\theta)$ in (\ref{2.6}), the plug-in estimator is
\begin{align}
\hat{f}_{h}(m\mid d,\ell ;\theta)= w(y_{d\ell})\hat{g}_{h}(y_{d\ell};\theta),~d=0,1,~\ell=1,\dots,k. \label{3.1.5}
\end{align}
In line with \cite{bowman1984alternative}, we select the bandwidth $h$ as a minimizer $\tilde{h}$ of the cross-validation criterion
\begin{align}
\textsc{CV}(h) = \frac{1}{n}\sum\limits^{n}_{i=1}\bigg[\int \big(\hat{g}_{h}\big(y;\hat{\theta}^{\textsc{sp}}\,\big)\big)^{2}dy-2\sum^{1}_{d=0}\sum^{k}_{\ell=1}I\big(D_{i}=d, i\in \widehat{\mathcal{G}}^{\,\textsc{sp}}_{\ell}\big)\hat{g}^{\,-i}_{h}\big(Y_{id\ell};\hat{\theta}^{\textsc{sp}}\,\big)\bigg],\label{3.1.8}
\end{align}
where $\hat{g}^{\,-i}_{h}(y;\theta)$ denotes the leave-one-out version of the estimator in (\ref{3.1.4}). 

Using the estimator $\hat{f}_{\tilde{h}}(m\mid d,\ell ;\hat{\theta}\,)$ in (\ref{3.1.5}) for $d=0,1$ and $\ell=1,\dots, k$, the PML estimator $\hat{\eta}^{\textsc{pml}}$ of the parameter vector $\eta=(\theta^{\top},\omega_{01},\omega_{11},\dots,$ $\omega_{0k})^{\top}$ is defined as the maximizer of the log-pseudo-likelihood
\begin{align}
p\ell(\eta)=\sum^{n}_{i=1}\sum^{1}_{d=0}\sum^{k}_{\ell=1}I\big(D_{i}=d,i\in \widehat{\mathcal{G}}^{\,\textsc{sp}}_{\ell}\big)\log \big(\omega_{d\ell} \hat{f}_{h}(M_{i}\mid d,\ell;\theta)\big), \label{3.1.6}
\end{align}
where $h$ is a suitably chosen bandwidth.
Notably, the estimators of the class--cluster weights are 
\begin{align}
\hat{\omega}^{\textsc{pml}}_{d\ell}=\hat{\omega}^{\textsc{sp}}_{d\ell},~d=0,1,~\ell=1,\dots,k.\label{3.1.7}
\end{align}
To initialize the maximization of $p\ell(\eta)$ with respect to $\theta$, we use the estimators $\hat{\mu}^{\textsc{sp}}_{01},\hat{\mu}^{\textsc{sp}}_{11},\dots,$ $\hat{\mu}^{\textsc{sp}}_{0k},\hat{\mu}^{\textsc{sp}}_{1k}$, and $\widehat{\Sigma}^{\textsc{sp}}$, where $\hat{\mu}^{\textsc{sp}}_{d\ell}=\hat{\gamma}^{\textsc{sp}}_{0\ell}+\hat{\gamma}^{\textsc{sp}}_{1\ell}\,d$, $d=0,1$, $\ell=1,\dots,k$.
Because the standard selector $\tilde{h}=O_{p}(n^{-1/5})$ does not satisfy the condition required for the $\sqrt{n}$-consistency of $\hat{\eta}^{\textsc{pml}}$,
the bandwidth is set to $\hat{h}= n^{3/80}\tilde{h}$.

Let $\eta^{\text{o}}$ denote the true parameter vector, and let $f^{[q]}(m,d,\ell;\eta)$ be the uniformly convergent function of $ \partial_{\eta}^{q} \hat{f}_{h}(m, d,\ell;\eta)$ for $q=0,1,2$, $d=0,1$, and $\ell= 1,\dots,k$, with $\hat{f}_{h}(m, d,\ell;\eta)=$ $\omega_{d\ell}\hat{f}_{h}(m\mid d,\ell;\theta)$ and $f^{[0]}(m,d,\ell;\eta^{\text{o}})=\omega^{\text{o}}_{d\ell}f(m\mid d,\ell;\theta^{\text{o}})$. Under assumptions{A1'} and {A2}--{A7}, 
\begin{align}
\hat{\eta}^{\textsc{pml}}\stackrel{p}{\longrightarrow}\eta^{\text{o}}\text{ and } \sqrt{n}\big(\hat{\eta}^{\textsc{pml}}-\eta^{\text{o}}\big)\stackrel{d}{\longrightarrow} N\big(0,V^{-1}\big) \text{ as } n {\longrightarrow} \infty \text{ (see Appendix \ref{Thm2_a})},\label{Thm2}
\end{align} 
where 
\begin{align*}
V=\var\bigg(\sum^{k}_{\ell=1}\sum^{1}_{d=0}I(D=d,C=\ell)\frac{f^{[1]}(M,d,\ell;\eta^{\text{o}})}{f^{[0]}(M,d,\ell;\eta^{\text{o}})}\bigg).
\end{align*}
Appendix \ref{speff.pf} establishes that $V^{-1}$ is the semiparametric efficiency bound for the model under consideration. Furthermore, $\hat{\eta}^{\textsc{pml}}$ is asymptotically equivalent to the corresponding oracle estimator
$\hat{\eta}^{\text{or}}=\arg\max_{\eta}\sum^{n}_{i=1}\log \tilde{f}_{h}(M_{i}, D_{i},C_{i};\eta)$,
where
\begin{align*}
\tilde{f}_{h}(m, d,\ell ;\eta) = \frac{\omega_{d\ell}w(y_{d\ell})}{n}\sum^{n}_{i=1}\sum^{1}_{d'=0}\sum^{k}_{\ell'=1}I\big(D_{i}=d', i\in \mathcal{G}^{\text{o}}_{\ell'}\big) K_{h}\big(Y_{id' \ell'},y_{d\ell}\big). 
\end{align*}

An alternative to the SP clustering estimator $\widehat{\mathcal{G}}^{\textsc{sp}}$ is $\widehat{\mathcal{G}}^{\,\textsc{oc}}$, which is obtained by assigning each observation $(m,d)$ to $\widehat{\mathcal{G}}^{\,\textsc{oc}}_{\ell}$ that satisfies the optimal clustering (OC) rule:
\begin{align}
\hat{\omega}^{\textsc{pml}}_{d\ell}\hat{f}_{\tilde{h}}(m\mid d,\ell ;\hat{\theta}^{\textsc{pml}}\,)=\max_{\{1\leq c\leq k\}}\hat{\omega}^{\textsc{pml}}_{dc}\hat{f}_{\tilde{h}}(m\mid d,c ;\hat{\theta}^{\textsc{pml}}\,).\label{Bayes_rule}
\end{align}
Although the OC clustering estimator $\widehat{\mathcal{G}}^{\,\textsc{oc}}$ cannot consistently recover $\mathcal{G}^{\text{o}}$, the OC rule achieves maximal asymptotic probability of correct assignment \citep[cf.][]{teng2026unsupervised}.
Our numerical results indicate that $\widehat{\mathcal{G}}^{\,\textsc{oc}}$ has finite-sample performance comparable to that of $\widehat{\mathcal{G}}^{\,\textsc{sp}}$, and can yield improvements in certain settings. Substituting $\widehat{\mathcal{G}}^{\,\textsc{oc}}$ for $\widehat{\mathcal{G}}^{\,\textsc{sp}}$ in (\ref{3.1.6}) therefore provides an alternative construction of $\hat{\eta}^{\textsc{pml}}$.

\end{subsubsection}

\begin{subsubsection}{Selection of the Number of Clusters}
\label{sec:sec3.1.3}

We consider the $k$-component mixture density $\sum^{k}_{\ell=1}\omega_{d\ell}f(m\mid d,\ell;\theta)$ and select the number of clusters, $\hat{k}$, as the minimizer of the semiparametric information criterion (SPIC):
\begin{align}
\text{SPIC}(k)=-\frac{1}{n}\sum^{n}_{i=1}\sum^{1}_{d=0}I(D_{i}=d)\log \bigg(\sum^{k}_{\ell=1}\hat{f}_{\tilde{h}}\big(M_{i}, d,\ell;\hat{\eta}^{\textsc{pml}}\,\big)\bigg)
+\frac{k\log n}{2n^{\frac{4}{5}}}+\frac{kp \log n}{2n^{\frac{9}{10}}},\label{3.2.3}
\end{align}
where $\hat{f}_{\tilde{h}}(m, d,\ell;\hat{\eta}^{\textsc{pml}})=\hat{\omega}^{\textsc{pml}}_{d\ell}\hat{f}_{\tilde{h}}(m\mid d,\ell;\hat{\eta}^{\textsc{pml}})$.
In the framework of the semiparametric elliptical model (\ref{2.1}), the leading penalty captures the nonparametric convergence rate, while the augmented penalty reflects the interaction between the parametric and  nonparametric convergence rates.
Let $k^{*}$ denote the true number of clusters. Under the condition that $\lim_{n\rightarrow\infty}P\big(\widehat{\mathcal{G}}^{\,\textsc{sp}}=\mathcal{G}^{\text{o}}\big)=1$ for every fixed $k \geq 1$ and assumptions {A1'} and {A4}--{A7}, $\hat{k}$ is a consistent estimator of $k^{*}$ (see Appendix \ref{subsec:Thm3}). 
\vspace{-0.1in}
\begin{rem}
\label{rem4}
An alternative to the first term in (\ref{3.2.3}) is the normalized log-pseudo-likelihood, $-p\ell(\hat{\eta}^{\textsc{pml}})/n$. Empirical evidence indicates that this modification leads to pronounced overestimation of the number of clusters, a tendency that persists even as the sample size increases.
\end{rem} 
\end{subsubsection}

\end{subsection}

\begin{subsection}{Estimation of Cluster-Specific Optimal Classification Accuracy}
\label{sec:sec3.3}

Using the elliptical density estimators $\hat{f}_{\tilde{h}}(m \mid d, \ell; \hat{\theta}^{\textsc{pml}})$ for $d = 0, 1$ and $\ell=1,\dots,k$, 
we estimate the optimal composite marker and its corresponding classifier for each cluster $\ell$ and threshold $s_{\ell}>0$ as
\begin{align}
\widehat{S}_{\ell}(M)=\frac{\hat{f}_{\tilde{h}}\big(M\mid 1,\ell ;\hat{\theta}^{\textsc{pml}}\big)}{\hat{f}_{\tilde{h}}\big(M\mid 0,\ell ;\hat{\theta}^{\textsc{pml}}\big)}~\text{ and }~ I\big(\widehat{S}_{\ell}(M)>s_{\ell}\big).\label{3.3.1}
\end{align}
Combined with the estimators in (\ref{3.1.7}), the TPR $\mathcal{T}_{\ell}(s_{\ell})$ and the FPR $\mathcal{F}_{\ell}(s_{\ell})$ are estimated by
\begin{align}
\widehat{\mathcal{T}}_{\ell}(s_{\ell})=&~\frac{1}{n\hat{\omega}^{\textsc{pml}}_{1\ell}} \sum^{n}_{i=1}I\big(\widehat{S}_{\ell}(M_{i})>s_{\ell}\big)D_{i}\,I\big(i\in \widehat{\mathcal{G}}^{\,\textsc{sp}}_{\ell} \big)\text { and}\label{3.3.2}\\
\widehat{\mathcal{F}}_{\ell}(s_{\ell})=&~\frac{1}{n\hat{\omega}^{\textsc{pml}}_{0\ell}} \sum^{n}_{i=1}I\big(\widehat{S}_{\ell}(M_{i})>s_{\ell}\big)(1-D_{i})I\big(i\in\widehat{\mathcal{G}}^{\,\textsc{sp}}_{\ell}\big).\label{3.3.3}
\end{align}
Substituting these estimators into (\ref{2.8}) and (\ref{2.9}) yields the corresponding estimators of the ROC curve $\mathcal{R}_{\ell}(u)$ and AUC $\mathcal{A}_{\ell}$:
\begin{align}
\widehat{\mathcal{R}}_{\ell}(u)=&~\widehat{\mathcal{T}}_{\ell}(\widehat{\mathcal{F}}^{-1}_{\ell}(u)) \text{ and }\nonumber\\
\widehat{\mathcal{A}}_{\ell}=&~\frac{1}{n^{2}\hat{\omega}^{\textsc{pml}}_{0\ell}\hat{\omega}^{\textsc{pml}}_{1\ell}}\sum_{i\neq j}I\big(\widehat{S}_{\ell}(M_{i})>\widehat{S}_{\ell}(M_{j}))D_{i}(1-D_{j})
I\big(i,j\in \widehat{\mathcal{G}}^{\,\textsc{sp}}_{\ell}\big). \label{3.3.5}
\end{align}
Alternatively, $\mathcal{T}_{\ell}(s_{\ell})$, $\mathcal{F}_{\ell}(s_{\ell})$, $\mathcal{R}_{\ell}(u)$, and $\mathcal{A}_{\ell}$ can be estimated via the plug-in method:
\begin{align*}
&\widetilde{\mathcal{T}}_{\ell}(s_{\ell})=\int I\big(\widehat{S}_{\ell}(m)>s_{\ell}\big)\hat{f}_{\tilde{h}}(m\mid 1,\ell ;\hat{\theta}^{\textsc{pml}})dm, \widetilde{\mathcal{F}}_{\ell}(s_{\ell})=\int I\big(\widehat{S}_{\ell}(m)>s_{\ell}\big) \hat{f}_{\tilde{h}}(m\mid 0,\ell ;\hat{\theta}^{\textsc{pml}})dm,\\
 &\widetilde{\mathcal{R}}_{\ell}(u)=\widetilde{\mathcal{T}}_{\ell}(\widetilde{\mathcal{F}}^{-1}_{\ell}(u)), \widetilde{\mathcal{A}}_{\ell}=\int I\big(\widehat{S}_{\ell}(m_1)>\widehat{S}_{\ell}(m_2)\big)\hat{f}_{\tilde{h}}(m_1\mid 1,\ell ;\hat{\theta}^{\textsc{pml}})\hat{f}_{\tilde{h}}(m_{2}\mid 0,\ell ;\hat{\theta}^{\textsc{pml}}) dm_{1}dm_{2}.
 \end{align*}
However, these plug-in estimators require repeated evaluation of $p$-dimensional integrals and are therefore computationally impractical 
in large-scale settings.
\begin{rem}
\label{rem5}
Based on the estimators $\hat{f}_{\tilde{h}}(M\mid d,\ell ;\hat{\theta}^{\textsc{pml}})$ and $\hat{\omega}^{\textsc{pml}}_{d\ell}$, $d=0,1$, $\ell=1,\dots,k$, the mixture marker $S(M)$ and the AUC $\mathcal{A}$ in Remark \ref{rem1} are estimated, respectively, by
\begin{align}
\widehat{S}(M)=&~\frac{\sum^{k}_{\ell=1}\hat{\omega}^{\textsc{pml}}_{1\ell}\hat{f}_{\tilde{h}}(M\mid 1,\ell ;\hat{\theta}^{\textsc{pml}})}{\sum^{k}_{\ell=1}  \hat{\omega}^{\textsc{pml}}_{0\ell}\hat{f}_{\tilde{h}}(M\mid 0,\ell ;\hat{\theta}^{\textsc{pml}})}\,\frac{\sum^{k}_{\ell=1}\hat{\omega}^{\textsc{pml}}_{0\ell}}{\sum^{k}_{\ell=1}\hat{\omega}^{\textsc{pml}}_{1\ell}}\text{ and }\nonumber\\
\widehat{\mathcal{A}}=&~\frac{\sum_{i\neq j}I\big(\widehat{S}(M_{i})>\widehat{S}(M_{j}))D_{i}(1-D_{j})}{\sum_{i\neq j}D_{i}(1-D_{j})}.
\label{3.3.9}
\end{align}
\end{rem}

Let $\rightsquigarrow$ denote the weak convergence, and $\ell^{\infty}([0,1])$ be the set of all uniformly bounded real functions on $[0,1]$. Under assumptions {A1}--{A9}, we establish the following asymptotic properties (see Appendix \ref{subsec:Thm4}):
\begin{eqnarray}
\sqrt{n}\big(\widehat{\mathcal{R}}_{\ell}(u)-\mathcal{R}_{\ell}(u)\big) \rightsquigarrow \mathbb{G}_{\mathcal{R}_{\ell}}(u) \text{ in } \ell^{\infty}([0,1]) \text{ and }\sqrt{n}\big(\widehat{\mathcal{A}}_{\ell}-\mathcal{A}_{\ell}\big)\stackrel{d}{\longrightarrow}N\big(0,E[\mathcal{E}^{2}_{\mathcal{A}_\ell}]\big), \label{Thm4}
\end{eqnarray}
where $\mathbb{G}_{\mathcal{R}_{\ell}}(u)$ is a mean-zero Gaussian process with covariance function $E[\mathcal{E}_{\mathcal{R}_\ell}(u_{1})\mathcal{E}_{\mathcal{R}_\ell}(u_{2})]$ for any $u_{1},u_{2}\in[0,1]$, 
\begin{align*}
&\mathcal{E}_{\mathcal{R}_\ell}(u)=\frac{\partial_{s_{\ell}}\mathcal{T}_{\ell}\big(\mathcal{F}^{-1}_{\ell}(u)\big)}{\partial_{s_{\ell}}\mathcal{F}_{\ell}\big(\mathcal{F}^{-1}_{\ell}(u)\big)}
\mathcal{E}_{0\ell}\big(\mathcal{F}^{-1}_{\ell}(u)\big)-\mathcal{E}_{1\ell}\big(\mathcal{F}^{-1}_{\ell}(u)\big),\\
&\mathcal{E}_{\mathcal{A}_\ell}=\frac{I(D=1,C=\ell)}{\omega_{1\ell}}\big(1-\mathcal{F}_{\ell}\big(S_{\ell}(M)\big)-\mathcal{A}_{\ell}\big)+\frac{I(D=0,C=\ell)}{\omega_{0\ell}}\big(\mathcal{T}_{\ell}\big(S_{\ell}(M)\big)-\mathcal{A}_{\ell}\big),\text{ with}\\
&\mathcal{E}_{d\ell}(s_{\ell})=\frac{I(D=d, C=\ell)}{\omega_{d\ell}}\big(I(S_{\ell}(M)>s_{\ell})-\mathcal{T}_{\ell}(s_{\ell})\big)^{d}\big(I(S_{\ell}(M)>s_{\ell})-\mathcal{F}_{\ell}(s_{\ell})\big)^{1-d},
\end{align*}
$\ell=1,\dots, k$, $d = 0, 1$.
In the proof, the asymptotic distributions of the ROC curve and AUC estimators in (\ref{3.3.5})
coincide with those of the corresponding estimators based on the true cluster-specific optimal classifiers and the underlying clusters.

\end{subsection}
 
 \begin{figure}[ht]
\centering
    \includegraphics[width=0.8\linewidth]{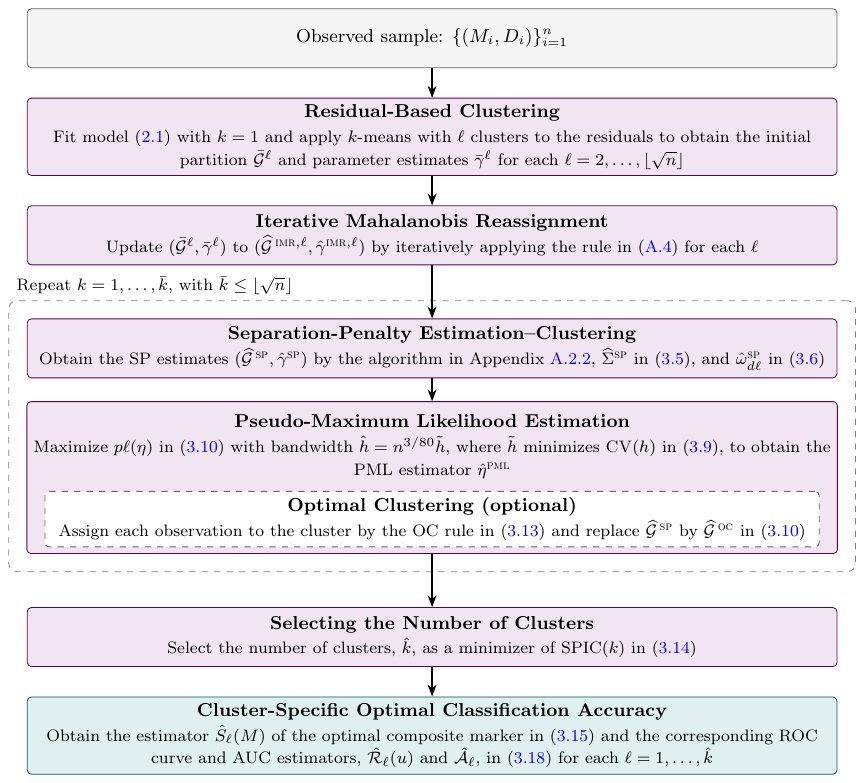}
\caption[]{\footnotesize The flowchart of the estimation procedure.}
  \label{fig:flowchart}
\end{figure}

\end{section}

\begin{figure}[htbp]
\centering
 \includegraphics[width=14cm,height=17.5cm]{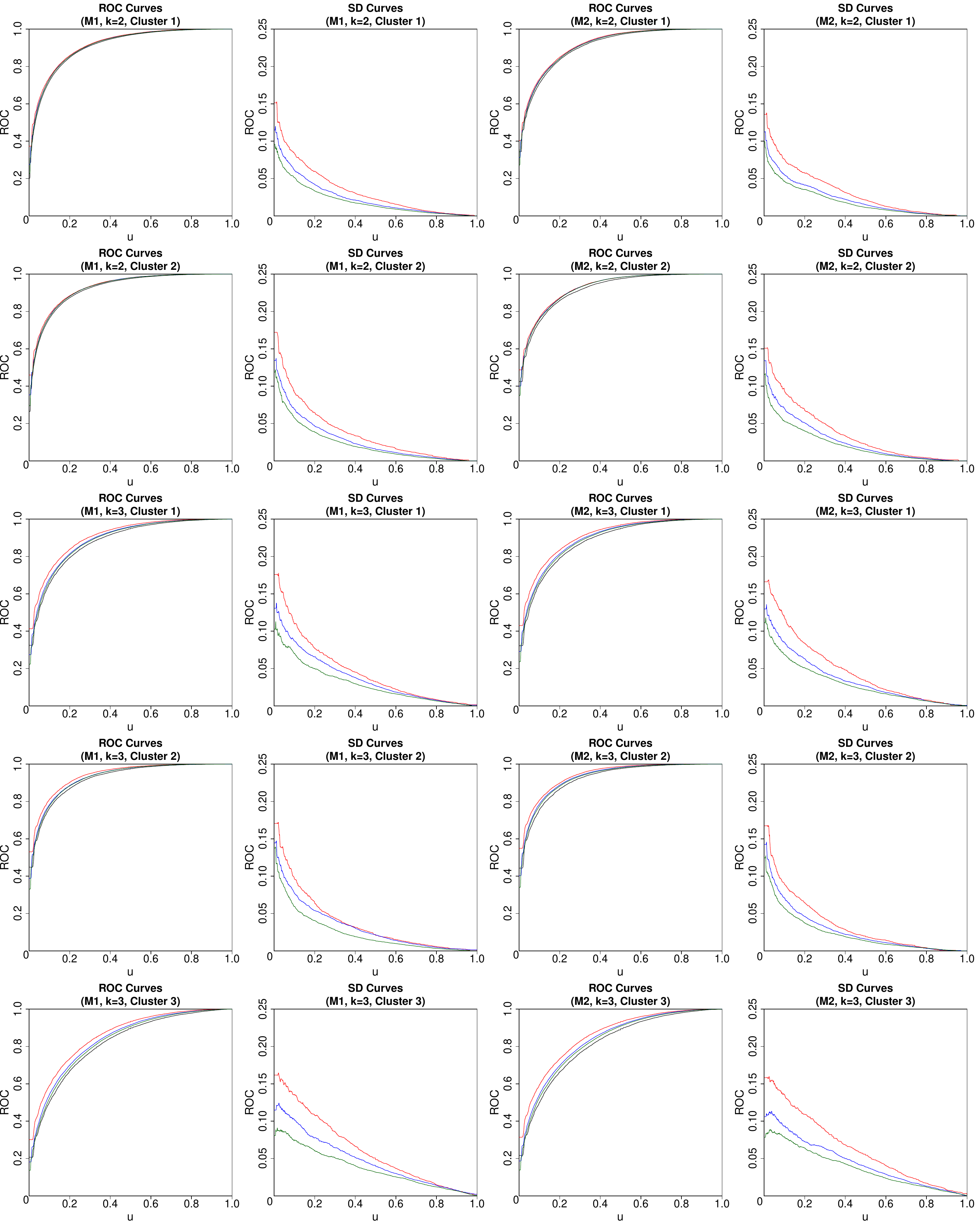}
 \caption{{\small Mean ROC curves and standard deviation (SD) curves across clusters, together with the corresponding true ROC curves (black), for $n=250$ (red), $n=500$ (blue), and $n=750$ (green) under various model settings.}} 
 \label{fig:ROC} 
\end{figure}

\begin{section}{Monte Carlo Simulations}

\label{sec:sec4}

To assess the finite-sample performance of the compared estimators, we conducted simulations with sample sizes 
$n \in\{250, 500, 750\}$, each based on 500 replications to ensure numerical stability. In the simulation studies, the SP estimator serves as the oracle maximum likelihood estimator under a multivariate normal model with cluster-specific class means. To assess model misspecification, ROC curve and AUC estimators were constructed using independently generated test datasets, each with the same sample size as its corresponding training dataset.
Supplementary tables and figures are provided in Appendix \ref{table-figure}. All R code used in the simulation study is also available at \url{https://github.com/kendanny1/OC}.

\vspace{-0.1in}
\begin{subsection}{Simulation Design}
Data were generated from an elliptical model with cluster-specific class effects under two configurations, $(p,k)=(4,2)$ and $(p,k)=(8,3)$, reflecting empirical settings in the applications. 
The parameter vector $\gamma^{\text{o}}$ was specified as $((0,0,0,0),(0,0.75,0,0.75),(2,0,1,0), (0,-0.8,0$, $-0.8))^{\top}$ for $k=2$ and $((0,0,\dots,0,0),(-0.25,0,\dots,-0.25,0),(0.65,0.65,\dots,0.65,0.65),$ $(0,0.3, \dots,0,$ $0.3),$ $(0.65,0,\dots,0.65,0),(0.3,-0.3,\dots,0.3,-0.3))^{\top}$ for $k=3$. The within-cluster covariance matrix was set to $\Sigma^{\text{o}} = 0.45\, I_p - 0.05\,1_p 1_p^{\top}$, where $I_{p}$ and $1_p$ denote the $p\times p$ identity matrix and the $p\times 1$ vector of ones, respectively.
We considered two density generators:
\begin{align*}
\text{M1. } & f_{p}(v)=\frac{1}{(2\pi)^{\frac{p}{2}}}\exp\Big(-\frac{v}{2}\Big) I(v>0)\text{ and}\\
\text{M2. } & f_{p}(v)=\frac{\Gamma\big(\frac{p}{2}\big)}{2\pi^{\frac{p}{2}}\int_0^{\infty} v^{p-1}\frac{\exp(v^2)}{(1+\exp(v^2))^2}dv}\frac{\exp(v)}{(1+\exp(v))^2}\, I(v>0).
\end{align*}
The class--cluster weights $(\omega^{\text{o}}_{01},\omega^{\text{o}}_{11},\dots,\omega^{\text{o}}_{0k},\omega^{\text{o}}_{1k})$ were set to $(0.3,0.2,0.3,0.2)$ for $k=2$ and $(1/6,\dots,$ $1/6)$ for $k=3$. For $k=2$, the cluster-specific AUCs were $(0.908, 0.922)$ under {M1} and $(0.910, 0.921)$ under {M2}, with mixture-marker AUCs of
0.899, 0.900, respectively.
For $k=3$, the cluster-specific  AUCs were $(0.881, 0.922, 0.815)$ under {M1} and $(0.884, 0.924, 0.818)$ under {M2}, with mixture-marker AUCs of 0.876 and 0.880, respectively.

\end{subsection}

\vspace{-0.1in}
\begin{subsection}{Assessment of Estimation}

Agreement between the underlying clusters and each clustering estimator was assessed using the adjusted Rand index (ARI) \cite[]{hubert1985comparing}. ARI values increase with higher marker dimensionality, lower cluster overlap, and larger sample sizes. Table \ref{tab:RI} summarizes the performance of the three clustering estimators. Notably, the SP clustering estimator achieves substantially higher ARI values than the $k$-means clustering estimator. Across all scenarios, both the SP and OC clustering estimators exhibit strong performance, with the latter attaining the highest ARI values. Given its superior performance relative to the SP clustering estimator, the OC clustering estimator is used in the subsequent evaluation of the PML estimator and the cluster-specific ROC curve and AUC estimators.

Table \ref{tab:var} reports the normalized root squared errors for the class-mean vector estimates (cluster-specific) and the covariance matrix estimates (cluster-invariant). Across all scenarios, these values decrease as the sample size increases. Under {M1}, the PML estimator performs comparably to the SP estimator for $k=2$ and generally outperforms it for $k=3$. Although the SP estimator is asymptotically efficient, the PML estimator's superior performance reflects its incorporation of the OC clustering estimator within the estimation procedure.
Under {M2}, the PML estimator shows favorable finite-sample performance, except for the cluster-invariant covariance matrix estimator at $k=2$. For both {M1} and {M2}, the normalized root squared error of the PML estimator approaches that of its oracle estimator as the sample size increases. Table \ref{tab:SPIC} summarizes the performance of the proposed SPIC for selecting the number of clusters. The criterion exhibits a tendency to overestimate the number of clusters, particularly when $n=250$; however, selection accuracy improves steadily as the sample size increases.
 
Figure \ref{fig:ROC} shows the mean ROC curves and standard deviation curves across clusters.  For $k=3$, we compared the proposed cluster-specific ROC curve estimators with their counterparts derived from a common logistic regression-based composite score, with clusters obtained via the classical $k$-means algorithm \citep{macqueen1967some} independently of the class labels. As the sample size increases, the cluster-specific ROC curve estimators more closely approximate the true curves, with a concurrent reduction in variability.
The normalized root mean squared error of the cluster-specific AUC estimators becomes comparable to that of the oracle estimators based on the true cluster assignments (Table \ref{tab:AUC_cluster}).
In contrast, Figure \ref{fig:ROC_km} shows substantial bias in the cluster-specific ROC curve estimators based on the logistic regression composite score with $k$-means clustering. 

To investigate the impact of small cluster sizes on the accuracy and precision of cluster-specific AUC estimation, we conducted an additional simulation based on the existing setting of $(p,k,n)=(8,3,250)$ under model M1. Specifically, we progressively reduced the sample size of Cluster 3 while keeping the sample sizes of Clusters 1 and 2 unchanged, resulting in total sample sizes of 230, 210, and 190.  As reported in Table \ref{tab:addlabel}, the accuracy and precision of the cluster-specific AUC estimator for Cluster 3 deteriorate as its sample size decreases, whereas the corresponding estimators for Clusters 1 and 2 remain comparatively stable. This pattern reflects the expected finite-sample behavior of statistical estimators, highlighting the importance of sufficient within-cluster sample sizes for obtaining accurate and precise estimates of cluster-specific classification performance.

\end{subsection}
\vspace{-0.1in}
\begin{subsection}{Assessment of Overfitting and Model Misspecification}

To assess the impact of overfitting on the clustering estimators, the PML estimator, and the cluster-specific ROC curve estimators, we considered the setting $(p,k)=(4,2)$ under model {M1}, with a cluster-invariant positive outcome effect parameter vector, $\gamma_{11}=\gamma_{12}=(0,0.75,0,0.75)^{\top}$.  As shown in Section \ref{sec:sec2.2}, the two clusters share the same optimal composite marker and have identical ROC curves, whereas the optimal composite marker for the pooled data differs. We compared the proposed method without imposing the restriction $\gamma_{11}=\gamma_{12}$ (unrestricted method) with its restricted counterpart, which imposes this equality constraint (restricted method).
Table \ref{tab:restrictedOC} shows that the two methods yield comparable OC clustering performance. The restricted method achieves lower normalized root mean squared errors for the class-mean vectors, while the two methods perform comparably in estimating the cluster-invariant covariance matrix (Table \ref{tab:restricedPML}). Furthermore, Figure \ref{fig:ROC_res} shows that the resulting ROC curve estimates are nearly indistinguishable between the two methods. These findings indicate that, although the clusters share the same optimal composite marker and ROC curve, the proposed method can accommodate the underlying cluster structure without imposing unnecessary restrictions on the positive outcome effect parameters.

For $k=2$, the covariance matrices for Clusters 1 and 2 were specified as $0.50\, I_p - 0.05\,1_p 1_p^{\top}$ and 
$ 0.45\, I_p - 0.05\,1_p 1_p^{\top}$, respectively, to investigate the robustness of the proposed clustering estimators and cluster-specific ROC curve estimators to violations of the assumption of a cluster-invariant covariance matrix. All other simulation parameters held constant.
Tables \ref{tab:RI}  and \ref{tab:RI.1} indicate that the proposed clustering estimators exhibit comparable performance under both cluster-specific and cluster-invariant covariance matrix specifications.
Figures \ref{fig:ROC} and \ref{fig:ROC_csv} further indicate that the cluster-specific ROC curve estimators perform comparably under cluster-invariant and cluster-specific covariance matrix specifications. However, under the cluster-specific covariance matrix specification, deviations from the true ROC curves persist even as the sample size increases.

To assess the sensitivity of the proposed clustering estimators and cluster-specific ROC curve estimators to departures from the clusterwise elliptical framework, we considered the setting $(p,k)=(4,2)$ and generated $M$ from the following location-and-scale mixture model: 
\begin{align*}  
M = \sum_{\ell=1}^{2}I(C=\ell) \big[ Z\big(\gamma^{\text{o}}_{0\ell}-\mu_{0}1_{4}+D\gamma^{\text{o}}_{1\ell} +\Sigma^{\text{o}\frac{1}{2}}U\big) + (1-Z)\big(\gamma^{\text{o}}_{0\ell}+\mu_{0}1_{4}+D\gamma^{\text{o}}_{1\ell} +\sigma_{0}\Sigma^{\text{o}\frac{1}{2}}U\big) \big], 
\end{align*}  
where $U$ has the density generator specified in {M1}, $Z\sim\operatorname{Bernoulli}(0.5)$ is independent of $C$, and $(\mu_0,\sigma_0)=(0.25,1.1)$. 
Compared with the corresponding baseline setting in Table \ref{tab:RI}, this departure results in reduced OC clustering accuracy, with mean (standard deviation) ARI values of 0.901 (0.0344), 0.904 (0.0218), and 0.906 (0.0186) for $n=250$, $500$, and $750$, respectively, as well as noticeable biases in the ROC curve estimates (Figure \ref{fig:ROC_csv_2}). 
These results demonstrate the sensitivity of the proposed methods to departures from clusterwise ellipticity under the considered location-and-scale mixture. However, the simulation design does not disentangle the effects of non-ellipticity and changes in within-cluster dispersion.

\end{subsection}

\end{section}
\vspace{-0.15in}
\begin{section}{Applications} 
\label{sec:sec5}

The proposed methodology was applied to the Pima Indians Diabetes and Cleveland Heart Disease datasets, obtained from the UCI Machine Learning Repository. All continuous variables were standardized to have a mean of zero and a standard deviation of one to facilitate comparability across analyses. The PML estimator and the cluster-specific ROC curve and AUC estimators use the OC clustering estimator, as in Section \ref{sec:sec4}.
Bootstrap inference was conducted using cluster-specific samples $\{(M^{*}_{i},D^{*}_{i}):i\in \widehat{\mathcal{G}}^{\,\textsc{oc}}_{\ell}\}$, drawn with replacement from $\{(M_{i},D_{i}):i\in\widehat{\mathcal{G}}^{\,\textsc{oc}}_{\ell}\}$ within each cluster $\ell$. Statistical significance was evaluated at $\alpha=0.05$. The cross-validation versions of the AUC estimators in (\ref{3.3.5}) and  (\ref{3.3.9}) were further used in the applications.
Let $\mathcal{A}_{\ell}(S_{c})$ denote the AUC for Cluster $\ell$ using $S_{c}(M)$, where 
$\mathcal{A}_{\ell}(S_{\ell})=\mathcal{A}_{\ell}$, $c,\ell\in\mathcal{C}$. Let $\mathcal{A}_{\ell}\big(S_{\ell}^{-M_j}\big)$ denote the corresponding AUC when $M_{j}$ is excluded from $S_{\ell}(M)$, $j=1,\dots, p$.
To assess the importance of $M_j$ in $S_\ell(M)$ and examine whether $S_c(M)$ is also optimal for Cluster $\ell$, we consider the respective
standardized statistics 
\begin{align*}
\frac{\widehat{\mathcal{A}}_{\ell}-\widehat{\mathcal{A}}_{\ell}\big(S_{\ell}^{-M_{j}}\big)}{se^{*}\big(\widehat{\mathcal{A}}_{\ell}-\widehat{\mathcal{A}}_{\ell}\big(S_{\ell}^{-M_{j}}\big)\big)} \text{ and } \frac{\widehat{\mathcal{A}}_{\ell}-\widehat{\mathcal{A}}_{\ell}(S_c)}{se^{*}\big(\widehat{\mathcal{A}}_{\ell}-\widehat{\mathcal{A}}_{\ell}(S_c)\big)}.
\end{align*}
The quantities $\widehat{\mathcal{A}}_{\ell}\big(S_\ell^{-M_{j}}\big)$ and $\widehat{\mathcal{A}}_{\ell}(S_c)$ are computed using the estimator in (\ref{3.3.5}), with $\widehat{S}_\ell(M)$ replaced by $\widehat{S}_\ell^{-M_j}(M)$ and $\widehat{S}_c(M)$, respectively. The notation $se^{*}(\cdot)$ denotes the bootstrap standard error of the corresponding estimated difference. The first statistic standardizes the estimated leave-one-marker-out AUC difference, and the second standardizes the estimated AUC difference between two scores evaluated within the same cluster. These are contrasts relative to their bootstrap standard errors. Their magnitudes do not rank absolute AUC changes or, without a justified sampling distribution, provide calibrated significance tests.

\begin{subsection}{Analysis of the Pima Indian Diabetes Dataset} 
\label{subsec:Pima}

Our first illustration is based on the Pima Indian Diabetes dataset from the National Institute of Diabetes and Digestive and Kidney Diseases. The data comprise 768 adult Pima Indian women (\textit{age}$\geq 21$ years at baseline) who were non-diabetic at baseline. Participants were classified according to diabetes status during follow-up, with incident cases identified after the first year and within five years of baseline. We aim to classify diabetes status ($0 =$ non-diabetic, $1 =$ diabetic) using \textit{age} and six log-transformed clinical measures obtained at baseline: two-hour plasma glucose (\textit{gtt}), diastolic blood pressure (\textit{dbp}), triceps skinfold thickness (\textit{tsft}), two-hour serum insulin (\textit{si}), body mass index (\textit{bmi}), and the diabetes pedigree function (\textit{dpf}). Importantly, the baseline \textit{gtt} values did not exceed 199 mg/dl, consistent with the eligibility criterion that all participants were non-diabetic at baseline and below the WHO diagnostic threshold of 200 mg/dl \citep{smith1988using}. After removal of observations with physiologically implausible or missing values for \textit{bmi} or \textit{gtt}, the final analytic sample comprises 388 participants (129 with diabetes and 259 without).

We fit the semiparametric elliptical model (\ref{2.1}), which accommodates cluster-specific diabetes effects, to \textit{age} and the biomarkers \textit{gtt}, \textit{dbp}, \textit{tsft}, \textit{si}, \textit{bmi}, \textit{dpf}. Using the PML estimates, the proposed SPIC in (\ref{3.2.3}) selects a two cluster solution ($\text{SPIC}(k)= 9.710, 9.569, 9.676, 9.638,$ $9.762, 9.700$ for $k=1,\dots,6$). 
Non-diabetic participants predominated in both clusters, accounting for 117 of 188 individuals in one cluster and 142 of 200 in the other. For the two-cluster configuration, the ARI of 0.758 between the OC and SP clustering estimates indicates limited agreement in patient stratification. 
Table \ref{tab:diabetes} provides a comparative summary of participant characteristics in the no-clustering baseline and the two-cluster solution. Among non-diabetic participants, those in Cluster 1 are significantly younger and have significantly lower levels of \textit{gtt}, \textit{dbp}, \textit{tsft}, \textit{si}, and \textit{bmi} than those in Cluster 2. A similar pattern is observed among diabetic participants, with those in Cluster 1 being significantly younger and having significantly lower \textit{dbp} and \textit{bmi} than those in Cluster 2. These differences suggest that the clusters capture distinct baseline characteristics, particularly in terms of age and metabolic profiles. In the no-clustering baseline, diabetic participants are significantly older and have significantly higher levels of all examined biomarkers than non-diabetic participants. This pattern also holds within each cluster, with the exception of \textit{dbp} in Cluster 1 and \textit{tsft} and \textit{bmi} in Cluster 2, for which the differences between diabetic and non-diabetic participants are not significant.
   
The AUC estimates for Clusters 1 and 2 are 0.97 (0.012) and 0.92 (0.016), respectively, with bootstrap standard errors in parentheses, indicating outstanding discriminative ability according to \citet{Hosmer2013}. The AUC estimate of the mixture biomarker is 0.87 (0.016) for discriminating diabetic from non-diabetic participants, marginally higher than the corresponding AUC estimate of 0.86 (0.032) for the corresponding biomarker obtained from the elliptical model that disregards cluster effects. Although this AUC estimate exceeds those reported for composite markers in the existing literature \citep{smith1988using,bradley1997use,ma2007combining,huang2011optimal}, indicating excellent overall discriminative performance, it does not reflect the heterogeneous effects of age and biomarkers on classification across latent patient subgroups. 

Table \ref{tab:diabetes} describes differences in marker means, whereas Table \ref{tab:importance} summarizes standardized leave-one-marker-out AUC contrasts. The largest standardized contrast in each Pima cluster is for \textit{age}. These values do not rank the markers' absolute contributions to AUC, and smaller values do not establish negligible contributions. Table \ref{tab:optimal} compares the estimated composite markers within each fitted group. These exploratory comparisons do not establish population optimality of the estimated composite markers.
Figure \ref{fig:ROC_pima2} presents the ROC, TPR, and FPR curve estimates for the cluster-specific optimal composite markers and the mixture composite marker, along with their 0.95 simultaneous confidence bands. The estimated curves exhibit distinct patterns across the two identified patient subgroups, providing a more detailed illustration of the classification performance of the corresponding cluster-specific optimal composite markers.

Under the three-cluster solution, the proportions of diabetic participants differ across clusters (31/124, 36/125, and 62/139 in Clusters 1, 2, and 3, respectively). The corresponding AUC estimates  are 0.96 (0.017), 0.89 (0.026), and 0.85 (0.031).
The AUC estimate labeled Cluster 1 is 0.96 under the three-cluster solution, compared with 0.97 under the two-cluster solution. These estimates concern separately fitted groups. The ARI of 0.474 describes agreement between the two partitions; it does not establish which number of clusters is preferable. We retain $k = 2$ because it minimizes the reported SPIC values. Differences between AUCs for differently defined groups do not establish a change in predictive performance on a common population.
\end{subsection}

\vspace{-0.2in}
\begin{subsection}{Analysis of the Cleveland Heart Disease Dataset} 
\label{subsec:Clevalend}

The second illustration uses the Cleveland Heart Disease dataset, comprising 13 clinical measurements from 303 patients. Seven participants with extreme values were excluded to preserve the integrity of the analysis, leaving a final sample of 296 participants.
The objective of this  study is to classify heart disease status (0 = no heart disease, 1 = heart disease) using \textit{age} and three log-transformed biomarkers: resting blood pressure (\textit{rbp}), serum cholesterol (\textit{sc}), and
maximum heart rate achieved (\textit{mhr}).

We fit the semiparametric elliptical model (\ref{2.1}) with cluster-specific heart disease effects to \textit{age} and the biomarkers \textit{rbp}, \textit{sc}, and \textit{mhr}. The proposed SPIC selects a three cluster solution ($\text{SPIC}(k)= 6.256, 6.258, 6.248, 6.338,  6.454, 6.461$ for $k=1,\dots,6$). Heart disease prevalence differs across clusters, with proportions of $93/227$, $34/51$, and $7/18$ in Clusters 1, 2, and 3, respectively; Cluster 2 has the highest prevalence. An exceptionally low ARI (0.378) between the OC and SP clustering estimates indicates substantial disagreement in patient stratification. 
Table \ref{tab:heart} summarizes the characteristics of patients with and without heart disease in the no-clustering baseline and across the three clusters.
Among patients without heart disease, individuals in Cluster 1 are significantly younger and exhibit significantly higher \textit{mhr} than those in the other clusters. Cluster 2 is characterized by significantly lower \textit{mhr} than the other clusters, whereas Cluster 3 comprises significantly older individuals with higher \textit{rbp} and \textit{sc} than the other clusters.
Among patients with heart disease, individuals in Cluster 1 exhibit significantly lower \textit{rbp}, whereas those in Cluster 2 exhibit significantly higher \textit{rbp} than those in Cluster 1 and significantly lower \textit{mhr} than those in the other clusters. Cluster 3 comprises significantly older individuals with higher \textit{rbp} than the other clusters.
In the no-clustering baseline, patients with heart disease are significantly older and exhibit significantly higher \textit{rbp} and lower \textit{mhr} than those without heart disease.
Compared with patients without heart disease, patients with heart disease are significantly older and exhibit lower \textit{mhr} in Cluster 1; are significantly younger and exhibit higher \textit{rbp} and \textit{sc}, but lower \textit{mhr}, in Cluster 2; and are significantly younger and exhibit higher \textit{rbp} in Cluster 3.

The AUC estimates for Clusters 1, 2, and 3 are 0.80 (0.028), 0.92 (0.023), and 0.86 (0.056), respectively, with bootstrap standard errors in parentheses, indicating excellent, outstanding, and excellent discriminative performance.
The mixture biomarker achieves an AUC estimate of 0.80 (0.024), compared with 0.75 (0.033) for the corresponding composite biomarker derived from the elliptical model that disregards cluster effects. The latter AUC estimate is comparable to those of the multiscale classifier and quadratic discriminant function methods in \citet{bradley1997use}. Nevertheless, the mixture biomarker still fails to capture the heterogeneous effects of age and biomarkers on classification across the identified three patient subgroups. 

Table \ref{tab:importance} summarizes standardized leave-one-marker-out AUC contrasts. The largest values are for \textit{mhr} in Cluster 1 and \textit{age} in Cluster 2. The standardized contrasts in Cluster 3 are close to zero, but without the unstandardized AUC differences these values do not establish negligible marker contributions. Table \ref{tab:optimal} compares different estimated composite markers within each fitted group. These exploratory contrasts do not establish equivalence of the composite markers when differences are large. The small size of Cluster 3 further limits interpretation.
Figure \ref{fig:ROC_CLE2} presents the ROC, TPR, and FPR curve estimates for the cluster-specific optimal composite markers and the mixture marker, along with their 0.95 simultaneous confidence bands. The estimated curves exhibit distinct patterns across the three identified patient subgroups, highlighting the heterogeneity in the classification performance of the corresponding cluster-specific optimal composite markers.

The two-cluster solution yields AUC estimates of 0.82 (0.047) and 0.68 (0.036), while the three-cluster solution yields 0.80 (0.028), 0.92 (0.023), and 0.86 (0.056). These values concern different fitted groups and do not establish predictive improvement on a common population. The ARI of 0.414 describes agreement between the partitions but does not establish that one group was split into two. We retain $k = 3$ because it minimizes the reported SPIC values, while treating the smallest group as exploratory.

\end{subsection}

\end{section}

\begin{section}{Concluding Remarks and Future Challenges}

\label{sec:sec6}

We developed a framework for cluster-aware optimal classification based on a general semiparametric elliptical model with cluster-specific class means. The proposed estimation--clustering procedure combines a SP ADMM estimator with nonparametric density-generator estimation; the induced Bayes assignment rule attains the maximal asymptotic probability of correct assignment, and the resulting distribution-parameter estimators achieve asymptotic semiparametric efficiency. Within each cluster $\ell$, the optimal composite marker $S_\ell(M)$ is the likelihood ratio, and the corresponding posterior risk
\begin{align*}
\pi_\ell(M)=\frac{\omega_{1\ell} S_\ell(M)}{\omega_{0\ell}+\omega_{1\ell} S_\ell(M)}
\end{align*}
is a strictly increasing transform of $S_\ell(M)$ and serves as an equivalent optimal composite marker. With estimated class--cluster weights and elliptical densities, we can compute the posterior probabilities
\begin{align*}
P(D=d,C=\ell\mid M=m)=\frac{\omega_{d\ell} f(m\mid d,\ell;\theta)}{\sum_{d'=0}^1 \sum_{\ell'=1}^k \omega_{d'\ell'} f(m\mid d',\ell';\theta)}
\end{align*}
and implement a coherent classification--clustering rule that respects latent structure.

The proposed model and methodology admit a natural generalization that allows for cluster-specific covariance matrices and density generators. Owing to the increased complexity, reliable implementation typically requires substantially larger sample sizes.
Simulation studies indicate that estimation of classification accuracy is robust to mild departures from the assumption of a cluster-invariant covariance matrix, particularly in small to moderate samples. A comprehensive theoretical treatment and systematic empirical evaluation of this model generalization is deferred to future work.
Our empirical studies show that accounting for latent clusters can materially improve discrimination relative to pooled analyses and, importantly, reveal heterogeneity in marker effects that a single global AUC obscures. Beyond binary outcomes, the modeling and estimation strategy extends naturally to multiclass settings, enabling the estimation of optimal ROC manifolds and associated hypervolumes within clusters and generalizing the framework of \cite{wu2016roc}.

As illustrated by the analysis of the Cleveland Heart Disease dataset, the proposed SPIC may yield a cluster solution containing clusters with relatively small sample sizes. Although the proposed method assumes that each class–cluster combination has a positive probability, this condition alone does not guarantee sufficient observations for precise estimation of cluster-specific classification performance. Our additional simulation results demonstrate that the accuracy and precision of cluster-specific AUC estimators decrease as the corresponding cluster sample sizes become smaller, reflecting the well-established finite-sample behavior of statistical estimation. Therefore, in practical applications, particularly in clinical settings, researchers should examine the sample sizes of individual clusters, including the numbers of observations from each class, when interpreting cluster-specific AUC estimates. When these numbers are limited, alternative cluster solutions with fewer clusters or solutions obtained by merging small clusters with other clusters may be considered to improve estimation precision. If neither strategy yields satisfactory results, a larger sample may be necessary. Establishing quantitative sample-size requirements for achieving sufficiently accurate and precise cluster-specific performance estimates remains an important direction for future research.

Several directions merit further work. First, partially labeled settings, e.g., when a covariate such as gender or even class labels are missing for a subset of observations, motivate extensions that integrate semi-supervised or missing-data mechanisms into our two-phase estimator. Second, while the proposed semiparametric information criterion provides a theoretically grounded criterion for selecting the number of clusters, exploring alternatives that adapt to small-sample regimes or incorporate prior structural information could improve stability. Third, the proposed semiparametric elliptical model (\ref{2.1}) can be naturally extended to accommodate heterogeneous marker–outcome associations across covariate profiles and latent clusters, thereby allowing the optimal composite marker and corresponding classification accuracy to vary across clusters and covariate values. Finally, scalable implementations for high-dimensional markers, e.g., via distributed ADMM, would broaden applicability in modern biomedical and sensor data.

The proposed framework estimates cluster-specific marker-outcome relationships and model-based optimal classification accuracy under a finite latent-cluster elliptical model. The applications illustrate differences in marker profiles and estimated discrimination across fitted clusters. These results do not establish clinical deployment readiness or intrinsically discrete patient subtypes.

\end{section}

\bibliographystyle{biom}
\bibliography{reference}{}
\end{spacing}

\begin{table}[htbp]
  \centering
  \caption{Means (standard deviations) of 500 ARI values for the $k$-means, SP, and OC clustering estimates under various model settings.}
  \begin{adjustbox}{max width=1\linewidth}
    \begin{tabular}{cccccccccccccccc}
    \toprule
& \multicolumn{7}{c}{M1} & &\multicolumn{7}{c}{M2} \\
\cmidrule(rl){2-8} \cmidrule(rl){10-16}
& \multicolumn{3}{c}{$k=2$} & &\multicolumn{3}{c}{$k=3$} & &\multicolumn{3}{c}{$k=2$} & &\multicolumn{3}{c}{$k=3$} \\
\cmidrule(rl){2-4} \cmidrule(rl){6-8} \cmidrule(rl){10-12} \cmidrule(rl){14-16}
   n     & $k$-means    & SP    & OC    &       & $k$-means    & SP   & OC    &       & $k$-means   & SP   & OC    &       & $k$-means    & SP    & OC \\
   \midrule
    250   & 0.835 & 0.916 & 0.919 &       & 0.743 & 0.887 & 0.949 &       & 0.841 & 0.929 & 0.930  &       & 0.744 & 0.915 & 0.956 \\
          & (0.0485) & (0.0361) & (0.0346) &       & (0.0947) & (0.0767) & (0.0517) &       & (0.0492) & (0.0335) & (0.0327) &       & (0.0898) & (0.0666) & (0.0342) \\
    500   & 0.840  & 0.923 & 0.925 &       & 0.757 & 0.955 & 0.959 &       & 0.846 & 0.933 & 0.935 &       & 0.757 & 0.931 & 0.966 \\
          & (0.0348) & (0.0249) & (0.0237) &       & (0.0684) & (0.0689) & (0.0580) &       & (0.0334) & (0.0234) & (0.0229) &       & (0.0655) & (0.0557) & (0.0138) \\
    750   & 0.842 & 0.925 & 0.927 &       & 0.762 & 0.955 & 0.967 &       & 0.849 & 0.935 & 0.937 &       & 0.760  & 0.951 & 0.968 \\
          & (0.0275) & (0.0199) & (0.0194) &       & (0.0547) & (0.0300) & (0.0117) &       & (0.0265) & (0.0171) & (0.0170) &       & (0.0589) & (0.0342) & (0.0106) \\
          \bottomrule
    \end{tabular}%
    \end{adjustbox}
  \label{tab:RI}%
\end{table}%

\begin{table}[H]
  \centering
  \caption{Means (standard deviations) of 500 RSEs for the SP, PML, and oracle estimates of the cluster-specific class mean vectors and cluster-invariant covariance matrix under various model settings.}
  \begin{adjustbox}{max width=1\linewidth}
    \begin{tabular}{cccccccccccccccc}
    \toprule
$\mu$ & \multicolumn{7}{c}{M1} & &\multicolumn{7}{c}{M2} \\
\cmidrule(rl){2-8} \cmidrule(rl){10-16}
& \multicolumn{3}{c}{$k=2$} & &\multicolumn{3}{c}{$k=3$} & &\multicolumn{3}{c}{$k=2$} & &\multicolumn{3}{c}{$k=3$} \\
\cmidrule(rl){2-4} \cmidrule(rl){6-8} \cmidrule(rl){10-12} \cmidrule(rl){14-16}
   n     &  SP    & PML    & Oracle &      & SP    & PML    & Oracle &       & SP    & PML    & Oracle &       & SP    & PML    & Oracle  \\
   \midrule
    250   & 0.105 & 0.110  & 0.102 &       & 0.131 & 0.125 & 0.123 &       & 0.102 & 0.103 & 0.100   &       & 0.132 & 0.125 & 0.125 \\
          & (0.0258) & (0.0322) & (0.0238) &       & (0.0455) & (0.0204) & (0.0180) &       & (0.0258) & (0.0259) & (0.0227) &       & (0.0426) & (0.0154) & (0.0170) \\
    500   & 0.074 & 0.077 & 0.072 &       & 0.093 & 0.089 & 0.086 &       & 0.073 & 0.069 & 0.068 &       & 0.093 & 0.089 & 0.086 \\
          & (0.0174) & (0.0241) & (0.0171) &       & (0.0398) & (0.0111) & (0.0123) &       & (0.0173) & (0.0156) & (0.0163) &       & (0.0393) & (0.0126) & (0.0115) \\
    750   & 0.060  & 0.062 & 0.058 &       & 0.074 & 0.072 & 0.070  &       & 0.058 & 0.055 & 0.054 &       & 0.076 & 0.073 & 0.069 \\
          & (0.0139) & (0.0208) & (0.0140) &       & (0.0320) & (0.0077) & (0.0096) &       & (0.0140) & (0.0127) & (0.0125) &       & (0.0396) & (0.0093) & (0.0091) \\
          \bottomrule
       \toprule
$\Sigma$ & \multicolumn{7}{c}{M1} & &\multicolumn{7}{c}{M2} \\
\cmidrule(rl){2-8} \cmidrule(rl){10-16}
& \multicolumn{3}{c}{$k=2$} & &\multicolumn{3}{c}{$k=3$} & &\multicolumn{3}{c}{$k=2$} & &\multicolumn{3}{c}{$k=3$} \\
\cmidrule(rl){2-4} \cmidrule(rl){6-8} \cmidrule(rl){10-12} \cmidrule(rl){14-16}
   n     & SP    & PML    & Oracle &       & SP    & PML    & Oracle &       & SP    & PML    & Oracle &       & SP    & PML    & Oracle  \\
   \midrule
     250   & 0.032 & 0.035 & 0.034 &       & 0.030  & 0.031 & 0.030  &       & 0.029 & 0.034 & 0.033 &       & 0.030  & 0.030  & 0.030 \\
          & (0.0073) & (0.0097) & (0.0090) &       & (0.0121) & (0.0066) & (0.0040) &       & (0.0073) & (0.0099) & (0.0083) &       & (0.0113) & (0.0043) & (0.0039) \\
    500   & 0.023 & 0.024 & 0.024 &       & 0.022 & 0.021 & 0.021 &       & 0.020 & 0.025 & 0.022 &       & 0.021 & 0.021 & 0.020 \\
          & (0.0055) & (0.0064) & (0.0068) &       & (0.0111) & (0.0042) & (0.0029) &       & (0.0051) & (0.0061) & (0.0057) &       & (0.0104) & (0.0033) & (0.0028) \\
    750   & 0.019 & 0.019 & 0.019 &       & 0.017 & 0.017 & 0.017 &       & 0.017 & 0.019 & 0.018 &       & 0.017 & 0.017 & 0.016 \\
          & (0.0044) & (0.0053) & (0.0052) &       & (0.0090) & (0.0027) & (0.0023) &       & (0.0043) & (0.0057) & (0.0049) &       & (0.0101) & (0.0020) & (0.0023) \\
          \bottomrule
    \end{tabular}%
    \end{adjustbox}
  \label{tab:var}%
  \end{table}%

\begin{table}[htbp]
  \centering
  \caption{Means (correct selection proportions) of 500 estimated number of clusters under various model settings.}
  \begin{adjustbox}{max width=0.45\linewidth}
    \begin{tabular}{cccccccccccccccc}
    \toprule
& \multicolumn{3}{c}{M1} & &\multicolumn{3}{c}{M2} \\
\cmidrule(rl){2-4} \cmidrule(rl){6-8}
$n$ & $k=2$ && $k=3$ & & $k=2$ & & $k=3$ \\
   \midrule
    250   & 2.06  &       & 3.08  &       & 2.07  &       & 3.08 \\
          & (0.938) &       & (0.892) &       & (0.926) &       & (0.932) \\
    500   & 2.02  &       & 3.06  &       & 2.02  &       & 3.05 \\
          & (0.976) &       & (0.940) &       & (0.978) &       & (0.952) \\
    750   & 2.01  &       & 3.01  &       & 2.01  &       & 3.04 \\
          & (0.990) &       & (0.986) &       & (0.994) &       & (0.964) \\
          \bottomrule
    \end{tabular}%
    \end{adjustbox}
  \label{tab:SPIC}%
\end{table}%

\begin{table}[htbp]
  \centering
  \caption{Means (standard deviations) of 500 RSEs for the proposed and oracle estimates of the cluster-specific AUCs under various model settings.}
  \begin{adjustbox}{max width=0.9\linewidth}
    \begin{tabular}{cccccccccccc}
\toprule
& \multicolumn{5}{c}{M1} & &\multicolumn{5}{c}{M2} \\
\cmidrule(rl){2-6} \cmidrule(rl){8-12}
& \multicolumn{2}{c}{$k=2$} & &\multicolumn{2}{c}{$k=3$} & &\multicolumn{2}{c}{$k=2$} & &\multicolumn{2}{c}{$k=3$} \\
\cmidrule(rl){2-3} \cmidrule(rl){5-6} \cmidrule(rl){8-9} \cmidrule(rl){11-12}
      $n$    & Proposed   & Oracle &       & Proposed   & Oracle &       & Proposed   & Oracle  &       & Proposed   & Oracle \\
\midrule
    250   & 0.025 & 0.023 &       & 0.049 & 0.046 &       & 0.024 & 0.023 &       & 0.048 & 0.043 \\
          & (0.0123) & (0.0120) &       & (0.0268) & (0.0190) &       & (0.0119) & (0.0111) &       & (0.0268) & (0.0179) \\
    500   & 0.018 & 0.016 &       & 0.030  & 0.028 &       & 0.017 & 0.016 &       & 0.030  & 0.027 \\
          & (0.0085) & (0.0083) &       & (0.0242) & (0.0133) &       & (0.0089) & (0.0080) &       & (0.0241) & (0.0116) \\
    750   & 0.014 & 0.013 &       & 0.025 & 0.022 &       & 0.014 & 0.013 &       & 0.025 & 0.021 \\
          & (0.0074) & (0.0069) &       & (0.0184) & (0.0101) &       & (0.0069) & (0.0066) &       & (0.0184) & (0.0092) \\
\bottomrule
    \end{tabular}%
    \end{adjustbox}
  \label{tab:AUC_cluster}%
\end{table}%

\begin{table}[htbp]
  \centering
  \caption{Means (standard deviations) of 500 AUC estimates across clusters under model {M1}, with $(p,k)=(8,3)$.}
  \begin{adjustbox}{width=0.4\linewidth}
    \begin{tabular}{cccc}
    \toprule
    $n$     & Cluster 1    & Cluster 2    & Cluster 3 \\
    \midrule
   750   & 0.887 & 0.926 & 0.824 \\
          & (0.0206) & (0.0169) & (0.0264) \\
      500   & 0.891 & 0.927 & 0.833 \\
          & (0.0274) & (0.0247) & (0.0356) \\
          250   & 0.904 & 0.937 & 0.854 \\
          & (0.0329) & (0.0277) & (0.0464) \\
          \midrule \midrule
          230   & 0.909 & 0.941 & 0.869 \\
          & (0.0333) & (0.0273) & (0.0491) \\
    210   & 0.910  & 0.942 & 0.887 \\
          & (0.0566) & (0.0270) & (0.0539) \\
    190   & 0.902 & 0.935 & 0.887 \\
          & (0.0465) & (0.0344) & (0.0940) \\
          \bottomrule
    \end{tabular}%
    \end{adjustbox}
  \label{tab:addlabel}%
\end{table}%

\begin{table}[htbp]
    \centering
    \small
    \caption{Estimates of class means and associated mean differences (with bootstrap standard errors) for the Pima Indians Diabetes dataset, obtained using the PML method with the OC clustering estimator.}
    \label{tab:diabetes}

    \begin{subtable}{\textwidth}
        \centering
        \caption{Cluster-specific class means}
        \label{tab:diabetes_A}
        \begin{tabular}{ccccccc}
            \toprule
            Markers & \multicolumn{2}{c}{No Clustering} & \multicolumn{2}{c}{C1} & \multicolumn{2}{c}{C2} \\
            \cmidrule(lr){2-3}\cmidrule(lr){4-5}\cmidrule(lr){6-7}
            & Non-diabetic & Diabetic & Non-diabetic & Diabetic & Non-diabetic & Diabetic \\
            \midrule
            \textit{age}  & -0.29 (0.063) & \phantom{-}0.52 (0.095) & -0.58 (0.048) & -0.20 (0.111) & -0.02 (0.088) & \phantom{-}1.44 (0.135) \\
            \textit{gtt}  & -0.37 (0.067) & \phantom{-}0.71 (0.077) & -0.49 (0.083) & \phantom{-}0.79 (0.129) & -0.24 (0.084) & \phantom{-}0.63 (0.107) \\
            \textit{dbp}  & -0.13 (0.072) & \phantom{-}0.26 (0.093) & -0.47 (0.098) & -0.20 (0.127) & \phantom{-}0.15 (0.076) & \phantom{-}0.72 (0.096) \\
            \textit{tsft} & -0.16 (0.080) & \phantom{-}0.37 (0.078) & -1.00 (0.082) & \phantom{-}0.27 (0.117) & \phantom{-}0.55 (0.062) & \phantom{-}0.39 (0.080) \\
            \textit{si}   & -0.25 (0.071) & \phantom{-}0.53 (0.080) & -0.47 (0.100) & \phantom{-}0.46 (0.117) & -0.06 (0.090) & \phantom{-}0.50 (0.118) \\
            \textit{bmi}  & -0.18 (0.075) & \phantom{-}0.38 (0.078) & -1.02 (0.081) & \phantom{-}0.28 (0.098) & \phantom{-}0.47 (0.076) & \phantom{-}0.55 (0.099) \\
            \textit{dpf}  & -0.13 (0.069) & \phantom{-}0.29 (0.084) & -0.18 (0.096) & \phantom{-}0.30 (0.123) & -0.20 (0.104) & \phantom{-}0.30 (0.138) \\
            \bottomrule
        \end{tabular}
    \end{subtable}

    \vspace{0.8em}

    \begin{subtable}{\textwidth}
        \centering
        \caption{Between-cluster mean differences (C2$-$C1) within each patient subgroup}
        \label{tab:diabetes_B}
        \begin{tabular}{ccc}
            \toprule
            Markers & Non-diabetic & Diabetic \\
            \midrule
            \textit{age}  & \phantom{-}0.56 (0.104) & \phantom{-}1.64 (0.174) \\
            \textit{gtt}  & \phantom{-}0.25 (0.121) & -0.16 (0.166) \\
            \textit{dbp}  & \phantom{-}0.62 (0.125) & \phantom{-}0.92 (0.163) \\
            \textit{tsft} & \phantom{-}1.55 (0.104) & \phantom{-}0.12 (0.144) \\
            \textit{si}   & \phantom{-}0.41 (0.138) & \phantom{-}0.04 (0.164) \\
            \textit{bmi}  & \phantom{-}1.49 (0.108) & \phantom{-}0.27 (0.134) \\
            \textit{dpf}  & -0.02 (0.138) & \phantom{-}0.00 (0.185) \\
            \bottomrule
        \end{tabular}
    \end{subtable}

    \vspace{0.8em}

    \begin{subtable}{\textwidth}
        \centering
        \caption{Diabetes-associated mean differences within each cluster}
        \label{tab:diabetes_C}
        \begin{tabular}{cccc}
            \toprule
            Markers & No Clustering & C1 & C2 \\
            \midrule
            \textit{age}  & \phantom{-}0.81 (0.113) & \phantom{-}0.38 (0.123) & \phantom{-}1.46 (0.156) \\
            \textit{gtt}  & \phantom{-}1.08 (0.102) & \phantom{-}1.28 (0.155) & \phantom{-}0.87 (0.143) \\
            \textit{dbp}  & \phantom{-}0.38 (0.122) & \phantom{-}0.27 (0.163) & \phantom{-}0.57 (0.122) \\
            \textit{tsft} & \phantom{-}0.53 (0.107) & \phantom{-}1.27 (0.145) & -0.16 (0.103) \\
            \textit{si}   & \phantom{-}0.77 (0.108) & \phantom{-}0.93 (0.149) & \phantom{-}0.56 (0.151) \\
            \textit{bmi}  & \phantom{-}0.57 (0.108) & \phantom{-}1.29 (0.127) & \phantom{-}0.08 (0.125) \\
            \textit{dpf}  & \phantom{-}0.42 (0.108) & \phantom{-}0.48 (0.155) & \phantom{-}0.50 (0.170) \\
            \bottomrule
        \end{tabular}
    \end{subtable}

    \vspace{0.5em}
    \caption*{\footnotesize Note: C1 and C2 denote the fitted OC groups. C1 contains 188 participants: 71 with diabetes and 117 without; C2 contains 200: 58 with diabetes and 142 without. Variables are shown on the standardized analysis scale; \textit{gtt}, \textit{dbp}, \textit{tsft}, \textit{si}, \textit{bmi}, and \textit{dpf} were log-transformed. The abbreviations denote two-hour plasma glucose, diastolic blood pressure, triceps skinfold thickness, two-hour serum insulin, body mass index, and diabetes pedigree function, respectively. Parentheses contain bootstrap standard errors. Panel (c) reports diabetic minus non-diabetic means.}
\end{table}

\begin{table}[H]
\centering
\footnotesize

\caption{Standardized leave-one-marker-out differences in estimated cluster-specific AUCs.}

\label{tab:importance}

\begin{adjustbox}{max width=0.8\linewidth}
\begin{tabular}{cccccccc}
\toprule
\multicolumn{8}{c}{Pima Indian Diabetes Dataset} \\
\midrule
Markers & \textit{age} & \textit{gtt} & \textit{dbp} & \textit{tsft} & \textit{si} & \textit{bmi} & \textit{dpf} \\
\midrule
Cluster 1 & 2.419 & 2.247 & 2.254 & 1.911 & 0.468 & 1.732 & 0.559  \\
Cluster 2 & 3.201 & 1.473 & 1.438 & 1.043 & 0.324 & 1.296 & 1.002 \\
\bottomrule
\end{tabular}
\end{adjustbox}

\vspace{0.5cm}

\begin{adjustbox}{max width=0.8\linewidth}
\begin{tabular}{ccccc}
\toprule
\multicolumn{5}{c}{Cleveland Heart Disease Dataset} \\
\midrule
Markers & \textit{age} & \textit{rbp} & \textit{sc} & \textit{mhr} \\
\midrule
Cluster 1 & 1.169 & 0.842 & 0.145 & 2.589 \\
Cluster 2 & 1.722 & 1.197 & 1.014 & 1.059 \\
Cluster 3 & -0.107 & -0.305 & 0.137 & 0.131 \\
\bottomrule
\end{tabular}
\end{adjustbox}

\label{tab:application}
 \vspace{0.5em}
    \caption*{\footnotesize Note: These standardized contrasts are exploratory summaries. Their magnitudes depend on both the estimated AUC differences and their bootstrap standard errors; post-selection error control is not established here.}
\end{table}
\begin{table}[H]
\centering
\footnotesize

\caption{Standardized differences in estimated AUCs for Cluster $\ell$ using $S_{\ell}(M)$ and $S_{c}(M)$, $\ell,c\in\mathcal{C}$.}

\label{tab:optimal}

\begin{adjustbox}{max width=0.8\linewidth}
\begin{tabular}{ccc}
\toprule
\multicolumn{3}{c}{Pima Indian Diabetes Dataset} \\
\midrule
     & $S_1(M)$     & $S_2(M)$\\
\midrule
    Cluster 1  & 0  & 4.829 \\
    Cluster 2  & 4.244  & 0 \\
\bottomrule
    \end{tabular}%
\end{adjustbox}

\vspace{0.5cm}

\begin{adjustbox}{max width=0.8\linewidth}
\begin{tabular}{cccc}
\toprule
\multicolumn{4}{c}{Cleveland Heart Disease Dataset} \\
\midrule
     &   $S_1(M)$  & $S_2(M)$    & $S_3(M)$ \\
\midrule
    Cluster 1   & 0   & 3.362  & 2.862 \\
    Cluster 2   & 4.300  & 0 & 5.484 \\
    Cluster 3   & 1.484 & 2.018 & 0 \\
\bottomrule
    \end{tabular}%
\end{adjustbox}

\vspace{0.5em}
    \caption*{\footnotesize Note: These standardized contrasts are exploratory summaries. Their magnitudes depend on both the estimated AUC differences and their bootstrap standard errors; post-selection error control is not established here.}
\end{table}

\begin{figure}[H]
\centering
    \includegraphics[width=12cm,height=12cm]{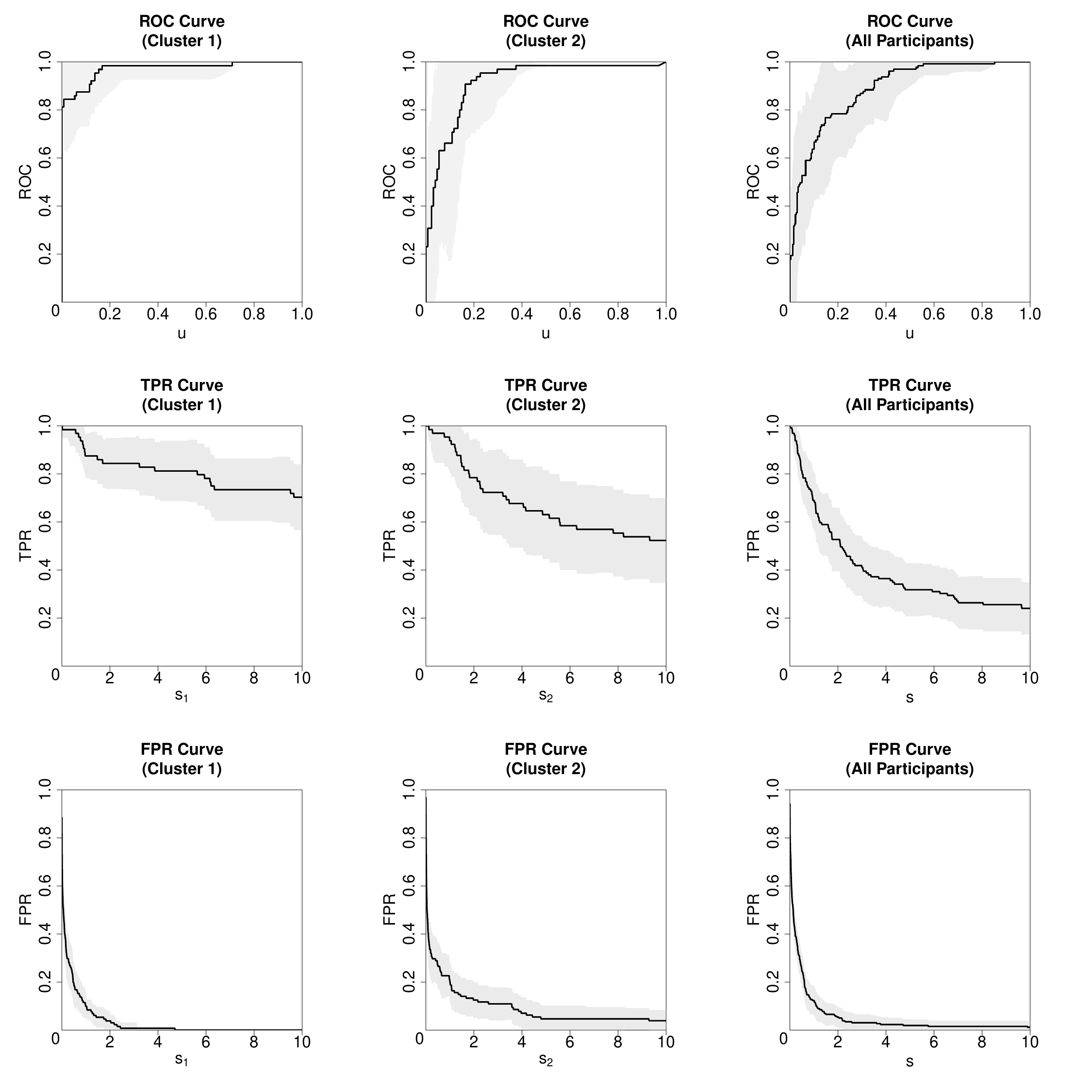}
\caption{\footnotesize ROC, TPR, and FPR curve estimates (black) with 0.95 bootstrap simultaneous confidence bands (gray) for each cluster and all participants in the Pima Indians Diabetes dataset.}
  \label{fig:ROC_pima2}
\end{figure}

\begin{table}[htbp]
    \centering
    \scriptsize
    \setlength{\tabcolsep}{4pt}
    \caption{Estimates of class means and associated mean differences (with bootstrap standard errors) for the Cleveland Heart Disease (HD) dataset, obtained using the PML method with the OC clustering estimator.}
    \label{tab:heart}

    \begin{subtable}{\textwidth}
        \centering
        \caption{Cluster-specific class means}
        \label{tab:heart_A}
        \begin{tabular}{ccccccccc}
            \toprule
            Markers & \multicolumn{2}{c}{No Clustering} & \multicolumn{2}{c}{C1} & \multicolumn{2}{c}{C2} & \multicolumn{2}{c}{C3} \\
            \cmidrule(lr){2-3}\cmidrule(lr){4-5}\cmidrule(lr){6-7}\cmidrule(lr){8-9}
            & No HD & HD & No HD & HD & No HD & HD & No HD & HD \\
            \midrule
            \textit{age} & -0.22 (0.089) & \phantom{-}0.25 (0.081) & -0.47 (0.098) & \phantom{-}0.21 (0.131) & \phantom{-}0.75 (0.162) & \phantom{-}0.27 (0.113) & \phantom{-}1.21 (0.096) & \phantom{-}0.69 (0.152) \\
            \addlinespace[0.4em]
            \textit{rbp} & -0.12 (0.083) & \phantom{-}0.14 (0.093) & -0.19 (0.093) & -0.14 (0.106) & -0.54 (0.214) & \phantom{-}0.44 (0.173) & \phantom{-}1.64 (0.138) & \phantom{-}2.17 (0.178) \\
            \addlinespace[0.4em]
            \textit{sc} & -0.09 (0.088) & \phantom{-}0.11 (0.094) & -0.08 (0.097) & \phantom{-}0.05 (0.132) & -0.44 (0.188) & \phantom{-}0.28 (0.152) & \phantom{-}0.65 (0.137) & \phantom{-}0.56 (0.113) \\
            \addlinespace[0.4em]
            \textit{mhr} & \phantom{-}0.38 (0.077) & -0.47 (0.090) & \phantom{-}0.66 (0.060) & \phantom{-}0.00 (0.100) & -1.40 (0.143) & -1.85 (0.128) & -0.13 (0.064) & \phantom{-}0.06 (0.100) \\
            \bottomrule
        \end{tabular}
    \end{subtable}

    \vspace{1.5em}

    \begin{subtable}{\textwidth}
        \centering
        \caption{Between-cluster mean differences within each patient subgroup}
        \label{tab:heart_B}
        \begin{tabular}{ccccccc}
            \toprule
            Markers & \multicolumn{3}{c}{No HD} & \multicolumn{3}{c}{HD} \\
            \cmidrule(lr){2-4}\cmidrule(lr){5-7}
            & C2$-$C1 & C3$-$C1 & C3$-$C2 & C2$-$C1 & C3$-$C1 & C3$-$C2 \\
            \midrule
            \textit{age} & \phantom{-}1.22 (0.187) & \phantom{-}1.68 (0.127) & \phantom{-}0.46 (0.184) & \phantom{-}0.06 (0.181) & \phantom{-}0.48 (0.206) & \phantom{-}0.43 (0.191) \\
            \addlinespace[0.4em]
            \textit{rbp} & -0.34 (0.228) & \phantom{-}1.84 (0.167) & \phantom{-}2.18 (0.247) & \phantom{-}0.58 (0.203) & \phantom{-}2.31 (0.205) & \phantom{-}1.73 (0.242) \\
            \addlinespace[0.4em]
            \textit{sc} & -0.36 (0.210) & \phantom{-}0.73 (0.166) & \phantom{-}1.09 (0.233) & \phantom{-}0.23 (0.201) & \phantom{-}0.51 (0.181) & \phantom{-}0.28 (0.186) \\
            \addlinespace[0.4em]
            \textit{mhr} & -2.06 (0.152) & -0.79 (0.086) & \phantom{-}1.26 (0.156) & -1.85 (0.163) & \phantom{-}0.07 (0.141) & \phantom{-}1.92 (0.166) \\
            \bottomrule
        \end{tabular}
    \end{subtable}

    \vspace{1.5em}

    \begin{subtable}{\textwidth}
        \centering
        \caption{Heart disease-associated mean differences within each cluster}
        \label{tab:heart_C}
        \begin{tabular}{ccccc}
            \toprule
            Markers & No Clustering & C1 & C2 & C3 \\
            \midrule
            \textit{age} & \phantom{-}0.47 (0.122) & \phantom{-}0.68 (0.156) & -0.48 (0.200) & -0.52 (0.179) \\
            \addlinespace[0.4em]
            \textit{rbp} & \phantom{-}0.27 (0.132) & \phantom{-}0.05 (0.142) & \phantom{-}0.98 (0.271) & \phantom{-}0.53 (0.223) \\
            \addlinespace[0.4em]
            \textit{sc} & \phantom{-}0.19 (0.130) & \phantom{-}0.13 (0.163) & \phantom{-}0.73 (0.242) & -0.09 (0.179) \\
            \addlinespace[0.4em]
            \textit{mhr} & -0.84 (0.113) & -0.66 (0.115) & -0.46 (0.186) & \phantom{-}0.19 (0.115) \\
            \bottomrule
        \end{tabular}
    \end{subtable}

    \vspace{0.5em}
    \caption*{\footnotesize Note: C1, C2, and C3 denote the fitted OC groups. Their heart-disease/no-heart-disease counts are 93/134, 34/17, and 7/11, respectively. Variables are shown on the standardized analysis scale; \textit{rbp}, \textit{sc}, and \textit{mhr} were log-transformed and denote resting blood pressure, serum cholesterol, and maximum heart rate achieved. Parentheses contain bootstrap standard errors. Panel (c) reports heart-disease minus no-heart-disease means. C3 is exploratory; its 18 observations do not establish a reliable clinical decision rule.}
\end{table}

\begin{figure}[H]
\centering
    \includegraphics[width=\linewidth]{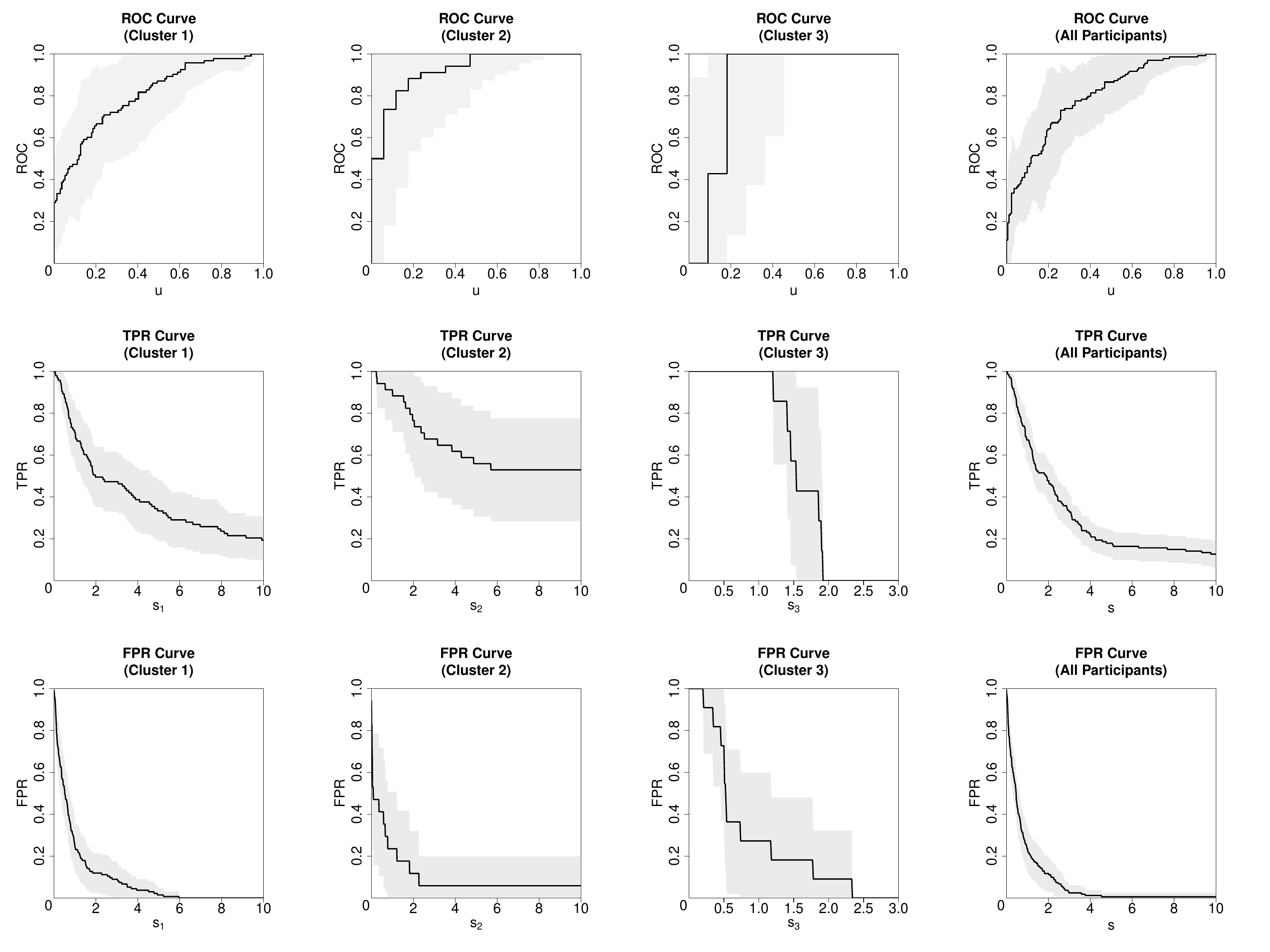}
\caption[]{\footnotesize ROC , TPR, and FPR curve estimates (black) with 0.95 bootstrap simultaneous confidence bands (gray) for each cluster and all participants in the Cleveland Heart Disease dataset.}
  \label{fig:ROC_CLE2}
\end{figure}

\newpage

\appendix

\section*{Appendix}

\renewcommand{\thesection}{A}
\renewcommand{\theequation}{\thesection.\arabic{equation}}
\renewcommand{\thetable}{S\arabic{table}}
\renewcommand{\thefigure}{S\arabic{figure}}
\renewcommand{\thelem}{\thesection.\arabic{aplemma}}

\begin{subsection}{Summary of Notation}
\label{subsec:notation}

\begin{longtable}{@{}p{0.25\textwidth} p{0.7\textwidth}@{}} 
    \caption*{} \label{tab:symbols} \\ 
    \toprule
    \textbf{Symbol} & \textbf{Description} \\
    \midrule
    \endfirsthead 

    \toprule
    \textbf{Symbol} & \textbf{Description} \\
    \midrule
    \endhead 

    \midrule
    \multicolumn{2}{r}{Continued on next page} \\
    \bottomrule
    \endfoot 

    \bottomrule
    \endlastfoot 

$M$ & $p \times 1$ vector of continuous markers with support $\mathcal{M}$ \\

$D$ & True class ($1$: positive outcome; $0$: negative outcome) \\

$k$ & Number of clusters \\

$C$ & Latent cluster indicator with support $\{1,\dots,k\}$ \\

$U$ & $p \times 1$ spherically distributed random vector \\

$Y$, $Y_{d\ell}$ & Transformed variables (\ref{2.4}) \\

$S_{\ell}(M)$ & Optimal composite marker for Cluster $\ell$ (\ref{2.7}) \\

$S(M)$ & Mixture composite marker (\ref{2.10})\\

$\{(\gamma_{0\ell},\gamma_{1\ell})\}$ & Cluster-specific intercepts and positive-outcome effects (\ref{2.1}) \\

$\Sigma$ & Cluster-invariant covariance matrix (\ref{2.1}) \\

$f_{p}$ & Density generator of a spherically distributed random vector \\

$\{\beta_{di}\}$ & Subject-level class effects (\ref{2.2}) \\

$\{\mu_{d\ell}\}$ & Cluster-specific class means (\ref{2.3}) \\

$\theta$ & Parameter vector comprising $\{\mu_{d\ell}\}$ and the unknown upper-triangular elements of $\Sigma$ (\ref{2.3}) \\

$\eta$ & Parameter vector  comprising $\theta$ and $\{\omega_{d\ell}\}$ (\ref{3.1.6}) \\

$f(m \mid d,\ell; \theta)$ & Conditional density of $M$ given $(D,C)$ (\ref{2.3}),  (\ref{2.6}) \\

$g(y)$ & Density of $Y$ (\ref{2.5}) \\

$\varphi_{\ell}$ & Classifier for Cluster $\ell$ (Section \ref{sec:sec2.1})\\

$\mathcal{T}_{\ell}(s_{\ell})$ & TPR at threshold $s_{\ell}$ for Cluster $\ell$ (Section \ref{sec:sec2.1})\\

$\mathcal{F}_{\ell}(s_{\ell})$ & FPR at threshold $s_{\ell}$ for Cluster $\ell$ (Section \ref{sec:sec2.1})\\

$\mathcal{R}_{\ell}(u)$ & ROC curve for Cluster $\ell$ (\ref{2.8}) \\

$\mathcal{A}_{\ell}$ & AUC for Cluster $\ell$ (\ref{2.9}) \\

$\{\omega_{d\ell}\}$ & Class--cluster weights (Remark \ref{rem1}) \\

$\mathcal{G}$ & Partition of $\{1,\dots,n\}$ (beginning of Section \ref{sec:sec3})\\

$\gamma$, $\beta$ & Parameter vectors (beginning of Section \ref{sec:sec3}) \\

$\widehat{\beta}^{\textsc{sp}}$, $\widehat{\gamma}^{\textsc{sp}}$, $\widehat{\Sigma}^{\,\textsc{sp}}$, $\widehat{\omega}^{\textsc{sp}}_{d\ell}$ & SP estimators \\

$\widehat{\mathcal{G}}^{\,\textsc{sp}}$ & SP clustering estimator \\

$\widehat{\mathcal{G}}^{\textsc{oc}}$ & OC clustering estimator\\

$\hat{g}(y)$ & Kernel density estimator of $g(y)$ in (\ref{3.1.4}) \\

$\hat{f}_{h}(m \mid d,\ell; \theta)$ & Plug-in estimator of $f(m \mid d,\ell; \theta)$ in (\ref{3.1.5}) \\

$\hat{\eta}^{\textsc{pml}}$ & PML estimator \\

$\hat{S}_{\ell}(M)$ & Estimator of $S_{\ell}(M)$ (\ref{3.3.1})\\

$\hat{S}(M)$ & Estimator of $S(M)$ (\ref{3.3.9}) \\

$\widehat{\mathcal{T}}_{\ell}(s_{\ell})$ & Estimator of $\mathcal{T}_{\ell}(s_{\ell})$ (\ref{3.3.2}) \\

$\widehat{\mathcal{F}}_{\ell}(s_{\ell})$ & Estimator of $\mathcal{F}_{\ell}(s_{\ell})$ (\ref{3.3.3}) \\

$\widehat{\mathcal{R}}_{\ell}(u)$ & Estimator of $\mathcal{R}_{\ell}(u)$ (\ref{3.3.5}) \\

$\widehat{\mathcal{A}}_{\ell}$ & Estimator of $\mathcal{A}_{\ell}$ (\ref{3.3.5}) \\

$\widehat{\mathcal{A}}$ & Estimator of $\mathcal{A}$ (\ref{3.3.9}) \\

\end{longtable}

\end{subsection}

\begin{subsection}{SP Estimation Procedure}

\begin{subsubsection}{Iterative Mahalanobis Reassignment}
\label{subsec:IS}

For each $\ell=k,\dots,\lfloor \sqrt{n} \rfloor$, we construct an initial partition $\bar{\mathcal{G}}^{\ell}=\{\bar{\mathcal{G}}^{\ell}_{1}, \dots, \bar{\mathcal{G}}^{\ell}_{\ell} \}$ of $\{1, \dots, n \}$  by applying $k$-means to the residuals 
\begin{align*}
M_{i}-\frac{\sum^{n}_{i=1}(1-D_{i})M_{i}}{\sum^{n}_{i=1}(1-D_{i})}-\bigg(\frac{\sum^{n}_{i=1}D_{i}M_{i}}{\sum^{n}_{i=1}D_{i}}-\frac{\sum^{n}_{i=1}(1-D_{i})M_{i}}{\sum^{n}_{i=1}(1-D_{i})}\bigg)D_{i}, ~i=1,\dots,n.
\end{align*}
Given these cluster assignments, we compute $\bar{\gamma}^{\ell}$ as the minimizer of the sum of squares
\begin{align*}
\frac{1}{2}\sum_{i=1}^n \sum^{\ell}_{c=1}I\big(i\in\bar{\mathcal{G}}^{\ell}_{c}\big)\big\|M_{i}-\gamma^{\ell}_{0c}-\gamma^{\ell}_{1c}D_i \big\|^{2},
\end{align*}
where  
\begin{align}
\bar{\gamma}^{\ell}_{0c}=\frac{\sum^{n}_{i=1}(1-D_i)I\big(i\in\bar{\mathcal{G}}^{\ell}_{c}\big)M_{i}}{\sum^{n}_{i=1}(1-D_i)I\big(i\in\bar{\mathcal{G}}^{\ell}_{c}\big)}\text{ and }
\bar{\gamma}^{\ell}_{1c}=\frac{\sum^{n}_{i=1}D_{i}I\big(i\in\bar{\mathcal{G}}^{\ell}_{c}\big)M_{i}}{\sum^{n}_{i=1}D_{i}I\big(i\in\bar{\mathcal{G}}^{\ell}_{c}\big)}
-\bar{\gamma}^{\ell}_{0c},~c=1,\dots,\ell.\label{A.1}
\end{align} 
The subject-level coefficient estimates are then given by
\begin{align}
\bar{\beta}^{\ell}= \sum_{c = 1}^{\ell} \big(I\big(1 \in \bar{\mathcal{G}}^{\ell}_{c}\big), \dots, I\big(n \in \bar{\mathcal{G}}^{\ell}_{c}\big) \big)^{\top} \otimes \bar{\gamma}^{\ell}_{c}.\label{A.2}
\end{align} 

To enhance the accuracy of $\bar{\mathcal{G}}^{\ell}$ and $\bar{\gamma}^{\ell}$, we refine these cluster assignments based on 
\begin{align}
\textsc{SD}_{ic}=\big(M_{i}-\bar{\gamma}^{\ell}_{0c}-\bar{\gamma}^{\ell}_{1c}D_i\big)^{\top}\bar{\Sigma}^{-1}\big(M_{i}-\bar{\gamma}^{\ell}_{0c}-\bar{\gamma}^{\ell}_{1c}D_i\big), ~i=1,\dots,n,~ c=1,\dots,\ell, \label{A.3}
\end{align}
with 
$\bar{\Sigma}=\frac{1}{n}\sum^{n}_{i=1}\sum^{\ell}_{c=1} I\big(i \in \bar{\mathcal{G}}^{\ell}_{c}\big)\big(M_{i}-\bar{\gamma}^{\ell}_{0c}-\bar{\gamma}^{\ell}_{1c}D_i\big)\big(M_{i}-\bar{\gamma}^{\ell}_{0c}-\bar{\gamma}^{\ell}_{1c}D_i\big)^{\top}$.
Each observation $i$ is reassigned to the cluster attaining the minimum squared distance:
\begin{align}
\text{Assign observation $i$ to } \widehat{\mathcal{G}}^{\,\textsc{imr},\ell}_{c_{0}} \text{ such that } \textsc{SD}_{ic_{0}}=\min_{\{1\leq c \leq \ell\} } \,\textsc{SD}_{ic},~ i=1,\dots, n.
\label{A.4}
\end{align}
Replacing $\bar{\mathcal{G}}^{\ell}$ with
 $\widehat{\mathcal{G}}^{\,\textsc{imr},\ell}$ in (\ref{A.1}) and (\ref{A.2}) yields the updated estimators $\hat{\gamma}^{\textsc{imr},\ell}$ and $\hat{\beta}^{\textsc{imr},\ell}$. Similarly, replacing $\bar{\mathcal{G}}^{\ell}$ and $\bar{\gamma}^{\ell}$ with $\widehat{\mathcal{G}}^{\,\textsc{imr},\ell}$ and $\hat{\gamma}^{\textsc{imr},\ell}$, respectively, in (\ref{A.3}) yields the updated estimator $\widehat{\Sigma}^{\textsc{imr}}$. 
This refinement process is iterated by alternating between (\ref{A.3}) and (\ref{A.4}) until a specified convergence criterion is met.
\end{subsubsection}

\begin{subsubsection}{Computational Algorithm}
\label{subsec:Algorithm}

Let $M_{i}^{w}=W^{1/2}M_i$, $\beta_{di}^{w}=W^{1/2}\beta_{di}$, $\gamma_{d\ell}^{w}=W^{1/2}\gamma_{d\ell}$. The optimization problem in (\ref{3.1.1}) can be equivalently written as
\vspace{-0.05in}
\begin{align}
&\text{Minimize }\frac{1}{2} \sum_{i=1}^n \|M_{i}^{w}-\beta_{0i}^{w}-\beta_{1i}^{w}D_{i}\|^{2} + \lambda\sum^{n}_{i=1}\min_{1\leq \ell\leq k} \sum^{1}_{d=0}\big\|\delta_{d\ell i} \big\|_{1}  \nonumber \\
&\text{subject to } \beta_{di}^{w} -\gamma_{d\ell}^{w}=\delta_{d\ell i}, ~d=0,1, ~\ell = 1,\dots, k, ~i=1,\dots,n.
\label{A.5}
\end{align}
Because the objective function is separable in $\beta^{w}$ and $\delta$, we minimize the augmented Lagrangian via ADMM:
\begin{align}
 &\frac{1}{2} \sum_{i=1}^n \|M_{i}^{w}-\beta_{0i}^{w}-\beta_{1i}^{w}D_{i}\|^{2}+ \lambda\sum^{n}_{i=1}\min_{1\leq \ell\leq k} \sum^{1}_{d=0}\big\|\delta_{d\ell i} \big\|_{1}
 +\sum_{i=1}^{n} \sum_{\ell=1}^k \sum_{d=0}^1 \nu_{d\ell i}^{\top} (\beta_{di}^{w}-\gamma_{d\ell}^{w}-\delta_{d\ell i})\nonumber\\
 &\quad+\frac{1}{2}\sum_{i=1}^{n} \sum_{\ell=1}^k \sum_{d=0}^1  \big\| \beta_{di}^{w}-\gamma_{d\ell}^{w}-\delta_{d\ell i}\big\|^2, \hspace{3in}\label{A.6}
\end{align}
where $\{\nu_{d\ell i}\}$ are the Lagrange multipliers. 

Denote by $\hat{\gamma}^{(s)}$, $\hat{\beta}_i^{(s)}$, $\delta_{\ell i}^{(s)}=(\delta_{0\ell i}^{(s)\top},\delta_{1\ell i}^{(s)\top})^{\top}$, and $\nu_{\ell i}^{(s)}=(\nu_{0\ell i}^{(s)\top},\nu_{1\ell i}^{(s)\top})^{\top}$ the ADMM iterates at iteration $s\geq 0$ for a fixed $\lambda$, with initial values $\delta_{\ell i}^{(0)} =\text{diag}( W^{1/2},W^{1/2})(\hat{\beta}^{\textsc{imr}}_{i} - \hat{\gamma}^{\textsc{imr}}_{\ell})$ and $\nu_{\ell i}^{(0)} = 0$ for all $\ell,i$. Here, $\hat{\beta}^{\textsc{imr}}$ is selected from $\{\hat{\beta}^{\textsc{imr},\ell}: \ell=k,\dots,\lfloor \sqrt{n} \rfloor\}$, and $\hat{\gamma}^{\textsc{imr}}$ is set to $\hat{\gamma}^{\textsc{imr},k}$. The shrinkage sequence $\lambda_{1} < \dots < \lambda_{J}$ is selected on the interval $[\lambda_{1}, \lambda_{J}]$.
The SP estimator is computed by the following iterative scheme for $s\geq 0$:
\begin{align}
\hspace{-0.65in}&\hat{\gamma}^{(s+1)}= \bigg(n I_{2kp}- 1_k^{\top} \otimes \sum^{n}_{i=1}(A_{0}+D_{i}A_{1})\bigg)^{-1} \sum_{i=1}^n\left(-
\begin{pmatrix}
\delta_{1i}^{(s)}-\nu_{1i}^{(s)} \\
\vdots \\
\delta_{ki}^{(s)}-\nu_{ki}^{(s)}  \\
\end{pmatrix}+ (A_{0}+D_{i}A_{1})\right. \nonumber\\
&\hspace{0.5in}\left. \left(
 \begin{pmatrix}
 M^{w}_i \\
 D_i M^{w}_i \\
 \end{pmatrix} +\sum_{\ell=1}^k \Big( \delta_{\ell i}^{(s)}-\nu_{\ell i}^{(s)} \Big)\right) \right),\label{A.7} \\
&\hat{\beta}_i^{(s+1)}=((1-D_{i})B_{0}+D_{i}B_{1})
 \left(\begin{pmatrix}
 M^{w}_i \\
 D_i M^{w}_i \\
 \end{pmatrix}
  +\sum_{\ell=1}^k \Big( \hat{\gamma}_{\ell}^{(s+1)} + \delta_{\ell i}^{(s)}-\nu_{\ell i}^{(s)} \Big)  \right), \label{A.8} \\
&\delta_{d\ell i}^{(s+1)}=I\Big(L_i^{(s+1)} \neq \ell \Big) \Big(\hat{\beta}_{di}^{(s+1)}-\hat{\gamma}_{d\ell}^{(s+1)}+\nu_{d\ell i}^{(s)} \Big) + I\Big(L_i^{(s+1)} = \ell \Big)\delta_{d\ell i}^{*(s+1)}, \label{A.9}\\
&\nu_{\ell i}^{(s+1)}=\nu_{\ell i}^{(s)}+\hat{\beta}_{i}^{(s+1)}-\hat{\gamma}_{\ell}^{(s+1)}-\delta_{\ell i}^{(s+1)}, ~d=0,1, ~\ell=1,\dots, k, ~i=1,\dots, n,
\label{A.10}
\end{align}
where 
\begin{align*}
&A_{d}=1_k \otimes \begin{pmatrix}
\frac{1}{k+1}\big((1-d)+\frac{d}{k^2+2k}\big)I_p& -\frac{d}{k^2+2k}I_p \\
-\frac{d}{k^2+2k}I_p & \big(\frac{1-d}{k}-\frac{d}{k^2+2k} \big) I_p \\
\end{pmatrix}, ~
B_{d}=\begin{pmatrix}
(k+1)I_p & d I_p \\
d I_p & (k+d) I_p \\
\end{pmatrix}^{-1}, \\
&P\big(L_i^{(s+1)}=\ell\big)
= \displaystyle\frac{1}{\big|\argmin_{\{1\leq c\leq k\}}\xi_{ci}^{(s+1)}\big|} \, I\Big(\ell \in
\argmin_{\{1\leq c\leq k\}}\xi_{ci}^{(s+1)}\Big),  \\
&\xi_{\ell i}^{(s+1)}= \sum_{d=0}^1 \Big(\lambda  \Vert {\delta}_{d\ell i}^{*(s+1)}\Vert_1+\frac{1}{2} \big\Vert \hat{\beta}_{di}^{(s+1)}-\hat{\gamma}_{d\ell}^{(s+1)}+\nu_{d\ell i}^{(s)}-{\delta}_{d\ell i}^{*(s+1)} \big\Vert^2\Big),\text{ and}\\
&\delta_{d\ell i}^{*(s+1)}=\bigg( \max \bigg\{0, 1-\frac{\lambda}{\big|\big(\hat{\beta}_{di}^{(s+1)}-\hat{\gamma}_{d\ell}^{(s+1)}+\nu_{d\ell i}^{(s)}\big)_j\big|} \bigg\}  \big( \hat{\beta}_{di}^{(s+1)}-\hat{\gamma}_{d\ell}^{(s+1)}+\nu_{d\ell i}^{(s)} \big)_j \bigg).\hspace{1in}
\end{align*}
Following Section 3.3 in \cite{boyd2011distributed}, we terminate the algorithm once the primal residual
$(\sum_{i=1}^n\sum_{\ell=1}^k \sum_{d=0}^1\|\widehat\beta^{(s)}_{di}
-\widehat\gamma^{(s)}_{d\ell}-\widehat\delta^{(t)}_{d \ell i}\|^2)^{1/2}$
and the dual residual
$(\sum_{i=1}^n\sum_{d=0}^1 \|\sum_{c=1}^k(\widehat\delta^{(s)}_{id\ell}-\widehat\delta^{(s-1)}_{id\ell})\|^2
+\sum_{\ell=1}^k\sum_{d=0}^1 \|\sum_{i=1}^n(\widehat\delta^{(s)}_{id\ell}-\widehat\delta^{(s-1)}_{id\ell})\|^2)^{1/2}$,
fall below prescribed tolerances. Since the $(\beta,\gamma)$- and $\delta$-updates are the exact minimizer of their subproblem, the output then satisfies the KKT conditions of (\ref{A.5}) up to these tolerances. This result establishes convergence of the numerical iterates to a stationary point, but does not guarantee that the limiting point is a global minimizer of (\ref{3.1.1}).
\end{subsubsection}

\end{subsection}

\begin{subsection}{Assumptions}
\label{subsec:Assumptions}

Let $\mathcal{B}$, $\Gamma$, and $\mathcal{H}$ denote the compact parameter spaces of $\beta$, $\gamma$, and $\eta$, respectively, and let $\beta^{\text{o}}$ denote the true parameter vector. 
Define $D_{\gamma}=\min_{\{(\ell_1,\ell_2):\ell_1 \neq \ell_2\}}\sum_{d=0}^1 \|W^{1/2}(\gamma^{\text{o}}_{d\ell_{1}} - \gamma^{\text{o}}_{d\ell_{2}})\|_{1}$ and $\mathcal{M}_{n}=\{M_{1},\dots,M_{n}\}$.
The following assumptions are imposed to establish the local oracle property of the SP estimator $(\hat{\beta}^{\textsc{sp}},\hat{\gamma}^{\textsc{sp}})$:
\begin{itemize}
 \item[A1.] $\E[U^{2}]<\infty$.
 \item[A2.] $\mathcal{B}=\{\beta:\max_{i} \sum_{d=0}^1\|W^{1/2}(\beta_{di}-\beta^{\text{o}}_{di} )\|_{1} \leq D_{\gamma}/4\}$ and $\Gamma=\{\gamma:\max_{\ell} \sum_{d=0}^1\|W^{1/2}$ $(\gamma_{d\ell}-\gamma^{\text{o}}_{d\ell})\|_{1}\leq D_{\gamma}/4\}$.
  \item[A3.] $\lambda \geq  n^{\alpha}$ for some sufficiently small fixed $\alpha>0$.
\end{itemize}
Assumption {A1} implies a second moment condition on the identically distributed random variables $U_{1},\dots, U_{p}$, which is required to establish the asymptotic normality of the oracle estimator $\hat{\gamma}^{\text{or}}$ and provide sufficient condition over their tail behavior.
Assumptions {A2} and {A3} ensure that, with probability converging to one, the strict inequality $\textsc{SS}(\beta,\gamma) > \textsc{SS}(\hat{\beta}^{\text{or}},\hat{\gamma}^{\text{or}})$ holds for all $(\beta, \gamma) \in \mathcal{B} \times \Gamma$ with $(\beta, \gamma)\neq (\hat{\beta}^{\text{or}}, \hat{\gamma}^{\text{or}})$.

Define, for $t=0,\dots,q$, $r=0,1$, and $q=0,1,2$,
\begin{align*}
    M_{tr}^{q}(M,m,d,\ell)=&~\big(\partial_{\eta}\big(Y+(-1)^r y_{d\ell}\big)\big)^{\otimes q} I(t=q)+
\partial_{\eta}^2\big(Y+(-1)^r y_{d\ell}\big)I( (t,q)=(1,2))\text{ and}\\
f^{[q]}(m,d,\ell;\eta)=&~\sum_{s=0}^q \binom{q}{s}\big(\partial_{\eta}^s \omega_{d\ell} \, w(y_{d\ell})\big) \sum_{t=0}^{q-s} \sum_{r=0}^1 \partial_{y}^t \{\E[M_{t r}^{q-s}(M,m,d,\ell) \mid Y=y]g(y;\theta)\}.
\end{align*}
Additional assumptions are imposed for the large-sample properties of the PML estimator $\tilde{\eta}$:
\begin{itemize}
\item[A1$^{\prime}$.] $\E\big[U^{8} \big]<\infty$.
\item[A4.] $h = h_0 n^{-\delta}$ for $\delta \in (1/8, 1/5)$ and some constant $h_0>0$. 
\item[A5] $\partial_{y}^t \{\E[M_{t r}^{q}(M,m,d,\ell) \mid Y=y]g(y;\theta)\}$ is bounded for $m\in \mathcal{M}_{n}$ and Lipschitz continuous in $(y,\eta)$ for each $t=0,\dots,q$, $r=0,1$, and $q=0,1,2$, with Lipschitz constants independent of $m$.
\item[A6.] $\min_{\{i,d,\ell\}}\inf_{\eta} f^{[0]}(M_i,d,\ell;\eta)>f_0$ for some constant $f_0>0$.
\item[A7.] $V$ is positive definite.
\end{itemize}
Assumption {A1$^{\prime}$} imposes a stronger moment condition than {A1}, which is required to establish the uniform consistency of the second-order partial derivatives of the conditional density estimator with respect to the covariance matrix. Assumption {A4} specifies the bandwidth rate required for the $\sqrt{n}$-consistency of $\tilde{\eta}$. Assumption {A5} imposes smoothness conditions required for the uniform convergence of the function estimators to their true targets. The uniform positivity condition over the observed sample $\mathcal{M}_{n}$ in assumption {A6} is a mild condition for establishing the consistency and asymptotic normality of $\tilde{\eta}$. Assumptions {A6} and {A7} provide additional conditions for asymptotic normality.

Define 
\begin{align*}
f(m\mid\ell)=\sum^{1}_{d=0}f(m\mid d,\ell;\theta^{\text{o}})\,\omega_{d\ell} \text{ and }
\pi_{\ell}(m)=\frac{f(m \mid 1,\ell;\theta^{\text{o}})\, \omega_{1\ell}}{f(m\mid \ell)}.
\end{align*}
To derive the asymptotic properties of the cluster-specific ROC curve and AUC estimators,
we further impose the following assumption:
\begin{itemize}
\item[A8.] $\sup_{m}f(m\mid\ell)<\infty$ for $\ell\in\mathcal{C}$
\item[A9.] $\sup_{\{0\leq u\leq \sup_{m}f(m|\ell)\}}\int_{\{u\leq (\pi_{\ell}(m_{1})-\pi_{\ell}(m_{2}))^{2}\leq u+(nh)^{-1}\}}I(\pi_{\ell}(m_{1})\neq \pi_{\ell}(m_{2}))(f(m_1\mid \ell)\, f(m_2\mid \ell))^{1/2}$ $dm_{1}dm_{2}=O(h^{1/2})$, $\int e^{-nh\min\{f(m_1\mid \ell), f(m_2\mid \ell)\}}f(m_1\mid \ell)\, f(m_2\mid \ell)dm_{1}dm_{2}=o(n^{-1/2})$, and $\int_{\{\pi_{\ell}(m_{1})= \pi_{\ell}(m_{2})\}}$ $f(m_{1}\mid\ell)f(m_{2}\mid \ell)dm_{1}dm_{2}=0$ for 
$\ell\in\mathcal{C}$.
\end{itemize}

\end{subsection}

\begin{subsection}{Local Oracle Property of the SP Estimator}

\label{sub:Oracle}

Under assumptions {A2} and {A3}, the SP estimator $(\hat{\beta}^{\textsc{sp}},\hat{\gamma}^{\textsc{sp}})$ possesses the local oracle property if, with probability converging to one, the strict inequality
\begin{align*}
    \textsc{SS}(\beta,\gamma) > \textsc{SS}\big(\hat{\beta}^{\text{or}},\hat{\gamma}^{\text{or}}\big)~\forall (\beta, \gamma)\neq (\hat{\beta}^{\text{or}},\hat{\gamma}^{\text{or}}).
\end{align*}
It suffices to show that, with probability converging to one,
\begin{align*}
 \textsc{SS}(\beta^*,\gamma^*) > \textsc{SS}\big(\hat{\beta}^{\text{or}},\hat{\gamma}^{\text{or}}\big)  \text{ and }
   \textsc{SS}(\beta,\gamma) \geq \textsc{SS}(\beta^*,\gamma^*),
\end{align*}
 where 
\begin{align*}
    \gamma^*_{d\ell}=\frac{1}{|\mathcal{G}^{\text{o}}_\ell|}\sum_{\{i \in \mathcal{G}^{\text{o}}_{\ell}\}} \beta_{di}\text{ and }\beta_{di}^*=\sum_{\ell=1}^k  I\big(i \in \mathcal{G}^{\text{o}}_{\ell}\big) \gamma^*_{d\ell},~d=0,1,~\ell=1,\dots,k,~i=1,\dots,n.
\end{align*}

By the definition of $(\beta^*,\gamma^*)$, we have $\sum^{n}_{i=1}\min_{1\leq \ell\leq k} \sum^{1}_{d=0}\big\|W^{\frac{1}{2}}(\beta_{di}^* -\gamma^*_{d\ell})\big\|_{1}=0$. Therefore, 
\begin{align}
\textsc{SS}\big(\beta^*,\gamma^*\big) =&~
\frac{1}{2} \sum_{i=1}^n (M_{i}-\beta_{0i}^*-\beta_{1i}^* D_{i})^{\top}W(M_{i}-\beta_{0i}^* -\beta_{1i}^* D_{i}) \nonumber \\
=&~\frac{1}{2} \sum_{i=1}^n \sum^{k}_{\ell=1}I(C_{i}=\ell)(M_{i}-\gamma_{0\ell}^*-\gamma_{1\ell}^* D_{i})^{\top}W(M_{i}-\gamma_{0\ell}^*-\gamma_{1\ell}^* D_{i})\stackrel{\triangle}{=}\textsc{SS}_{W}(\gamma^*).\label{A.1.4}
\end{align}
Since $\hat{\gamma}^{\text{or}}$ is the unique minimizer of $\textsc{SS}_{W}(\gamma)$, it follows that
\begin{align}
\textsc{SS}\big(\beta^*,\gamma^*\big) > \textsc{SS}\big(\hat{\beta}^{\text{or}},\hat{\gamma}^{\text{or}}\big)~\forall (\beta^{*}, \gamma^{*})\neq (\hat{\beta}^{\text{or}},\hat{\gamma}^{\text{or}}). \label{A.1.5}
\end{align} 
We expand the first term in $\textsc{SS}(\beta,\gamma)$ as a first-order Taylor series around $\beta = \beta^*$, which yields the following expression:
\begin{align}
    \textsc{SS}(\beta,\gamma) - \textsc{SS}(\beta^*,\gamma^*) =& ~ - \sum_{i=1}^n \big(M_i - \bar{\beta}_{0i} - \bar{\beta}_{1i}D_{i}\big)^{\top} W \big(\beta_{0i} - \beta_{0i}^*\big) 
   -\sum_{i=1}^n D_{i} \big(M_i - \bar{\beta}_{0i} - \bar{\beta}_{1i}D_{i}\big)^{\top} W  \nonumber\\
    &~ \big(\beta_{1i} - \beta_{1i}^*\big) + \lambda\sum^{n}_{i=1}\min_{1\leq \ell\leq k} \sum^{1}_{d=0}\big\|W^{\frac{1}{2}}(\beta_{di} -\gamma_{d\ell})\big\|_{1}
    \overset{\Delta}{=} I_1 + I_2 + I_3, \label{A.1.6}
\end{align}
where $\bar{\beta}= \varsigma \beta+ (1 - \varsigma) \beta^*$ for some $\varsigma \in (0,1)$. 

A direct calculation leads to the following expressions for $I_{1}$ and $I_{2}$:
\vspace{-0.01in}
\begin{align}
    I_1= &~-\sum_{\ell=1}^k \sum_{\{i \in \mathcal{G}^{\text{o}}_{\ell}\}} \big(M_i - \bar{\beta}_{0i} - \bar{\beta}_{1i}D_{i}\big)^{\top} W \sum_{\{j \in \mathcal{G}^{\text{o}}_{\ell}\}} \frac{\beta_{0i}-\beta_{0j}}{| \mathcal{G}^{\text{o}}_{\ell} |}\nonumber  \\
    = &~\sum_{\ell=1}^k\sum_{\{i,j \in \mathcal{G}^{\text{o}}_{\ell}, i<j\}} \frac{\big(M_i - \bar{\beta}_{0i} - \bar{\beta}_{1i}D_{i}-(M_j - \bar{\beta}_{0j} - \bar{\beta}_{1j}D_{j})\big)^{\top} W (\beta_{0i}-\beta_{0j})}{| \mathcal{G}^{\text{o}}_{\ell} |}\label{A.1.7}
\end{align}
and
\vspace{-0.05in}
\begin{align}
   I_2=&~ -\sum_{\ell=1}^k \sum_{\{i \in \mathcal{G}^{\text{o}}_{\ell}\}} D_i \big(M_i - \bar{\beta}_{0i} - \bar{\beta}_{1i}D_{i}\big)^{\top} W \sum_{\{j \in \mathcal{G}^{\text{o}}_{\ell}\}} \frac{\beta_{1i}-\beta_{1j}}{| \mathcal{G}^{\text{o}}_{\ell} |}\nonumber  \\
    =&~ \sum_{\ell=1}^k\sum_{\{i,j \in \mathcal{G}^{\text{o}}_{\ell}, i<j\}} \frac{\big(D_i (M_i - \bar{\beta}_{0i} - \bar{\beta}_{1i}D_{i})-D_j(M_j - \bar{\beta}_{0j} - \bar{\beta}_{1j}D_{j})\big)^{\top} W (\beta_{1i}-\beta_{1j})}{| \mathcal{G}^{\text{o}}_{\ell} |}\label{A.1.2.7}.
\end{align}
By the Cauchy-Schwarz inequality and Markov's inequality, under assumption {A1}, we obtain
\begin{align}
&P\big(\big|I_1\big| > n^{\alpha} c_{0n}\big) \nonumber \\ 
 &\leq P\Bigg(\sum_{\ell=1}^k\sum_{\{i,j \in \mathcal{G}_{\ell}^{\text{o}}, i<j\}} \frac{\big\Vert W^{\frac{1}{2}}\big(M_i - \bar{\beta}_{0i} - \bar{\beta}_{1i}D_{i}-(M_j - \bar{\beta}_{0j} - \bar{\beta}_{1j}D_{j})\big)\big\Vert \big\Vert W^{\frac{1}{2}} (\beta_{0i}-\beta_{0j}) \big\Vert}{| \mathcal{G}_{\ell}^{\text{o}} |} \nonumber >n^{\alpha} c_{0n}\Bigg) \nonumber \\
&\leq \frac{1}{n^{\alpha}c_{0n}}\sum_{\ell=1}^k\sum_{\{i,j \in \mathcal{G}_{\ell}^{\text{o}}, i<j\}} \frac{\E\Big[\big\Vert W^{\frac{1}{2}}\big(M_i - \bar{\beta}_{0i} - \bar{\beta}_{1i}D_{i}-(M_j - \bar{\beta}_{0j} - \bar{\beta}_{1j}D_{j})\big)\big\Vert \Big]\big\Vert W^{\frac{1}{2}} (\beta_{0i}-\beta_{0j})\big\Vert}{| \mathcal{G}_{\ell}^{\text{o}} |} \nonumber\\
&\longrightarrow 0 \text{ and }\label{A.1.8}
\end{align}
\begin{align}
&P\big(\big|I_2\big| > n^{\alpha} c_{1n}\big) \nonumber \\ 
 &\leq P\Bigg(\sum_{\ell=1}^k\sum_{\{i,j \in \mathcal{G}_{\ell}^{\text{o}}, i<j\}} \frac{\big\Vert W^{\frac{1}{2}}\big(D_i (M_i - \bar{\beta}_{0i} - \bar{\beta}_{1i}D_{i})-D_j(M_j - \bar{\beta}_{0j} - \bar{\beta}_{1j}D_{j})\big)\big\Vert \big\Vert W^{\frac{1}{2}} (\beta_{1i}-\beta_{1j}) \big\Vert}{| \mathcal{G}_{\ell}^{\text{o}} |} \nonumber >n^{\alpha} c_{1n}\Bigg) \nonumber \\
&\leq \frac{1}{n^{\alpha}c_{1n}}\sum_{\ell=1}^k\sum_{\{i,j \in \mathcal{G}_{\ell}^{\text{o}}, i<j\}} \frac{\E\Big[\big\Vert W^{\frac{1}{2}}\big(D_i (M_i - \bar{\beta}_{0i} - \bar{\beta}_{1i}D_{i})-D_j(M_j - \bar{\beta}_{0j} - \bar{\beta}_{1j}D_{j})\big)\big\Vert \Big]\big\Vert W^{\frac{1}{2}} (\beta_{1i}-\beta_{1j})\big\Vert}{| \mathcal{G}_{\ell}^{\text{o}} |} \nonumber\\
&\longrightarrow 0 \text{ as }n \longrightarrow \infty \text{ for some sufficiently small fixed } \alpha>0,\label{A.1.2.8}
\end{align}
where
\begin{align*}
c_{0n}=\sum_{\ell=1}^k \sum_{\{i,j \in \mathcal{G}_{\ell}^{\text{o}}, i<j\}} \frac{\big\Vert W^{\frac{1}{2}} (\beta_{0i}-\beta_{0j})\big\Vert}{| \mathcal{G}_{\ell}^{\text{o}}|}\text{ and }c_{1n}=\sum_{\ell=1}^k \sum_{\{i,j \in \mathcal{G}_{\ell}^{\text{o}}, i<j\}} \frac{\big\Vert W^{\frac{1}{2}} (\beta_{1i}-\beta_{1j})\big\Vert}{| \mathcal{G}_{\ell}^{\text{o}}|}.
\end{align*} 
Consequently, by (\ref{A.1.8}) and (\ref{A.1.2.8}), 
\begin{align}
    I_1 \geq -n^{\alpha} c_{0n}(1+o_p(1))\text{ and }I_2 \geq -n^{\alpha} c_{1n}(1+o_p(1)). \label{A.1.10}
\end{align}

For $i \in \mathcal{G}^{\text{o}}_{\ell}$ and $\ell \neq \ell'$, assumption {A2} and the triangle inequality give
\begin{align*}
  \sum^{1}_{d=0}\big\|W^{\frac{1}{2}}(\beta_{di} - \gamma_{d\ell'} )\big\|_{1}  \geq   \sum^{1}_{d=0} \big(\big\Vert W^{\frac{1}{2}}(\gamma_{d\ell}^{\text{o}} - \gamma_{d\ell'}^{\text{o}}) \big\Vert_1 - \big\Vert W^{\frac{1}{2}}(\gamma_{d\ell'} - \gamma_{d\ell'}^{\text{o}}) \big\Vert_1 -\big\Vert W^{\frac{1}{2}}(\beta_{di} - \beta_{di}^{\text{o}}) \big\Vert_1\big)
       >\frac{D_{\gamma}}{2}
 \end{align*}
 and
 \vspace{-0.05in}
 \begin{align*}
 \sum^{1}_{d=0} \big\Vert W^{\frac{1}{2}}(\beta_{di} - \gamma_{d\ell}) \big\Vert_1 \leq &~ \sum^{1}_{d=0} \Big( \big\Vert W^{\frac{1}{2}}(\gamma_{d\ell} - \gamma_{d\ell}^{\text{o}})\big\Vert_1
       +  \big\Vert W^{\frac{1}{2}}(\beta_{di} - \beta_{di}^{\text{o}}) \big\Vert_1\Big) < \frac{D_{\gamma}}{2}.
\end{align*}
These bounds allow us to derive the following inequality for $I_{3}$:
\vspace{-0.05in}
\begin{align}
    &I_3=\lambda \sum_{\ell=1}^k \sum_{\{i \in \mathcal{G}^{\text{o}}_{\ell}\}} \sum^{1}_{d=0} \big\Vert W^{\frac{1}{2}}(\beta_{di}-\gamma_{d\ell}) \big\Vert_1 \nonumber \\
    &=\lambda \sum_{\ell=1}^k \sum_{\{i,j \in \mathcal{G}^{\text{o}}_{\ell}\}} \sum^{1}_{d=0}\frac{ \big\Vert W^{\frac{1}{2}}(\beta_{di}-\gamma_{d\ell}) \big\Vert_1 +\big\Vert W^{\frac{1}{2}}(\beta_{dj}-\gamma_{d\ell}) \big\Vert_1 }{2| \mathcal{G}^{\text{o}}_{\ell} |}\nonumber\\
        & \geq  \lambda \sum_{\ell=1}^k \sum_{\{i,j \in \mathcal{G}^{\text{o}}_{\ell},i<j\}} \sum^{1}_{d=0}\frac{\big\Vert W^{\frac{1}{2}}(\beta_{di}-\beta_{dj}) \big\Vert_{1}}{ | \mathcal{G}^{\text{o}}_{\ell} |}\geq  \lambda \sum_{\ell=1}^k \sum_{\{i,j \in \mathcal{G}^{\text{o}}_{\ell},i<j\}} \sum^{1}_{d=0}\frac{\big\Vert W^{\frac{1}{2}}(\beta_{di}-\beta_{dj}) \big\Vert}{ | \mathcal{G}^{\text{o}}_{\ell} |}.
    \label{A.1.13} 
\end{align}
Substituting (\ref{A.1.10})--(\ref{A.1.13}) into (\ref{A.1.6}) and invoking assumption {A3}, we conclude that, with probability converging to one,
\begin{align}
&\textsc{SS}(\beta,\gamma) - \textsc{SS}(\beta^*,\gamma^*) > \big(\lambda - n^{\alpha} \big)\Bigg(\sum_{\ell=1}^k \sum_{\{i,j \in \mathcal{G}^{\text{o}}_{\ell}, i<j\}}\sum^{1}_{d=0} \frac{\big\Vert W^{\frac{1}{2}}(\beta_{di}-\beta_{dj}) \big\Vert }{ | \mathcal{G}^{\text{o}}_{\ell} |}\Bigg) (1+o_p(1))\geq 0. \label{A.1.14}
\end{align}
The oracle property of the SP estimator $(\hat{\beta}^{\textsc{sp}},\hat{\gamma}^{\textsc{sp}})$ in (\ref{3.1.2.p})  follows directly from (\ref{A.1.5}) and (\ref{A.1.14}).

\end{subsection}

\begin{subsection}{Technical Lemma}
\label{sec:A.1}
\begin{aplemma} 
    \label{lem1}
Under assumptions A1$^{\prime}$ and {A5}, as $n\longrightarrow \infty$, $h\longrightarrow 0$, and $nh^{1+2q}\longrightarrow \infty$  for $q=0,1,2$,
  \begin{align*}
& \sup_{\{i,d,\ell,\eta\}}\big\Vert\partial_\eta^q \hat{f}_{h}(M_{i},d,\ell;\eta)-f^{[q]}(M_{i},d,\ell;\eta)\big\Vert
=\sup_{\{i,d,\ell,\eta\}}\bigg\Vert\frac{1}{n}\sum_{j=1}^{n} \xi_{jq}(M_{i},d,\ell;\eta) \bigg\Vert \\
&=O(h^{2})+o_p\bigg(\sqrt{\frac{\log n}{nh^{1+2q}}}\,\bigg),\hspace{2.5in}
\end{align*}
where 
$\xi_{iq}(m,d,\ell;\eta)=\partial_{\eta}^q \big(\omega_{d\ell}w(y_{d\ell})K_{h}(Y_{i},y_{d\ell}) \big)-f^{[q]}(m,d,\ell;\eta)$, $i=1,\dots,n$.
\end{aplemma}
\begin{proof}
By the general Leibniz rule,
\begin{align}
 &\partial_{\eta}^q \big(\omega_{d\ell} w(y_{d\ell}) K_h(Y,y_{d\ell})\big) \nonumber\\
 &=\sum_{s=0}^q  \binom{q}{s}\big(\partial_{\eta}^s (\omega_{d\ell} \, w(y_{d\ell}))\big) \sum_{t=0}^{q-s}\sum_{r=0}^1 \frac{1}{h^{t+1}}K^{(t)}\bigg(\frac{Y+(-1)^r y_{d\ell}}{h}\bigg)M_{tr}^{q-s}(M,m,d,\ell). \label{A.0.1}
\end{align}
Using the boundedness of $K^{(t)}$ and the inequality $(1+\psi(y_{d\ell})^{\frac{p}{2}})^a\leq 1$ for $a<0$, there exists a polynomial function $P_{q}(m)$ of degree $2q$ in $(|m_1|,\dots,|m_p|)$ such that 
\vspace{-0.05in}
\begin{align}
\sup_{\{i,m,d,\ell,\eta\}}\big|\big(\vvec\big(\partial_{\eta}^q \big(\omega_{d\ell} \, w(y_{d\ell}) K_h(Y,y_{d\ell})\big)\big)\big)_{i}\big| \leq \frac{ P_{q}(M)}{h^{q+1}},~q=0,1,2, \label{A.0.1.5}
\end{align}
where $\vvec(\cdot)$ denotes the vectorization operator. For $q=0,1,2$ and $r=1,2$, it follows from (\ref{A.0.1.5}) and H\"{o}lder's inequality  that under assumption {A1$^{\prime}$},
\begin{align}
&\sup_{\{m,d,\ell,\eta\}}\Big\|\E \Big[ \Big(\vvec \Big(\partial_{\eta}^q \big(\omega_{d\ell} \, w(y_{d\ell}) K_h(Y,y_{d\ell})\big)\Big)\Big)^{\otimes 2} \Big] \Big\|=O\bigg(\frac{1}{h^{2q+1}}\bigg) \label{A.0.1.7}
\end{align} 
and
\begin{eqnarray}
\sup_{\{m,d,\ell,\eta\}}\bigg\|\E \bigg[ \bigg(\vvec \bigg(\partial_{\eta}^q \bigg(\sum_{d'=0}^1 \sum_{\ell'=1}^k I(D=d') \omega_{d\ell}\, w(y_{d\ell}) K_h(Y_{d'\ell'},y_{d\ell})\bigg)\bigg)\bigg)^{\otimes r}\bigg] \bigg\|=O\bigg(\frac{1}{h^{r q+r -1}}\bigg). \label{A.0.r.1}
\end{eqnarray} 

By (\ref{A.0.1}), (\ref{A.0.1.5}),  the law of iterated expectation, and Taylor's theorem, we obtain
\begin{align}
    &\E\Big[ \partial_{\eta}^q  \big(\omega_{d\ell} \, w(y_{d\ell})K_{h}(Y,y_{d\ell})\big)\Big]  \nonumber \\
    &=\E\Bigg[ \sum_{s=0}^q  \binom{q}{s}\big(\partial_{\eta}^s \omega_{d\ell} \, w(y_{d\ell})\big) \sum_{t=0}^{q-s}\sum_{r=0}^1 \frac{1}{h^{t+1}}K^{(t)}\bigg(\frac{Y+(-1)^r y_{d\ell}}{h}\bigg) \E\Big[M_{tr}^{q-s}(M,m,d,\ell)\Big|Y\Big]\Bigg] \nonumber \\
    &=\sum_{s=0}^q \binom{q}{s}\big(\partial_{\eta}^s \omega_{d\ell}\, w(y_{d\ell})\big) \sum_{t=0}^{q-s}\sum_{r=0}^1 \frac{1}{h^{t+1}}\int K^{(t)}\bigg(\frac{y+(-1)^r y_{d\ell}}{h}\bigg)\E\Big[M_{tr}^{q-s}(M,m,d,\ell)\Big|Y=y\Big]g(y;\theta) dy \nonumber \\
    &= f^{[q]}(m,d,\ell;\eta)+r_q(m,d,\ell;\eta)\text{ for }m\in\{M_{1},\dots,M_{n}\},\hspace{2.2in}\label{A.0.2}
\end{align}
with $\sup_{\{i,d,\ell,\eta\}}\Vert r_q(M_{i},d,\ell;\eta)\Vert =O(h^2)$, $q=0,1,2$, under assumption {A5}.
Because the partial derivatives of $w(y_{d\ell})$ and $K_{h}(Y,y_{d\ell})$ with respect to $\eta$ are of bounded variation in $m\in\mathcal{M}_{n}$, uniformly over $(\ell,\eta)\in\mathcal{C} \times \mathcal{H}$, Lemma 22 in \cite{nolan1987u} implies that the class
\begin{eqnarray*}
 \{(1-r+rI(D=d)\big) \partial_{\eta}^q (\omega_{d\ell} \,w(y_{d\ell}) K_h(Y,y_{d\ell})): (m,d,\ell,\eta)\in \mathcal{M}_{n} \times \{0,1\}\times\{1,\dots,k\}\times \mathcal{H}\}
 \end{eqnarray*}
is Euclidean for $q=0,1,2$ and $r=0,1$. Combining this fact with (\ref{A.0.1.7})--(\ref{A.0.2}) and applying Theorem II.37 in \cite{pollard1984convergence}, along with the triangle 
inequality, yield
\begin{align}
\sup_{\{i,d,\ell,\eta\}}\Big\Vert\partial_\eta^q \tilde{f}_h(M_{i},d,\ell;\eta) - f^{[q]}(M_{i},d,\ell;\eta)\Big\Vert \leq O(h^{2})+o_p\bigg(\sqrt{\frac{\log n}{nh^{1+2q}}}\,\bigg)\label{A.0.4}
\end{align}
and
\begin{align}
      &\sup_{\{i,d,\ell,\eta\}}\bigg\Vert\frac{1}{n} \sum_{j=1}^{n}  \partial_{\eta}^q \bigg(\sum_{d'=0}^1 \sum_{\ell'=1}^k I(D_{j}=d') \omega_{d\ell} \,w(Y_{id\ell}) K_h(Y_{jd'\ell'},Y_{id\ell})\bigg) \bigg\Vert \nonumber\\
      &\leq O\Big(\frac{1}{h^q}\Big)+o_p\bigg(\sqrt{\frac{\log n}{nh^{1+2q}}}\,\bigg),~q=0,1,2. \label{A.0.r.4}
\end{align}
Since $P\big(\widehat{\mathcal{G}}=\mathcal{G}^{\text{o}}\big) \longrightarrow 1$ as $n \longrightarrow \infty$, it follows that
\begin{align}
   \sup_{\{i,\ell\}} \big| I\big(i\in \widehat{\mathcal{G}}^{\,\textsc{sp}}_{\ell}\big)-I\big(i\in \mathcal{G}^{\text{o}}_\ell\big) \big|=o_{p}\bigg(\frac{h^2}{n}\bigg). \label{A.0.5}
\end{align}
Combining (\ref{A.0.r.4}) and (\ref{A.0.5}) and applying the triangle inequality yield
\begin{align}
\sup_{\{i,d,\ell,\eta\}}\big\Vert\partial_\eta^q \hat{f}_{h}(M_{i},d,\ell;\eta) -\partial_\eta^q \tilde{f}_h(M_{i},d,\ell;\eta) \big\Vert \leq o_p\Big(\frac{1}{n}\Big),~q=0,1,2.  \label{A.0.6}
\end{align}
Lemma \ref{lem1} follows immediately from 
(\ref{A.0.4}) and (\ref{A.0.6}).

\end{proof}

\end{subsection}

\begin{subsection}{Asymptotic Properties of the PML Estimator}
\label{Thm2_a}

Define
$pS(\eta)=\partial_{\eta}p\ell(\eta),~ pI(\eta)=-\partial^{2}_{\eta}p\ell(\eta),\text{ and }\ell(\eta)=\sum^{n}_{i=1}\log \big(f^{[0]}(M_{i},D_i,C_i;\eta)\big)$. 
By the triangle inequality, 
\begin{align}
 \sup_\eta \bigg|\frac{1}{n}p{\ell}(\eta)-\frac{1}{n}\ell(\eta)\bigg| 
  &\leq \sup_{\{i,\ell\}} \Big| I\big(i\in \widehat{\mathcal{G}}^{\,\textsc{sp}}_{\ell}\,\big)-I(i\in \mathcal{G}_{\ell}^{\text{o}}) \Big| \bigg( \sup_{\{i,d,\ell,\eta\}} \Big| \log \big(\hat{f}_{h}(M_i,d,\ell;\eta)\big) \Big| \bigg) \nonumber \\
    &~~~+ \frac{1}{n}\sum^{n}_{i=1}\bigg| \log\bigg(1+\frac{{\hat{f}_{h}(M_i,D_i,C_i;\eta)} -f^{[0]}(M_i,D_i,C_i;\eta)}{f^{[0]}(M_i,D_i,C_i;\eta)}\bigg)\bigg|.
    \label{A.2.1}
    \end{align}
Using (\ref{A.0.5}), the uniform boundedness of $f^{[0]}(m,d,\ell;\eta)$ implied by (\ref{A.0.2}), Lemma \ref{lem1}, $\log(1+x)=O(x)$, and assumptions {A4}--{A6},  we obtain
\begin{align}
    & \frac{1}{n}\sum^{n}_{i=1} \bigg|\log\bigg(1+\frac{\hat{f}_{h}(M_i,D_i,C_i;\eta) -f^{[0]}(M_i,D_i,C_i;\eta)}{f^{[0]}(M_i,D_i,C_i;\eta)}\bigg)\bigg| \nonumber \\
    &=O\Bigg(\frac{\sup_{\{i,d,\ell,\eta\}}\big|\hat{f}_{h}(M_i,d,\ell;\eta) -f^{[0]}(M_i,d,\ell;\eta)\big|}{\min_{\{i,d,\ell\}}\inf_{\eta} f^{[0]}(M_i,d,\ell;\eta)}\Bigg)\label{A.2.2}
    \end{align}   
    and
\begin{align}
   & \bigg( \sup_{\{i,\ell\}} \Big| I\big(i\in \widehat{\mathcal{G}}^{\,\textsc{sp}}_{\ell}\,\big)-I(i\in \mathcal{G}_{\ell}^{\text{o}}) \Big|\bigg)\bigg(\sup_{\{i,d,\ell,\eta\}} \Big| \log(\hat{f}_{h}(M_i,d,\ell;\eta)) \Big| \bigg)=o_p(1).\label{A.2.3} 
\end{align} 
Substituting (\ref{A.2.2}) and (\ref{A.2.3}) into (\ref{A.2.1}) yields
\begin{align}
    \sup_\eta \bigg|\frac{1}{n}p{\ell}(\eta)-\frac{1}{n}\ell(\eta)\bigg|=o_p(1).\label{A.2.4}
\end{align}

The compactness of  $\mathcal{H}$ implies that $f^{[0]}(m,d,\ell;\eta)$ is of bounded variation in $\eta$.
By Lemma 22 in \cite{nolan1987u}, the class
$\{f^{[0]}(M,D,C;\eta): \eta\in \mathcal{H}\}$
is Euclidean. Applying Corollary 4 in \cite{sherman1994maximal} to this class, we conclude that
 \begin{align}
    \sup_{\eta} \bigg|   \frac{1}{n} \ell(\eta)-\E\big[\log( f^{[0]}(M,D,C;\eta))\big]  \bigg|=O_p\Big(\frac{1}{\sqrt{n}}\Big).\label{A.2.5}
    \end{align}
Combining (\ref{A.2.4}) and (\ref{A.2.5}) yields
\begin{eqnarray}
    \sup_{\eta} \bigg|   \frac{1}{n} p\ell(\eta)-\E\big[\log( f^{[0]}(M,D,C;\eta))\big]  \bigg|=o_p(1). ~~~\label{A.2.6}
\end{eqnarray}
By Jensen's inequality, it follows that
\begin{align}
  \E\big[\log(f^{[0]}(M,D,C;\eta))\big]-\E\big[\log( f^{[0]}(M,D,C;\eta^{\text{o}}))\big] 
  \leq \log\E\bigg[\frac{f^{[0]}(M,D,C;\eta)}{f^{[0]}(M,D,C;\eta^{\text{o}})}\bigg]=0, \label{A.2.7}
  \end{align}
with strict inequality for $\eta \neq \eta^{\text{o}}$. Hence, $\eta^{\text{o}}$ is the unique maximizer of $Q(\eta)=\E[\log f^{[0]}(M,D,C;\eta)]$ over $\eta$.
By (\ref{A.2.6}) and (\ref{A.2.7}), we obtain
\begin{align*}
 \frac{1}{n}p\ell(\hat{\eta}^{\textsc{pml}}) - \frac{1}{n} p\ell(\eta^{\text{o}})=Q(\hat{\eta}^{\textsc{pml}})-Q(\eta^{\text{o}})+o_{p}(1),
 \end{align*}
where $Q(\hat{\eta}^{\textsc{pml}})-Q(\eta^{\text{o}})<0$. Combining this result with $p\ell(\hat{\eta}^{\textsc{pml}}) \geq p\ell(\eta^{\text{o}})$ yields $Q(\hat{\eta}^{\textsc{pml}})-Q(\eta^{\text{o}})=o_{p}(1)$.
The consistency of $\hat{\eta}^{\textsc{pml}}$ to $\eta^{\text{o}}$ then follows from the uniqueness of the maximizer of $Q(\eta)$ over $\mathcal{H}$.

For an arbitrary fixed vector $v \in \mathbb{R}^{2k(p+1)+p(p+1)/2-2}$, a
first-order Taylor expansion of $v^{\top}pS(\hat{\eta}^{\textsc{pml}})/$ $\sqrt{n}$ around $\eta^{\text{o}}$ gives
\begin{align}
\frac{1}{\sqrt{n}}v^{\top}pS(\hat{\eta}^{\textsc{pml}})=\frac{1}{\sqrt{n}}v^{\top}pS(\eta^{\text{o}})-\frac{1}{\sqrt{n}}v^{\top}pI(\Bar{\eta})(\hat{\eta}^{\textsc{pml}}-\eta^{\text{o}}), \label{A.2.8}
\end{align}
where $\Bar{\eta}$ lies on the line segment between $\hat{\eta}^{\textsc{pml}}$ and $\eta^{\text{o}}$.
We decompose the normalized pseudo-score vector in (\ref{A.2.8}) as
\begin{align}
   \frac{1}{\sqrt{n}}pS(\eta^{\text{o}}) 
    =&~\frac{1}{\sqrt{n}}\sum^{n}_{i=1}\frac{f^{[1]}(M_i,D_i,C_i;\eta^{\text{o}})}{f^{[0]}(M_i,D_i,C_i;\eta^{\text{o}})} +  \frac{1}{\sqrt{n}} \sum_{i=1}^n  \sum^{k}_{\ell=1} (I(i\in \widehat{\mathcal{G}}^{\,\textsc{sp}}_{\ell})-I(i\in \mathcal{G}_{\ell}^{\text{o}}))\frac{\partial_{\eta}\hat{f}_h(M_i,D_i,\ell;\eta^{\text{o}})}{\hat{f}_h(M_i,D_i,\ell;\eta^{\text{o}})}  \nonumber \\
     &~+\frac{1}{\sqrt{n}}\sum_{i=1}^n  \sum_{q=0}^{1} \frac{(-1)^{1-q}f^{[1-q]}(M_i,D_i,C_i;\eta^{\text{o}})\Big(\partial_{\eta}^{q}\hat{f}_h(M_i,D_i,C_i ;\eta^{\text{o}})-f^{[q]}(M_i,D_i,C_i;\eta^{\text{o}})\Big)} {f^{[0]}(M_i,D_i,C_i;\eta^{\text{o}})\hat{f}_h(M_i,D_i, C_i ;\eta^{\text{o}})} \nonumber \\
     \stackrel{\triangle}{=} &~\frac{1}{\sqrt{n}}S(\eta^{\text{o}})+I\!I_1+I\!I_2. \label{A.2.9}
\end{align}
By (\ref{A.0.5}) and Lemma \ref{lem1} with $q=0,1$, it follows that under assumptions {A4}--{A6},
\vspace{-0.05in}
\begin{align}
  \hspace{-0.15in} |I\!I_1| 
    \leq& k \sup_{\{i,\ell\}} \big|\sqrt{n}\big( I\big(i\in \widehat{\mathcal{G}}^{\,\textsc{sp}}_{\ell}\big)-I\big(i\in \mathcal{G}_{\ell}^{\text{o}}\big)\big) \big| \sup_{\{i,d,\ell\}}  \bigg|   \frac{\partial_{\eta}\hat{f}_h(M_i,d,\ell;\eta^{\text{o}})}{\hat{f}_h(M_i,d,\ell;\eta^{\text{o}})}\bigg|\hspace{2in}\nonumber\\ 
    \leq& k \sup_{\{i,\ell\}} \big|\sqrt{n}\big( I\big(i\in \widehat{\mathcal{G}}^{\,\textsc{sp}}_{\ell}\big)-I\big(i\in \mathcal{G}_{\ell}^{\text{o}}\big)\big) \big|  \nonumber \\
       &\cdot \frac{\sup_{\{i,d,\ell\}}\big|\partial_{\eta}\hat{f}_h(M_i,d,\ell;\eta^{\text{o}})-f^{[1]}(M_i,d,\ell;\eta^{\text{o}})\big|+\sup_{\{i,d,\ell\}}\big|f^{[1]}(M_i,d,\ell;\eta^{\text{o}})\big|}{\inf_{\{i,d,\ell\}}f(M_{i},d,\ell;\eta^{\text{o}})-\sup_{\{i,d,\ell\}}\big| \hat{f}_h(M_i,d,\ell;\eta^{\text{o}})-f(M_i,d,\ell;\eta^{\text{o}})\big|}
   =o_p\bigg(\frac{1}{\sqrt{n}}\bigg)\hspace{-0.05in}\label{A.2.11}
    \end{align}
 and   
    \begin{align}
    I\!I_2
=&~\sqrt{n} \sum_{q=0}^{1}(-1)^{1-q}\bigg(\frac{1}{n^{2}}\sum_{i=1}^n\sum_{j=1}^{n}\frac{f^{[1-q]}(M_i,D_i,C_i;\eta^{\text{o}})}{(f^{[0]}(M_i,D_i,C_i;\eta^{\text{o}}))^2}\xi_{jq}(M_i,D_i,C_i;\eta^{\text{o}})\bigg)+O_p\bigg(\sqrt{n}h^4 +\sqrt{\frac{1}{nh^{4}}}\,\bigg) \nonumber 
\end{align}
\begin{align}
= &~\sqrt{n}\sum^{1}_{q=0}(-1)^{1-q}\bigg(\frac{1}{n^{2}}\sum_{i=1}^n\sum_{j=1}^{n}U_{ij}^{[q]}+\frac{1}{n}\sum_{i=1}^n V_i^{[q]}\bigg)+o_p(1),\hspace{1.6in}\label{A.2.12}
\end{align}
where
\begin{align*}
U_{ij}^{[q]}=\frac{f^{[1-q]}(M_i,D_i,C_i;\eta^{\text{o}})}{(f^{[0]}(M_i,D_i,C_i;\eta^{\text{o}}))^2}\xi_{jq}(M_i,D_i,C_i;\eta^{\text{o}})-V_i^{[q]}
\end{align*}
and
\begin{align*}
V_i^{[q]}=\frac{f^{[1-q]}(M_i,D_i,C_i;\eta^{\text{o}})}{(f^{[0]}(M_i,D_i,C_i;\eta^{\text{o}}))^2}\E\big[\xi_{jq}(M_i,D_i,C_i;\eta^{\text{o}})\big| i\big].
\end{align*}
Let $Y^{\text{o}}_{d\ell}$ be defined analogously to $Y_{d\ell}$, with $(\mu_{d\ell},\Sigma)$ replaced by $(\mu^{\text{o}}_{d\ell},\Sigma^{\text{o}})$. Under the elliptical distribution assumption,
\begin{align*}
    \E\big[(M-\mu_{d\ell}^{\text{o}})^{\otimes 2}\mid Y^{\text{o}}_{d\ell},D=d,C=\ell \big]=\frac{1}{p}\big[(1+Y^{\text{o}}_{d\ell})^{\frac{p}{2}}-1\big]^{\frac{2}{p}}\,\Sigma^{\text{o}}.
\end{align*}
Combining this identity with the definition of $f^{[1]}(m,d,\ell;\eta)$ in (\ref{A.0.2}) yields
\begin{align}
    \E\big[f^{[1]}(M,d,\ell;\eta^{\text{o}})\mid Y^{\text{o}}_{d\ell},D=d,C=\ell \big]=0.\label{A.2.13.1}
\end{align}
A straightforward algebraic manipulation, together with (\ref{A.2.13.1}) and the definition of $\xi_{i1}(m,d,\ell;\eta)$ in Lemma \ref{lem1}, gives
\begin{align}
& \E\bigg[\frac{\xi_{j1}(M_i,D_i,C_i;\eta^{\text{o}})}{f^{[0]}(M_i,D_i,C_i;\eta^{\text{o}})}\Bigm| M_{j},C_{j}\bigg]
  =\partial_{\eta}\bigg(\sum^{1}_{d=0}\sum^{k}_{\ell=1} \omega_{d\ell}\int w(y_{d\ell})K_{h}(Y_{j},y_{d\ell})dm\bigg)\biggm |_{\eta=\eta^{o}}
  -\sum^{1}_{d=0}\sum^{k}_{\ell=1} \nonumber\\
  & \E\bigg[  \frac{I(D=d,C=\ell)}{f^{[0]}(M,d,\ell;\eta^{\text{o}})}  \E\big[f^{[1]}(M,d,\ell;\eta^{\text{o}})\mid Y^{\text{o}}_{d\ell},D=d,C=\ell \big]\bigg]  
   =\partial_{\eta}\bigg(\sum^{1}_{d=0}\sum^{k}_{\ell=1} \omega_{d\ell}\bigg)\biggm |_{\eta=\eta^{\text{o}}}=0.\label{A.2.13.2}
\end{align}
Consequently, (\ref{A.2.13.1}) and (\ref{A.2.13.2}) imply that $\E\big[U^{[q]}_{ij}\mid j\big] = 0$. Combining with $\E\big[U^{[q]}_{ij}\mid i\big]=0$, $U^{[q]}_{ij}$ is a degenerate $U$-statistic with variance of order $O(h^{-2q-1})$ for $q=0,1$. By Theorem 8.1 in \cite{hoeffding1948probability}, 
\begin{align}
   \frac{1}{n^2}\sum_{i=1}^n \sum_{j=1}^n U_{ij}^{[q]}=O_p\bigg(\frac{1}{n\sqrt{h^{2q+1}}}\bigg),~q=0,1.\label{A.2.13}
\end{align}
Moreover, Lemma \ref{lem1} and the central limit theorem imply 
\begin{align}
    \frac{1}{n}\sum_{i=1}^n V_i^{[q]}= O_p\bigg(\frac{h^{2}}{\sqrt{n}}\bigg),~q=0,1.\label{A.2.14}
     \end{align}
Combining (\ref{A.2.13}) and (\ref{A.2.14}), we obtain
\begin{align}
   &I\!I_2=o_p(1).\label{A.2.t.15}
   \end{align}
Substituting (\ref{A.2.t.15}) and (\ref{A.2.11}) into (\ref{A.2.9}) and applying the central limit theorem yield
\begin{align}
& \frac{1}{\sqrt{n}}pS(\eta^{\text{o}})=\frac{1}{\sqrt{n}}S(\eta^{\text{o}})+o_p(1) 
  \stackrel{d}{\longrightarrow} N\big(0,V\big)\label{A.2.15}
\end{align}

In (\ref{A.2.8}), the normalized pseudo-information matrix $pI(\eta^{\text{o}})$ can be decomposed as
\begin{align}
\frac{1}{n}pI(\eta^{\text{o}})=&~\frac{1}{n}\sum_{i=1}^n \bigg[\bigg(\frac{\partial_{\eta}\hat{f}_h(M_i,D_i,C_i;\eta^{\text{o}})} {\hat{f}_h(M_i,D_i,C_i;\eta^{\text{o}})} \bigg) ^{\otimes 2}-\frac{\partial_{\eta}^{2} \hat{f}_h(M_i,D_i,C_i;\eta^{\text{o}})} {\hat{f}_h(M_i,D_i,C_i;\eta^{\text{o}})}\bigg]+\frac{1}{n}\sum_{i=1}^n \sum_{\ell=1}^k  \big(I\big(i \in \widehat{\mathcal{G}}^{\,\textsc{sp}}_{\ell}\big)\nonumber\\
 &- I\big(i \in \mathcal{G}_{\ell}^{\text{o}}\big)\big)\bigg[\bigg(\frac{\partial_{\eta}\hat{f}_h(M_i,D_i,\ell ;\eta^{\text{o}})} {\hat{f}_h(M_i,D_i,\ell;\eta^{\text{o}})} \bigg) ^{\otimes 2} -\frac{\partial_{\eta}^{2} \hat{f}_h(M_i,D_i,\ell;\eta^{\text{o}})} {\hat{f}_h(M_i,D_i,\ell;\eta^{\text{o}})}\bigg]. \label{A.2.16}
\end{align}
By (\ref{A.0.5}) and Lemma \ref{lem1} with $q=0,1,2$, it follows that under assumptions {A4} and {A6}, 
\begin{align}
  &\frac{1}{n}\sum_{i=1}^n \bigg[\bigg(\frac{\partial_{\eta}\hat{f}_h(M_i,D_i,C_i;\eta^{\text{o}})} {\hat{f}_h(M_i,D_i,C_i;\eta^{\text{o}})} \bigg) ^{\otimes 2}-\frac{\partial_{\eta}^{2} \hat{f}_h(M_i,D_i,C_i;\eta^{\text{o}})} {\hat{f}_h(M_i,D_i,C_i;\eta^{\text{o}})}\bigg] \nonumber \\
    &=\frac{1}{n}\sum_{i=1}^n \bigg[\bigg(\frac{f^{[1]}(M_i,D_i,C_i;\eta^{\text{o}})} {f(M_i,D_i,C_i;\eta^{\text{o}})} \bigg) ^{\otimes 2}-\frac{f^{[2]}(M_i,D_i,C_i;\eta^{\text{o}})} {f(M_i,D_i,C_i;\eta^{\text{o}})}\bigg]+o_p(1) \label{A.2.17}
    \end{align}
    and
    \begin{align}
   &\bigg\|\frac{1}{n}\sum_{i=1}^n \sum_{\ell=1}^k  \big(I\big(i \in \widehat{\mathcal{G}}^{\,\textsc{sp}}_{\ell}\big)- I\big(i \in \mathcal{G}_{\ell}^{\text{o}}\big)\big)\bigg[\bigg(\frac{\partial_{\eta}\hat{f}_h(M_i,D_i,\ell;\eta^{\text{o}})} {\hat{f}_h(M_i,D_i,\ell;\eta^{\text{o}})} \bigg) ^{\otimes 2} -\frac{\partial_{\eta}^{2} \hat{f}_h(M_i,D_i,\ell;\eta^{\text{o}})} {\hat{f}_h(M_i,D_i,\ell;\eta^{\text{o}})}\bigg] \bigg\|\nonumber \\
       &\leq \sup_{\{i,\ell\}} \big| I\big(i\in \widehat{\mathcal{G}}^{\,\textsc{sp}}_{\ell}\big)-I\big(i\in \mathcal{G}_{\ell}^{\text{o}}\big) \big| \bigg\| \frac{1}{n}\sum_{i=1}^n  \sum_{\ell=1}^k  \bigg[\bigg(\frac{\partial_{\eta}\hat{f}_h(M_i,D_i,\ell;\eta^{\text{o}})} {\hat{f}_h(M_i,D_i,\ell;\eta^{\text{o}})} \bigg) ^{\otimes 2}-\frac{\partial_{\eta}^{2} \hat{f}_h(M_i,D_i,\ell;\eta^{\text{o}})} {\hat{f}_h(M_i,D_i,\ell;\eta^{\text{o}})}\bigg] \bigg\| \nonumber 
    \end{align}
   \begin{align}    
     &=o_p\Big(\frac{1}{n}\Big).\hspace{4.85in} \label{A.2.18}
\end{align}
Substituting (\ref{A.2.17}) and (\ref{A.2.18}) into (\ref{A.2.16}) and applying the law of large numbers yield
\begin{align}
    &\frac{1}{n}pI(\eta^{\text{o}})\stackrel{p}{\longrightarrow}\E\bigg[\bigg(\frac{f^{[1]}(M,D,C;\eta^{\text{o}})} {f(M,D,C;\eta^{\text{o}})} \bigg) ^{\otimes 2}-\frac{f^{[2]}(M,D,C;\eta^{\text{o}})} {f(M,D,C;\eta^{\text{o}})}\bigg]. \label{A.2.19}
    \end{align}
By the uniform convergence property in Lemma \ref{lem1} with $q=2$, the uniform integrability of $I(i \in \mathcal{G}_{\ell}^{\text{o}})\partial_{\eta}^{2} \omega_{d\ell}^{\text{o}}\tilde{f}_h(m|d,\ell;\theta^{\text{o}})/f(m,d,\ell;\eta^{\text{o}})$, and 
\begin{align*}
 \E\bigg[\frac{\partial_{\eta}^{2} \hat{f}_h(M,D,C;\eta^{\text{o}})}{f(M,D,C;\eta^{\text{o}})}\bigg] 
 =\partial_{\eta}^{2} \bigg(\sum_{d=0}^1 \sum^{k}_{\ell=1}\omega_{d\ell}\int \hat{f}_h(m,d,\ell;\eta) dm\bigg) \biggm |_{\eta=\eta^{\text{o}}}=0,
 \end{align*}
we obtain
$\E[f^{[2]}(M,D,C;\eta^{\text{o}})/f(M,D,C;\eta^{\text{o}})]=0$.
Continuity of $pI(\eta)$ on $\mathcal{H}$ and consistency of $\tilde{\eta}$ to $\eta^{\text{o}}$ imply
\begin{align}
   & \frac{1}{n}pI(\Bar{\eta}) \stackrel{p}{\longrightarrow} V. \label{A.2.20}
   \end{align}
Finally, substituting (\ref{A.2.15}) and (\ref{A.2.20}) into (\ref{A.2.8}) and applying Slutsky's theorem, the asymptotic normality of $\hat{\eta}^{\textsc{pml}}$ is established under assumption {A7}.

\end{subsection}

\begin{subsection}{Derivation of the Semiparametric Efficiency Bound}
\label{speff.pf}

For the nuisance tangent space $\Lambda$ associated with $\{f(m, d, \ell; \eta)\}$, we consider the collection of nuisance score vectors induced by all regular parametric submodels $\{f_{\alpha}(m, d, \ell; \eta)\}$, where $\alpha$ is a $q \times 1$ parameter vector. A generic submodel is specified as
\begin{align*}
f_{\alpha}(m, d, \ell;\eta^{\text{o}})=\omega_{d\ell} w(y_{d\ell})g_{\alpha}(y_{d\ell})
\end{align*} 
where $g_{\alpha}(y)=\lim_{h \rightarrow 0^{+}} \E\big[K_{h}\big(Y_{\alpha},y\big)\big]$, and $Y_{\alpha}$ is defined analogously to $Y$ in (\ref{2.4}), with $\theta$ replaced by $\alpha$. By construction, we have $f_{\eta^{\text{o}}}(m, d, \ell;\eta^{\text{o}})=f(m, d, \ell;\eta^{\text{o}})$.
Following the general characterization in \citet{tsiatis2006semiparametric}, the nuisance tangent space $\Lambda$ is given by
\begin{align*}
    \bigg\{B\sum_{d=0}^1 \sum_{\ell=1}^k I(D=d,C=\ell)  \frac{\partial_{\alpha}f_{\alpha}(M, d, \ell;\eta^{\text{o}})\mid_{\alpha=\alpha^{\text{o}}}}{f_{\alpha^{\text{o}}}(M, d, \ell;\eta^{\text{o}})} \bigg\},
\end{align*}
where $B$ is an arbitrary $b \times q$ constant matrix.

Denote by $\Lambda^{\perp}$ the orthogonal complement of $\Lambda$.
By Lemma \ref{lem1}, 
the pseudo-log-likelihood and pseudo-score functions
converge uniformly in probability to
\begin{align*}
    \ell^{\text{o}}(\eta)=\sum_{d=0}^1 \sum_{\ell=1}^k I(D=d,C=\ell)\log f^{[0]}(M, d, \ell;\eta)
 \end{align*}
 and
 \begin{align*}
    S^{\text{o}}(\eta)=\sum_{d=0}^1 \sum_{\ell=1}^k I(D=d,C=\ell)\frac{f^{[1]}(M, d, \ell;\eta)}{f^{[0]}(M, d, \ell;\eta)}.
\end{align*}
Using the fact that any $v \in \Lambda$ is a function of $(M,D,C)$ and the result $\E\big[f^{[1]}(M,d,\ell;\eta^{\text{o}})\mid Y_{d\ell},$ $D=d,C=\ell \big]=0$, established in Appendix \ref{Thm2_a}, we obtain
\begin{align*}
    \E \big[ v^{\top} S^{\text{o}}(\eta^{\text{o}}) \big]=\E\bigg[\sum_{d=0}^1 \sum_{\ell=1}^k \frac{I(D=d,C=\ell)}{f(M, d, \ell;\eta^{\text{o}})}v^{\top}\E\big[f^{[1]}(M, d, \ell;\eta^{\text{o}})|Y_{d\ell},D=d,C=\ell\big]\bigg]=0.
\end{align*}
Hence,
\begin{align}
    S^{\text{o}}(\eta^{\text{o}})\in \Lambda^{\perp}.\label{A.5.1}
\end{align}
Since
\begin{align*}
    S^{\text{o}}(\eta^{\text{o}})-\partial_{\eta}\ell^{\text{o}}(\eta^{\text{o}})=\sum_{d=0}^1 \sum_{\ell=1}^k I(D=d,C=\ell)\frac{\partial_{\alpha}f_{\alpha}(M, d, \ell;\eta^{\text{o}})|_{\alpha=\eta^{\text{o}}}}{f(M, d, \ell;\eta^{\text{o}})},
\end{align*}
it follows that 
\begin{align}
    S^{\text{o}}(\eta^{\text{o}})-\partial_{\eta}\ell^{\text{o}}(\eta^{\text{o}})\in \Lambda.\label{A.5.2}
\end{align}
Combining (\ref{A.5.1}) and (\ref{A.5.2}) shows that $S^{\text{o}}(\eta)$ is the orthogonal projection of $\partial_{\eta} \ell^{\text{o}}(\eta)$ onto $\Lambda^{\perp}$. By the semiparametric efficiency theory in \citet{BKRW1998Efficient}, $S^{\text{o}}(\eta^{\text{o}})$ is the efficient score for $\eta^{\text{o}}$; therefore, $\tilde{\eta}$ achieves asymptotic semiparametric eﬃciency.

\end{subsection}

\begin{subsection}{Selection Consistency of the Semiparametric Information Criterion}
 \label{subsec:Thm3}

Assume that $\lim_{n\rightarrow\infty}P\big(\widehat{\mathcal{G}}^{\,\textsc{sp}}=\mathcal{G}^{\text{o}}\big)=1$ for every fixed $k \geq 1$. For notational convenience, define 
$\mathcal{G}^{*\text{o}} = \{\mathcal{G}^{*\text{o}}_{1}, \dots, \mathcal{G}^{*\text{o}}_{k^{*}}\}$ and $\eta^{*\text{o}}=(\eta^{*\text{o}}_{1}, \dots, \eta^{*\text{o}}_{k^{*}})^{\top}$,
with $\mathcal{G}^{*\text{o}}_{\ell}=\mathcal{G}^{\text{o}}_{\ell}$ and $\eta^{*\text{o}}_{\ell}=\eta^{\text{o}}_{\ell}$ for $\ell=1,\dots,k^{*}$. Let 
$\mathcal{C}=\big\{ \mathcal{G}^{\text{o}}: \mathcal{G}_{\ell}^{*\text{o}} = \bigcup_{\{\ell_1:\mathcal{G}^{\text{o}}_{\ell_1} \subseteq \mathcal{G}_{\ell}^{*\text{o}},\theta^{\text{o}}_{\ell_1}=\theta^{*\text{o}}_{\ell}\}}\mathcal{G}^{\text{o}}_{\ell_1}~\forall \ell\in \{1,\dots,k^*\} \big\}$
and set $\hat{f}_{\tilde{h}}(m,d;\eta)= \sum_{\ell=1}^k \hat{f}_{\tilde{h}}(m,d,\ell;\eta)$, $f^{[0]}(m,d;\eta)= \sum_{\ell=1}^k f^{[0]}(m,d,\ell;\eta)$, and $\xi_{i0}(m,d;\eta)
  = \sum_{\ell=1}^k \xi_{i0}(m,d,\ell;\eta)$ for $i=1,\dots,n$ and $d=0,1$.

Arguments parallel to those used in the proofs of Lemma \ref{lem1} and in Appendix \ref{Thm2_a} yield
\begin{eqnarray}
\sup_{\{i,d,\eta\}}\Big\Vert\hat{f}_{\tilde{h}}(M_i,d;\eta)-f^{[0]}(M_i,d;\eta)\Big\Vert
 =\sup_{\{i,d,\eta\}}\bigg\Vert \frac{1}{n}\sum_{j=1}^n \xi_{j0}(M_i,d;\eta)  \bigg\Vert=o_p\Bigg(\sqrt{\frac{\log n}{n^{\frac{4}{5}}}}\,\Bigg) \label{A.4.m.1}
\end{eqnarray}
and
\begin{align}
    \hat{\eta}^{\textsc{pml}}-\eta^{\text{o}}= \left\{
\begin{array}{ll}
O_{p}\big( n^{-\frac{1}{2}} \big)  
& \mathcal{G}^{\text{o}} \in \mathcal{C}, \\
 o_p(1)
& \text{otherwise.}
\end{array}\right. \label{A.4.2}
\end{align}
By assumption {A6}, (\ref{A.4.m.1}), and (\ref{A.4.2}), a first-order Taylor expansion of $f^{[0]}(m,d;\hat{\eta}^{\textsc{pml}})$ around $\eta^{\text{o}}$ gives
\begin{align}
&\sup_{\{i,d\}}\big|\hat{f}_{\tilde{h}}(M_i,d;\hat{\eta}^{\textsc{pml}})-f^{[0]}(M_i,d;\eta^{\text{o}})\big| \nonumber \\
    &\leq \sup_{\{i,d\}} \big|\hat{f}_{\tilde{h}}(M_i,d;\hat{\eta}^{\textsc{pml}})-f^{[0]}(M_i,d;\tilde{\eta})\big|+\sup_{\{i,d,\eta\}} \big\Vert \partial_{\eta} f^{[0]}(M_i,d;\eta) \big\Vert \Vert \hat{\eta}^{\textsc{pml}}-\eta^{\text{o}} \big\Vert \nonumber 
    \end{align}
    \begin{align}
 = \left\{
\begin{array}{ll}
o_p\Big(\sqrt{\frac{\log n}{n^{\frac{4}{5}}}}\,\Big) + O_{p}\Big( n^{-\frac{1}{2}} \Big)
& \mathcal{G}^{\text{o}} \in \mathcal{C}, \\ 
o_p\Big(\sqrt{\frac{\log n}{n^{\frac{4}{5}}}}\,\Big) + o_{p}(1)
& \text{otherwise.}
\end{array}\right.\hspace{1.5in}\label{A.4.m.3}
\end{align}
Applying Taylor's theorem to the log-pseudo likelihood, together with the bound in (\ref{A.4.m.3}), yields
\begin{align}
     &-\frac{1}{n}\sum^{n}_{i=1}\sum^{1}_{d=0}I(D_{i}=d)\log \hat{f}_{\tilde{h}}(M_{i}, d;\hat{\eta}^{\textsc{pml}}\,) \nonumber \\
     &=-\frac{1}{n}\sum^{n}_{i=1}\sum^{1}_{d=0}I(D_{i}=d)\log f^{[0]} (M_{i}, d;\eta^{\text{o}}\,)-\frac{1}{n}\sum_{i=1}^n \sum^{1}_{d=0}I(D_{i}=d)  \frac{\hat{f}_{\tilde{h}}(M_i,d;\hat{\eta}^{\textsc{pml}})-f^{[0]}(M_i,d;\eta^{\text{o}})}{f^{[0]} (M_{i}, d;\eta^{\text{o}}\,)} \nonumber \\
    &~~~+O_{p}\big( \| \hat{\eta}^{\textsc{pml}} - \eta^{\text{o}} \|^{2}\big)+o_p\bigg(\frac{\log n}{n^{\frac{4}{5}}}\bigg)
\stackrel{\triangle}{=} \left\{
\begin{array}{ll}
I(k)+I\!I(k)+o_p\Big(\frac{\log n}{n^{\frac{4}{5}}}\Big)
& \mathcal{G}^{\text{o}} \in \mathcal{C}, \\ 
I(k)+I\!I(k) + o_{p}(1)
& \text{otherwise.}
\end{array}\right.\label{A.4.m.4}
\end{align}
By construction, $I(k)=I(k^*)$ when $\mathcal{G}^{\text{o}} \in \mathcal{C}$, whereas, by the law of large numbers, $I(k)-I(k^*)=b^2(k)(1+o_p(1))$ otherwise. Hence, 
\begin{align}
  &I(k)-I(k^*)= \left\{
\begin{array}{ll}
0
& \mathcal{G}^{\text{o}} \in \mathcal{C}, \\
b^2(k)(1+o_p(1))
& \text{otherwise,}
\end{array}\right. \label{A.4.m.5}
\end{align}
where 
\begin{align*}
b^2(k)=\E\bigg[\sum^{1}_{d=0}I(D=d)\big(\log f^{[0]}\big(M, d;\eta^{*\text{o}}\big)-\log f^{[0]}\big(M, d;\eta^{\text{o}}\big)\big)\bigg].
\end{align*}
Substituting the $i.i.d.$ representation of $\tilde{f}_{\tilde{h}}(m,d;\eta)-f^{[0]}(m,d;\eta)$ into $I\!I(k)$, we obtain
\begin{align}
 I\!I(k)=&~ -\frac{1}{n^2}\sum^{1}_{d=0}I(D_{i}=d) \sum_{i=1}^n\sum_{j=1}^n \bigg( \frac{\xi_{j0}(M_i,d;\hat{\eta}^{\textsc{pml}})}{f^{[0]}(M_i,d;\eta^{\text{o}})}-\E\bigg[\frac{\xi_{j0}(M_i,d;\hat{\eta}^{\textsc{pml}})}{f^{[0]}(M_i,d;\eta^{\text{o}})}\bigg | M_{i},D_{i} \bigg] \bigg) \nonumber \\
&~-\frac{1}{n}\sum^{1}_{d=0}I(D_{i}=d)\sum_{i=1}^n \E\bigg[\frac{\xi_{j0}(M_i,d;\hat{\eta}^{\textsc{pml}})}{f^{[0]}(M_i,d;\eta^{\text{o}})}\bigg| M_{i},D_{i} \bigg].\hspace{1in}\label{A.4.6}
\end{align}
Since $\xi_{0}(M,D;\eta)/f^{[0]}(M,d;\eta^{\text{o}})$ is of bounded variation in $\eta$, Lemma 22 in \cite{nolan1987u} implies that the class
\begin{align*}
\bigg\{\frac{\xi_{0}(M,D;\eta)}{f^{[0]}(M,D;\eta^{\text{o}})}:\eta \in \mathcal{H}\bigg\}
\end{align*}
is Euclidean.
Using the degenerate second-order $U$-process in (\ref{A.4.6}) and the variance rates $O(n^{1/5})$ and $O(n^{-4/5})$ for the two terms in (\ref{A.4.6}), which hold when $\mathcal{G}^{\text{o}} \in \mathcal{C}$, Corollary 4 of \cite{sherman1994maximal} implies
\begin{align*}
  -\frac{1}{n^2}\sum^{1}_{d=0}I(D_{i}=d) \sum_{i=1}^n\sum_{j=1}^n \bigg( \frac{\xi_{j0}(M_i,d;\hat{\eta}^{\textsc{pml}})}{f^{[0]}(M_i,d;\eta^{\text{o}})}-\E\bigg[\frac{\xi_{j0}(M_i,d;\hat{\eta}^{\textsc{pml}})}{f^{[0]}(M_i,d;\eta^{\text{o}})}\bigg| M_{i},D_{i} \bigg] \bigg) =O_p \Big(n^{-\frac{9}{10}}\Big) 
 \end{align*}
 and
 \begin{align*}
  \frac{1}{n}\sum^{1}_{d=0}I(D_{i}=d)\sum_{i=1}^n \E\bigg[\frac{\xi_{j0}(M_i,d;\hat{\eta}^{\textsc{pml}})}{f^{[0]}(M_i,d;\eta^{\text{o}})}\bigg| M_{i},D_{i} \bigg]= O_p \Big(n^{-\frac{9}{10}}\Big).
  \end{align*}
Hence,
\begin{align}
   I\!I(k)=O_p \Big(n^{-\frac{9}{10}}\Big),~\mathcal{G}^{\text{o}} \in \mathcal{C}.\label{A.4.7}
   \end{align}
In contrast, when $\mathcal{G}^{\text{o}} \notin \mathcal{C}$, the non-degenerate second-order $U$-process in (\ref{A.4.6}), together with the bound in (\ref{A.4.m.3}), gives
\begin{align}
    I\!I(k)=o_p\Bigg(\sqrt{\frac{\log n}{n^{\frac{4}{5}}}}\,\Bigg). \label{A.4.8}
\end{align}
Substituting (\ref{A.4.m.5}), (\ref{A.4.7}), and (\ref{A.4.8}) into (\ref{A.4.m.4})  yields
\vspace{-0.015in}
\begin{align}
&\text{SPIC}(k)-\text{SPIC}(k^*) = \left\{
\begin{array}{ll}
\max\Big\{b^{2}(k),\frac{(k-k^*) \log n }{ n^{\frac{4}{5}}}\Big\}(1+o_{p}(1))
& k > k^*, \\ 
 b^{2}(k) (1+o_{p}(1))
& k < k^*.
\end{array}\right. \label{A.4.m.9}
\end{align}
The consistency of $\hat{k}$ to $k^*$ follows directly from (\ref{A.4.m.9}).

 \end{subsection}

\begin{subsection}{Asymptotic Properties of the ROC Curve and AUC Estimators}
\label{subsec:Thm4}

Combining (\ref{A.0.5}) with the  boundedness of $\widehat{\mathcal{T}}_{\ell}(s_{\ell})$ and $\widehat{\mathcal{F}}_{\ell}(s_{\ell})$ uniformly over $s_{\ell}$, we obtain
\begin{align}
\sqrt{n}\sup_{\{\ell,s_{\ell}\}} \big| \widehat{\mathcal{T}}_{\ell}(s_{\ell})-\bar{\mathcal{T}}_{\ell}(s_{\ell}) \big|=o_{p}(1)\text{ and }\sqrt{n}\sup_{\{\ell,s_{\ell}\}} \big| \widehat{\mathcal{F}}_{\ell}(s_{\ell})-\bar{\mathcal{F}}_{\ell}(s_{\ell}) \big|=o_{p}(1),\label{A.7.1}
\end{align}
where 
\begin{align*}
\bar{\mathcal{T}}_{\ell}(s_{\ell}) =\frac{ \sum^{n}_{i=1}I\big(\widehat{S}_{\ell}(M_{i})>s_{\ell}\big)D_{i}\,I\big(i\in\mathcal{G}^{\text{o}}_{\ell}\big)}{ \sum^{n}_{i=1}D_{i}\,I\big(i\in\mathcal{G}^{\text{o}}_{\ell}\big)}\text{ and }\bar{\mathcal{F}}_{\ell}(s_{\ell}) =\frac{ \sum^{n}_{i=1}I\big(\widehat{S}_{\ell}(M_{i})>s_{\ell}\big)(1-D_{i})\,I\big(i\in\mathcal{G}^{\text{o}}_{\ell}\big)}{ \sum^{n}_{i=1}(1-D_{i})\,I\big(i\in\mathcal{G}^{\text{o}}_{\ell}\big)}.
\end{align*}
By assumptions A1$^{\prime}$ and {A2}--{A9}, (\ref{A.7.1}) and Lemma \ref{lem1}, arguments analogous to those used in the proofs of Theorems 1 and 2 in \citet{chiang2012nonparametric} yield 
\begin{align}
\sqrt{n}\sup_{\{\ell,s_{\ell}\}} \big| \widehat{\mathcal{T}}_{\ell}(s_{\ell})-\bar{\mathcal{T}}^{\text{o}}_{\ell}(s_{\ell}) \big|=o_{p}(1)\text{ and }\sqrt{n}\sup_{\{\ell,s_{\ell}\}} \big| \widehat{\mathcal{F}}_{\ell}(s_{\ell})-\bar{\mathcal{F}}^{\text{o}}_{\ell}(s_{\ell}) \big|=o_{p}(1),\label{A.7.2}
\end{align}
where 
\begin{align*}
\bar{\mathcal{T}}^{\text{o}}_{\ell}(s_{\ell}) =\frac{ \sum^{n}_{i=1}I\big(S_{\ell}(M_{i})>s_{\ell}\big)D_{i}\,I\big(i\in\mathcal{G}^{\text{o}}_{\ell}\big)}{ \sum^{n}_{i=1}D_{i}\,I\big(i\in\mathcal{G}^{\text{o}}_{\ell}\big)}\text{ and }\bar{\mathcal{F}}^{\text{o}}_{\ell}(s_{\ell}) =\frac{ \sum^{n}_{i=1}I\big(S_{\ell}(M_{i})>s_{\ell}\big)(1-D_{i})\,I\big(i\in\mathcal{G}^{\text{o}}_{\ell}\big)}{ \sum^{n}_{i=1}(1-D_{i})\,I\big(i\in\mathcal{G}^{\text{o}}_{\ell}\big)}.
\end{align*}
Consequently, the weak convergence of $\widehat{\mathcal{R}}(u)$ to a Gaussian process and the asymptotic normality of $\widehat{\mathcal{A}}$ follow directly from (\ref{A.7.2}) by applying Theorems 1 and 2 of \citet{chiang2016bias} to complete data with the vital status evaluated at a fixed time point.

\end{subsection}

\begin{subsection}{Supplementary Tables and Figures}
\setcounter{table}{0}
\setcounter{figure}{0}
\label{table-figure}

\begin{table}[htbp]
  \centering
  \caption{Means (standard deviations) of 500 ARI values for the OC clustering estimates obtained using the unrestricted and restricted methods.}
   \begin{adjustbox}{max width=0.5\linewidth}
    \begin{tabular}{ccc}
\toprule
       $n$   & Unrestricted & Restricted \\
\midrule
    \multicolumn{1}{c}{250} & 0.886 & 0.887 \\
          & (0.0290) & (0.0301) \\
    \multicolumn{1}{c}{500} & 0.894 & 0.894 \\
          & (0.0177) & (0.0180) \\
    \multicolumn{1}{c}{750} & 0.896 & 0.896 \\
          & (0.0135) & (0.0150) \\
\bottomrule
    \end{tabular}%
     \end{adjustbox}
  \label{tab:restrictedOC}%
\end{table}%

\begin{table}[htbp]
  \centering
  \caption{Means (standard deviations) of 500 RSEs for the PML estimates of the cluster-specific class mean vectors and the cluster-invariant covariance matrix obtained using the unrestricted and restricted methods.}
    \begin{adjustbox}{max width=0.8\linewidth}
    \begin{tabular}{cccccc}
\toprule
& \multicolumn{2}{c}{$\mu$} & &\multicolumn{2}{c}{$\Sigma$} \\
 \cmidrule(rl){2-3} \cmidrule(rl){5-6}
      $n$    & Unrestricted & Restricted &       & Unrestricted & Restricted \\
 \midrule
    250   & 0.109 & 0.088 &       & 0.034 & 0.035 \\
          & (0.0228) & (0.0233) &       & (0.0070) & (0.0076) \\
    500   & 0.079 & 0.062 &       & 0.026 & 0.026 \\
          & (0.0195) & (0.0165) &       & (0.0057) & (0.0061) \\
    750   & 0.063 & 0.052 &       & 0.021 & 0.021 \\
          & (0.0174) & (0.0163) &       & (0.0051) & (0.0049) \\
 \bottomrule
    \end{tabular}%
         \end{adjustbox}
  \label{tab:restricedPML}%
\end{table}%

\begin{table}[htbp]
  \centering
  \caption{Means (standard deviations) of 500 ARI values for the SP and OC clustering estimates under various model settings with cluster-specific covariance matrices at $k=2$.}
  \begin{adjustbox}{max width=0.5\linewidth}
    \begin{tabular}{cccccccccccccccc}
    \toprule
& \multicolumn{2}{c}{M1} & &\multicolumn{2}{c}{M2} \\
\cmidrule(rl){2-3} \cmidrule(rl){5-6}
   n     & SP    & OC    &          & SP    & OC    \\
   \midrule
    250   & 0.897 & 0.906 &       & 0.906 & 0.914 \\
          & (0.0396) & (0.0370) &       & (0.0366) & (0.0365) \\
    500   & 0.904 & 0.911 &       & 0.912 & 0.920 \\
          & (0.0271) & (0.0262) &       & (0.0253) & (0.0255) \\
    750   & 0.906 & 0.913 &       & 0.913 & 0.922 \\
          & (0.0215) & (0.0205) &       & (0.0195) & (0.0191) \\
          \bottomrule
    \end{tabular}%
    \end{adjustbox}
  \label{tab:RI.1}%
\end{table}%

\begin{figure}[htbp]
\centering
 \includegraphics[width=14cm,height=10.5cm]{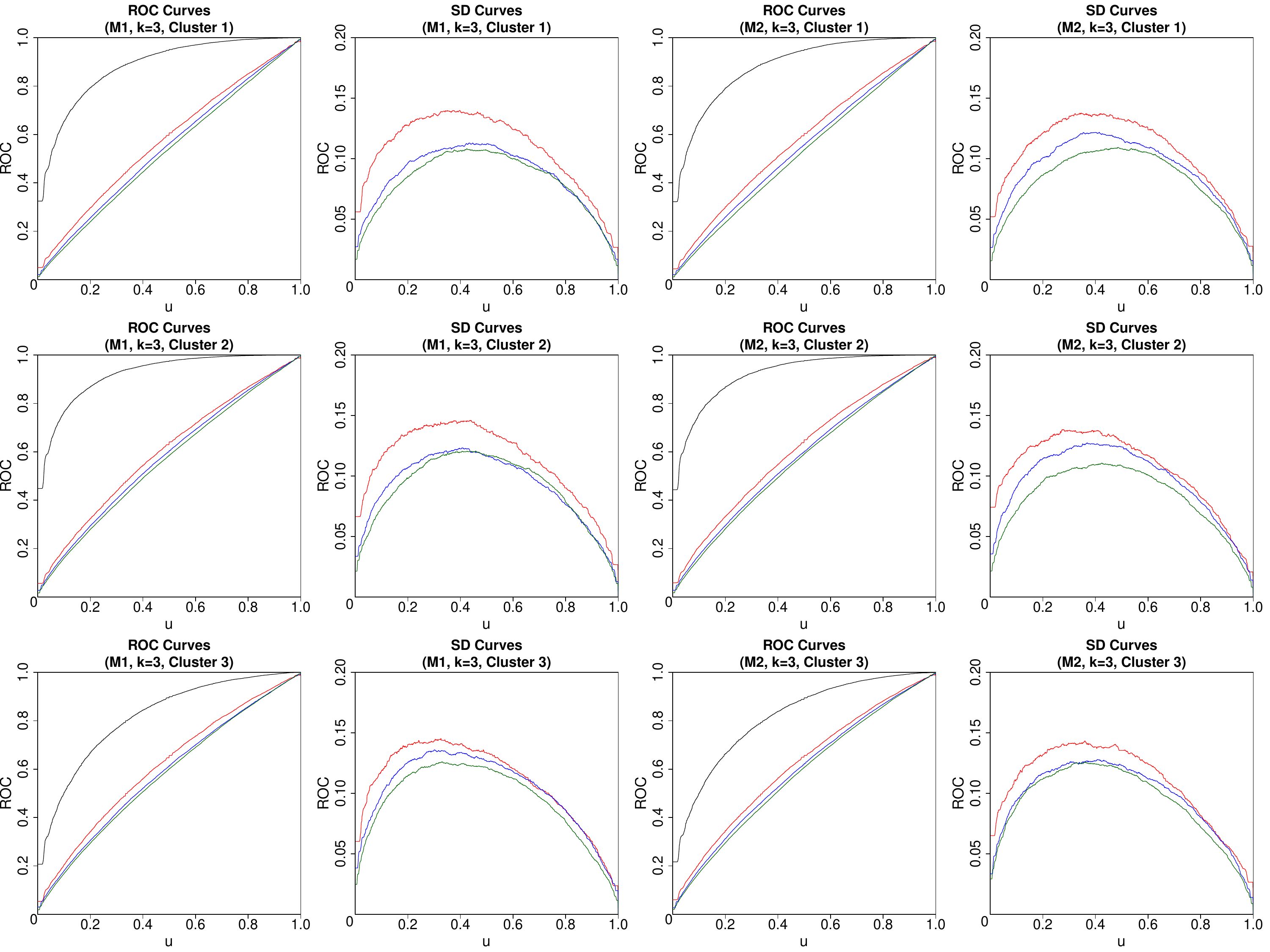}
 \caption{{\small Mean ROC curve estimates and standard deviation (SD) curves across clusters, based on a logistic regression composite score with a $k$-means clustering estimator, together with the corresponding true ROC curves (black), for $n=250$ (red), $n=500$ (blue), and $n=750$ (green) under various model settings at $k=3$.}} 
 \label{fig:ROC_km} 
\end{figure}

\begin{figure}[htbp]
\centering
 \includegraphics[width=14cm,height=7cm]{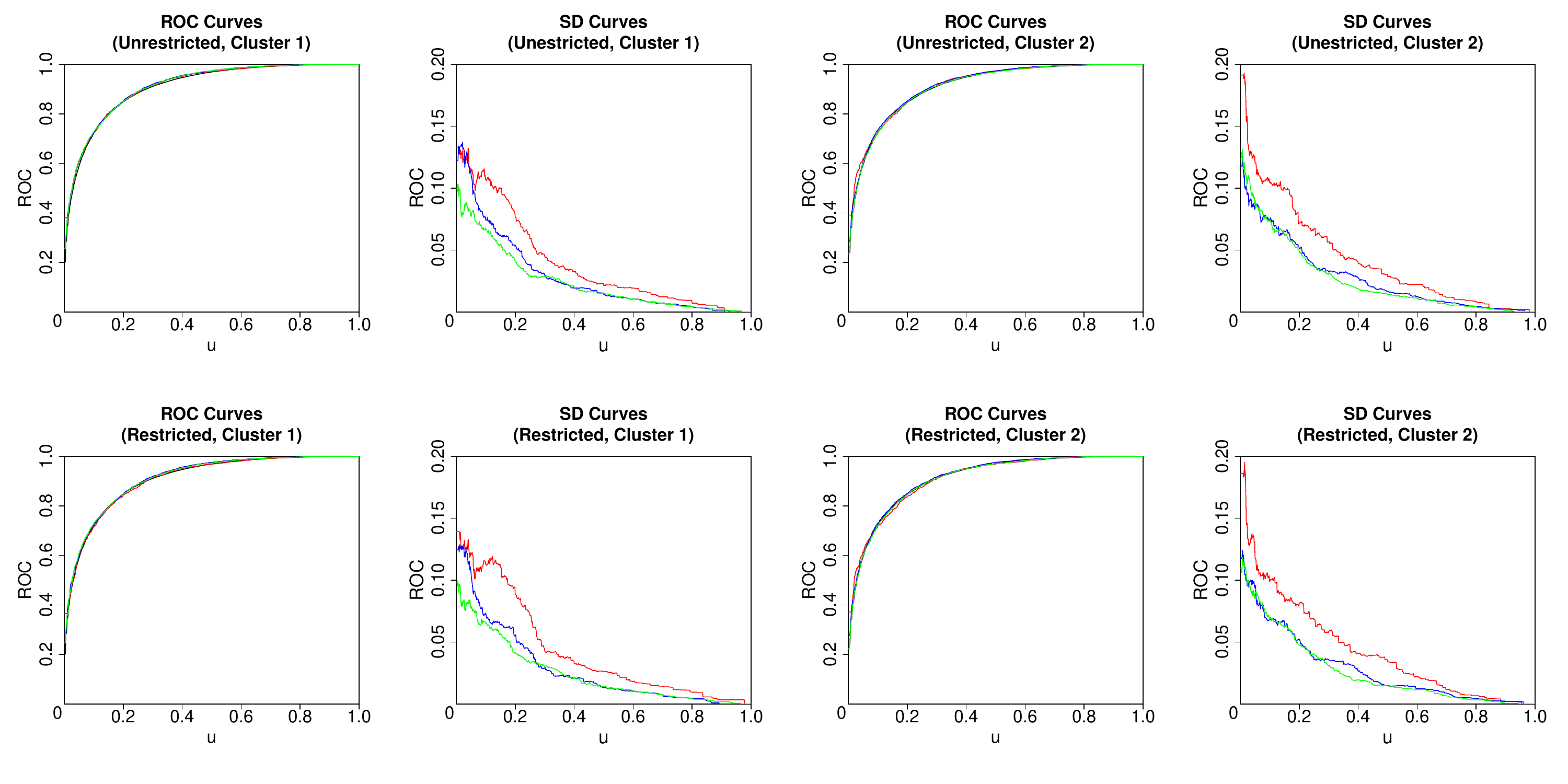}
 \caption{{\small Mean ROC curve estimates and standard deviation (SD) curves across clusters, based on the unrestricted and restricted methods, together with the corresponding true ROC curves (black), for $n=250$ (red), $n=500$ (blue), and $n=750$ (green).}} 
 \label{fig:ROC_res} 
\end{figure}

\begin{figure}[htbp]
\centering
 \includegraphics[width=14cm,height=7cm]{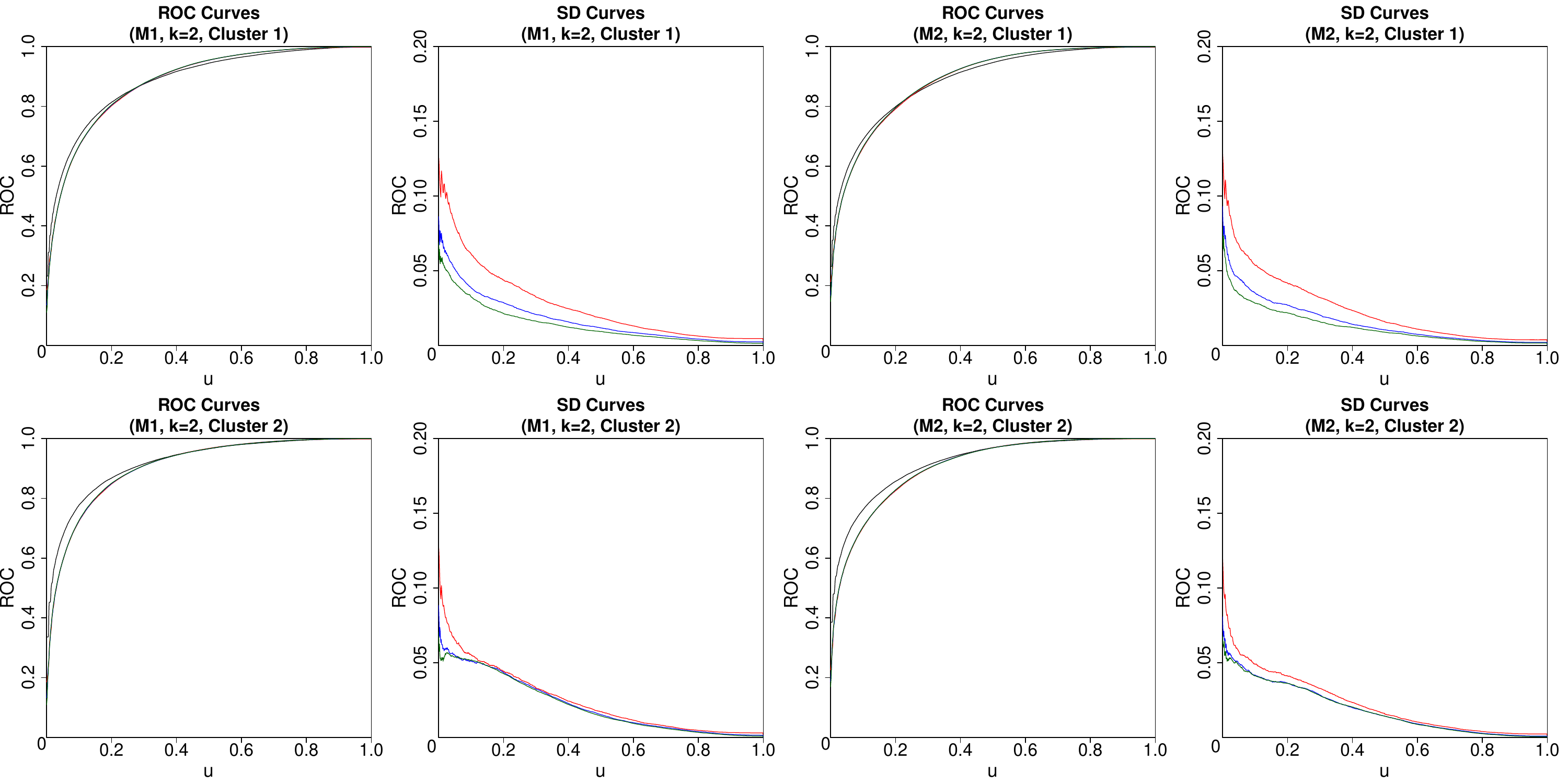}
 \caption{{\small Mean ROC curves and standard deviation (SD) curves across clusters, together with the corresponding true ROC curves (black), for $n=250$ (red), $n=500$ (blue), and $n=750$ (green) under various model settings with cluster-specific covariance matrices at $k=2$.}} 
 \label{fig:ROC_csv} 
\end{figure}

\begin{figure}[htbp]
\centering
 \includegraphics[width=15cm,height=4cm]{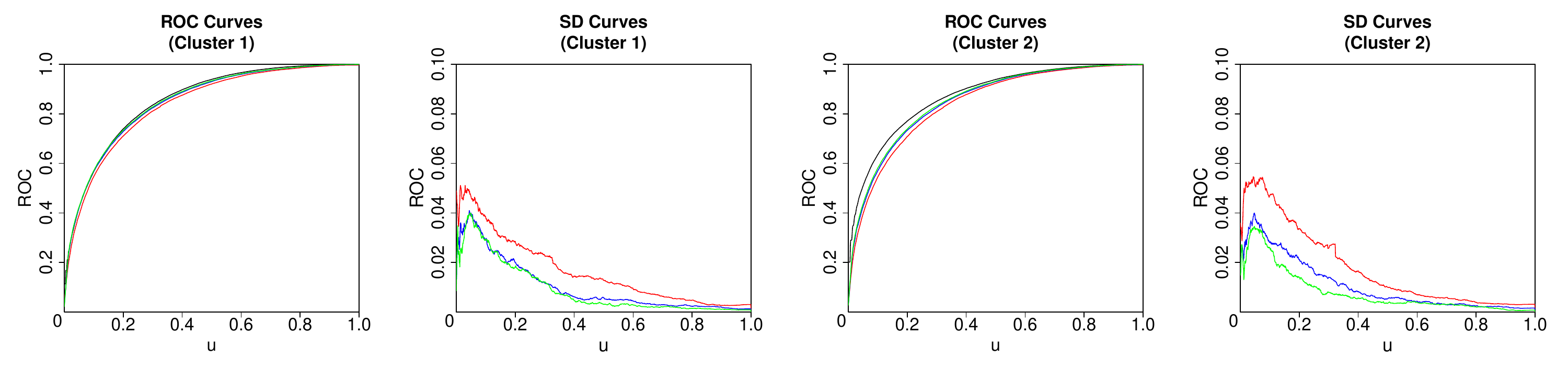}
 \caption{{\small Mean ROC curves and standard deviation (SD) curves across clusters, together with the corresponding true ROC curves (black), for $n=250$ (red), $n=500$ (blue), and $n=750$ (green).}} 
 \label{fig:ROC_csv_2} 
\end{figure}


\end{subsection}

\end{document}